\pdfoutput=1
\documentclass[authoryear,5p,times,twocolumn]{elsarticle}

\usepackage{amsmath,amssymb,amsfonts}
\usepackage{booktabs}
\usepackage{graphicx}
\usepackage{microtype}
\usepackage{xcolor}
\usepackage[hypertexnames=false,colorlinks=true,linkcolor=blue!60!black,citecolor=blue!60!black,urlcolor=blue!60!black]{hyperref}

\makeatletter
\def\ps@pprintTitle{%
  \let\@oddhead\@empty
  \let\@evenhead\@empty
  \def\@oddfoot{\reset@font\hfil\thepage\hfil}%
  \let\@evenfoot\@oddfoot}
\makeatother

\begin{document}

\begin{frontmatter}

\title{Ungrounded Spans and Unverified Claims: Auditing and Aligning Explain-then-Decide Models for Partial Audio Deepfake Detection}

\author[inst1]{Yunlong Wang}
\ead{wangyunlong@hccl.ioa.ac.cn}
\author[inst1]{Zengqiang Shang}
\author[inst1]{Li Wang}
\author[inst1]{Pengyuan Zhang\corref{cor1}}
\ead{zhangpengyuan@hccl.ioa.ac.cn}
\cortext[cor1]{Corresponding author.}
\affiliation[inst1]{organization={Institute of Acoustics, Chinese Academy of Sciences},
            addressline={No. 21, North Fourth Ring Road West, Haidian District},
            city={Beijing},
            postcode={100190},
            country={China}}

\begin{abstract}
Standard metrics for partial speech deepfake detection do not assess whether models can recognize a mismatch between reported and actual edit locations. We audited two explain-then-decide audio-language models, VeriSpoof and ThinkOmni. Linear probes distinguished edited from unedited regions using final-layer audio-token representations. Yet on PartialSpoof, even when the first edit lasting at least $200$~ms began after $150$~ms, over $91\%$ of timestamped reports placed the first edit onset within $50$~ms of the recording start. With the audio fixed, spoof scores depended far more on whether an edit was claimed than where. To assess explanation reliability, we combined localization overlap with verifying the claimed interval. Paired tests inserted a spoofed segment at two positions in genuine speech, requiring matching claims to outscore displaced ones at both. Guided by a white-box study, we trained low-rank adapters with frozen acoustic encoders using group relative policy optimization (GRPO) for localization followed by counterfactual supervision for verification. On PartialSpoof, GRPO improved localization in both models, more than doubling VeriSpoof's mean intersection over union from $0.177$ to $0.438$. Both models nevertheless accepted all $488$ displaced claims. Subsequent counterfactual training reduced these counts to $60$ (VeriSpoof) and $190$ (ThinkOmni). Compared with single-stage baselines on the same speaker-disjoint split, two-stage alignment improved localization while preserving or lowering utterance-level equal error rates. Paired ranking accuracy rose from $12.5\%$ to $98.0\%$ for VeriSpoof and $84.5\%$ for ThinkOmni. On an ADD 2023 Track~2 subset, both reached $84.0\%$ without further training, up from $2.0\%$ and $3.0\%$, respectively.
\end{abstract}


\end{frontmatter}

\section{Introduction}
\label{sec:intro}
% ==============================================================================

Partial audio deepfakes splice short synthesized or voice-converted segments into genuine human speech, challenging speech anti-spoofing systems \citep{Zhang2022_PartialSpoof,Yi2023_ADD2023}. Utterance-level spoofing \citep{Todisco2019_ASVspoof2019} spreads vocoder or spectral artifacts across an entire recording; partial manipulations can span a fraction of a second, leaving most of the signal bona fide while altering speaker intent. Forensic deployment therefore demands both an utterance-level decision and verifiable temporal localization showing \emph{where} manipulation occurs. Large audio-language models (ALMs) have shifted detection from black-box frame classifiers toward \emph{explain-then-decide} (E2D) forensic detectors \citep{Xie2026_FTGRPO,ThinkOmni2026,VeriSpoof2026}. An E2D multimodal large language model (LLM) generates a forensic rationale or a set of localization timestamps, followed by the final spoof/bona-fide verdict, in a single autoregressive sequence. Because verdict decoding is conditioned directly on this preceding textual claim, a stated span can steer the decision without cross-checking the cited waveform region. Auditable partial-spoof forensics thus requires not only utterance-level detection and temporal localization, but also \emph{span verification}: whether the verdict is acoustically supported by the reported time interval.

Testing this requirement on multi-segment concatenation speech is itself non-trivial: conventional audio-erasure and segment-replacement audits fail on corpora such as PartialSpoof, because deleting a cited span leaves $35\%$--$62\%$ of files classified as spoof due to residual unremoved spoof segments (whereas pure same-channel splice cuts in bona-fide speech yield $0/50$ false alarms), and equal-length replacement keeps $95\%$ spoofed due to donor channel or repetition artifacts. Replacing waveform erasure with hidden-state linear probing and controlled pre-verdict text interventions on fixed audio across pretrained E2D detectors (VeriSpoof and ThinkOmni) reveals two coupled failures under standard multimodal supervision despite intact encoder representations. First, autoregressive localization suffers from \emph{representation--report dissociation}. Audio encoders and upper transformer layers linearly encode true spoof locations at frame resolution (linear-probe per-file area under the receiver operating characteristic curve [AUROC] of $0.930$ in VeriSpoof and $0.739$ in ThinkOmni), yet emitted timestamps show a strong near-zero onset bias: on PartialSpoof clips whose first target edit begins after $150\text{ ms}$, $93.6\%$ and $91.2\%$ of nonempty reports still place the earliest onset within $50\text{ ms}$. Teacher-forced supervised fine-tuning (SFT) leaves this collapse intact because token-level cross-entropy suffers from exposure bias and optimizes next-token likelihood rather than sequence-level interval overlap. Second, E2D verdicts rely on a \emph{claim-existence shortcut}. Ground-truth annotations bind a non-empty localization claim to ``spoof'' and an empty claim to ``bona fide'' (including text-edited localization variants \citep{VeriSpoof2026}), so the lowest-loss autoregressive policy checks \emph{whether} a temporal claim was written while ignoring \emph{where} it points in the waveform. Under forced-prefix intervention, naming a bona-fide region $1.4\text{ s}$ away from an actual $0.5\text{ s}$ spoofed insertion triggers a spoof verdict on $75/100$--$100/100$ files ($200/200$ on the $200$-pair swap benchmark), whereas pinning the claim to ``no synthesized segment'' yields $0/100$--$1/100$ spoof verdicts even though the recording contains a spoofed segment.

Because pretrained encoders already represent spoofed frames, the bottleneck resides in autoregressive decoding and poses two challenges---one in evaluation and one in alignment. First, measuring genuine span verification requires a conflict-controlled causal test: any metric that ignores blind text compliance or unclaimed acoustic bypass can be gamed by shortcut or post-hoc predictors, and unidirectional position tests remain vulnerable to numerical timestamp-order biases (e.g., on ADD 2023, pretrained ThinkOmni reaches an AUROC of $0.986$ separating target from displaced claims when the manipulated segment is placed at $2.0\text{ s}$, yet inverts to $0.201$ at $0.6\text{ s}$). Second, fixing localization and verification requires decoupling two functionally distinct objectives. Improving span overlap alone via SFT or localization-only reinforcement learning (RL) does not break the training collinearity between claim presence and spoof labels: even after localization RL lifts VeriSpoof's $\mathrm{IoU}$ from $0.1768$ to $0.4377$, both models still assign positive spoof scores to every tested displaced claim on PartialSpoof. Conversely, mixing online localization RL with counterfactual rejection simultaneously from scratch leaves span generation ungrounded, whereas supervised counterfactual training without prior RL grounding retains high near-zero onset bias when initial $0\text{ s}$ collapse is severe.

To address both challenges, we pair fixed-audio span-displacement auditing with a decoupled two-stage alignment framework. For evaluation, three-way Position-Verification Faithfulness ($\mathrm{PVF}^*$) decomposes verdict log-odds shifts into position-specific verification ($\Delta_{\mathrm{pos}}$), blind claim compliance ($\Delta_{\mathrm{blind}}$), and unclaimed acoustic bypass ($\Delta_{\mathrm{bypass}}$), coupled with natural localization intersection-over-union ($\mathrm{IoU}_{\mathrm{nat}}$) via their harmonic mean ($\mathrm{ERS}^*$). We run these metrics across native target-versus-displaced counterfactuals (zero waveform editing) and paired bidirectional swapped-position tests ($0.6\text{ s}\leftrightarrow 2.0\text{ s}$), where the paired metrics---paired bidirectional ranking ($\mathrm{Win}_{\mathrm{pair}}$), zero-threshold bidirectional pass rate ($\mathrm{Pass}_0$), and paired minimum faithfulness ($\mathrm{PVF}^*_{\mathrm{pair}}$)---assign zero score to any fixed audio-blind timestamp preference. For alignment, we first isolate loss and gradient dynamics from scratch on a white-box frame-map architecture (\textsc{AASIST-E2D}, $3$ seeds), showing that counterfactual binary cross-entropy (CF-BCE) on verdict logits lifts position verification without degrading EER or IoU as softplus margin ranking does, and that detaching counterfactual gradients from the acoustic encoder (\texttt{h.detach()}) suffices to recover nearly the full verification gain strictly within the downstream decision head. We then transfer this two-track design to discrete autoregressive audio LLMs while freezing their audio encoders and updating $0.11\%$--$0.34\%$ of total parameters via LLM self-attention low-rank adaptation (LoRA) \citep{Hu2022_LoRA}: Stage~A applies online Localization-Grounding Group Relative Policy Optimization (\textsc{Loc-GRPO}) \citep{Shao2024_GRPO} with a composite union-IoU, coverage, and conditional anti-$0\text{ s}$-hallucination reward; Stage~B initializes from Stage~A and optimizes a $1{:}1$ balanced CF-BCE objective over native and coin-flip symmetric spliced pairs under a lightweight localization anchor.

Empirically, CF-BCE lifts white-box \textsc{AASIST-E2D} position verification ($\mathrm{PVF}^*$) from $10.48\%$ to $81.08\%$--$83.76\%$ across three seeds, with \texttt{h.detach()} retaining $81.08\%$ $\mathrm{PVF}^*$ at $9.47 \pm 0.72\%$ EER. Evaluating two-stage LoRA alignment on both ALMs across speaker- and donor-disjoint PartialSpoof splits ($45$ train / $6$ validation / $16$ unseen test speakers) and unseen cross-corpus Mandarin ADD 2023 Track 2 \texttt{test}---plus an official PartialSpoof partition transfer (\texttt{train}/\texttt{dev} A01--A06 $\to$ \texttt{eval} A07--A19) on VeriSpoof---confirms consistent gains across both tracks. Under primary configurations ($\lambda = 0.2$ for VeriSpoof; $\lambda = 0.5$ for ThinkOmni), VeriSpoof lifts in-domain $\mathrm{IoU}_{\mathrm{nat}}$ from $0.1768$ to $0.4119$, cuts near-zero onset starts on late-target spoofs ($93.6\% \to 0.6\%$; overall \texttt{head0} $94.5\% \to 1.0\%$), bona-fide false-claim acceptance ($199/200 \to 1/200$), and native displaced-claim acceptance ($488/488 \to 60/488$), raises swap $\mathrm{ERS}^*$ ($2.94\% \to 35.44\%$) and paired ranking $\mathrm{Win}_{\mathrm{pair}}$ ($12.5\% \to 98.0\%$), and lowers zero-shot ADD 2023 direct-prompt $\mathrm{EER}_{\mathrm{det}}$ from $32.57\%$ ($29.40\%$ SFT) to $22.54\%$ and E2D $\mathrm{EER}_{\mathrm{nat}}$ from $50.00\%$ ($35.92\%$ SFT) to $30.81\%$. Evaluated under held-out phrasings on the same benchmarks, ThinkOmni halves in-domain $\mathrm{EER}_{\mathrm{nat}}$ ($4.70\% \to 2.15\%$), raises $\mathrm{IoU}_{\mathrm{nat}}$ over matched-weight single-stage SFT+CF ($0.3268 \to 0.3563$), cuts native displaced-claim acceptance ($488/488 \to 190/488$), lifts swap $\mathrm{ERS}^*$ ($3.12\% \to 33.73\%$) and paired ranking ($12.5\% \to 84.5\%$), and restores zero-shot ADD 2023 directional ranking AUROC from $0.986/0.201$ to $0.967/0.907$ ($\mathrm{Win}_{\mathrm{pair}}$ $3.0\% \to 84.0\%$, swap $\mathrm{ERS}^*$ $8.48\% \to 37.46\%$).

Our primary contributions are threefold:
\begin{itemize}
    \item \textbf{Auditing Representation--Report Dissociation and Claim-Existence Shortcuts:} Across two heterogeneous open-weight ALMs (VeriSpoof and ThinkOmni), we expose \emph{representation--report dissociation}---where hidden states linearly encode edit locations while PartialSpoof timestamps collapse toward $0\text{ s}$---and a \emph{claim-existence shortcut}, where verdicts follow claim presence rather than verifying the cited waveform region; a from-scratch white-box study (\textsc{AASIST-E2D}) further isolates how standard E2D supervision and verdict interfaces induce these shortcuts.
    \item \textbf{Counterfactual Metrics and Protocols for Acoustic Span Verification:} Moving beyond confounded waveform-erasure audits, we formulate three-way Position-Verification Faithfulness ($\mathrm{PVF}^*$)---separating genuine span verification from blind claim compliance and unclaimed acoustic bypass---and localization-coupled reliability ($\mathrm{ERS}^*$). We pair unedited native target-versus-displaced counterfactuals with bidirectional position swaps that place the same donor segment at two exchanged positions within the same bona-fide host and require both directions to hold simultaneously, ruling out fixed timestamp-order preferences across pairwise ranking and zero-threshold decisions.
    \item \textbf{Two-Stage Alignment and Cross-Corpus Transfer:} Guided by white-box loss and gradient isolation, we freeze acoustic frontends and update only $0.11\%$--$0.34\%$ of parameters via two-stage LLM self-attention LoRA: Stage~A (\textsc{Loc-GRPO}) optimizes sequence-level overlap rewards to overcome exposure bias and near-zero onset collapse, while Stage~B (class-balanced CF-BCE) breaks the claim-existence shortcut that improving localization overlap alone leaves intact, enforcing span-conditioned acoustic verification. Compared with single-stage counterfactual training, our two-stage approach improves localization overlap in both models while maintaining strong position discrimination and preserving or lowering detection EER across speaker-disjoint PartialSpoof and zero-shot ADD 2023 Track 2, with zero per-token architectural overhead.
\end{itemize}

% ==============================================================================
\section{Related Work}
\label{sec:related}
% ==============================================================================

Addressing ungrounded localization and unverified verdicts in explain-then-decide speech forensics draws on three closely related lines of work: partial audio spoof localization, explainable audio-language deepfake detectors, and chain-of-thought (CoT) faithfulness auditing and alignment.

\subsection{Partial Audio Deepfake Detection and Temporal Localization}
\label{sec:rel_partial}

The ASVspoof 2019 benchmark \citep{Todisco2019_ASVspoof2019} established utterance-level spoofing countermeasures. PartialSpoof \citep{Zhang2022_PartialSpoof} brought partial speech spoofing to segment resolution on English speech, and ADD 2023 Track 2 \citep{Yi2023_ADD2023} extended manipulation-region localization to Mandarin, embedding manipulated speech regions within bona-fide utterances. Discriminative frame-level countermeasures adapt graph-attention or self-supervised speech encoders---AASIST \citep{Jung2022_AASIST}, wav2vec 2.0 \citep{Baevski2020_wav2vec2}, and Cross-Lingual Speech Representations (XLS-R) \citep{Babu2022_XLSR}---under multi-resolution boundary or frame supervision \citep{He2025_SurveyPartialDF}. Splicing transitions often dominate these detectors: \citet{Liu2024_TransitionArtifacts} showed via Grad-CAM that neural countermeasures prioritize concatenation transition regions over segment interiors, and \citet{Negroni2024_SplicingArtifacts} showed that untrained detectors reading raw splicing artifacts reach $6.16\%$ utterance-level EER on PartialSpoof. Recent studies also critique point-wise frame EER and introduce boundary-aware designs, including range-based EER \citep{Zhang2023_RangeEER}, threshold-dependent out-of-domain localization metrics \citep{Luong2025_RobustLoc}, segment-level F1 \citep{MIST2026_SF1}, boundary-aware attention \citep{Zhong2024_BAM}, and continuous boundary regression \citep{Xiao2026_BoundaryReg}.

These countermeasures output continuous frame-score maps rather than text. Frame-level overlap measures how accurately a detector locates a spoofed segment, whereas on autoregressive ALM outputs standard aggregate scores cannot separate acoustic localization from edge-template recitation. For an E2D model, a further question is whether the reported location influences the verdict.

\subsection{Explainable Audio-Language Models for Speech Forensics}
\label{sec:rel_e2d}

Beyond scalar spoofing scores, recent forensic frameworks ground natural-language rationales in explicit acoustic or visual evidence: CoLMbo-DF \citep{CoLMboDF2026} injects structured acoustic descriptors into audio-LLM prompts alongside authenticity detection, the SEAR benchmark \citep{SEAR2026} pairs multi-task evidence evaluation with a tool-augmented acoustic evidence agent (BAEA), and GRIDEX \citep{GRIDEX2026} applies vision-language region localization to explain anomalous regions in detector-flagged deepfake spectrograms. For end-to-end reasoning, FT-GRPO \citep{Xie2026_FTGRPO} runs cold-start SFT followed by frequency--time rule-constrained GRPO on Qwen2.5-Omni for utterance-level deepfake detection, noting that vanilla reinforcement fine-tuning under sparse rewards can yield ungrounded rationales. Two open-source partial-spoof E2D detectors directly motivate our audit. ThinkOmni \citep{ThinkOmni2026} augments Qwen2.5-Omni-7B with an XLS-R cross-attention branch \citep{Babu2022_XLSR} and trains on 100K forensic-aware chain-of-thought (FACoT) annotations to emit a free-form \texttt{<think>} rationale before a single-digit detection verdict and a structured localization line; VeriSpoof \citep{VeriSpoof2026} couples a Qwen3 automatic speech recognition (ASR) encoder with MiniCPM5-2B to emit fixed structured fields (\texttt{OBSERVATIONS}, \texttt{LOCALIZATION}, \texttt{DECISION}) and introduces a counterfactual training variant that reverses the localization text and trains the verdict to follow the edited text, reporting $99.5\%$ text-edit compliance despite modest text-level interval IoU ($0.25$) relative to its internal token classifier with F1 $0.74$ on PartialSpoof ($0.82$ on LlamaPartialSpoof).

Even in dedicated partial-spoof E2D audio LLMs, existing training optimizes \emph{plausible generation} or \emph{text-to-verdict consistency}, leaving largely untested whether verdicts verify their cited temporal span when it is displaced on the same recording. Unlike VeriSpoof's text-edit objective---which trains verdicts to follow flipped localization statements---we hold the waveform fixed while displacing a nonempty claim, requiring the verdict to verify the cited region against the audio.

\subsection{Chain-of-Thought Faithfulness Auditing and Multimodal Alignment}
\label{sec:rel_faithfulness}

In NLP, ERASER \citep{DeYoung2020_ERASER} formalized rationale evaluation via erasure-based comprehensiveness and sufficiency tests; \citet{Turpin2023_UnfaithfulCoT} exposed unfaithful rationales under biasing features, \citet{Lanham2023_CoTFaithfulness} measured CoT sensitivity to truncation and injected mistakes, and \citet{Arcuschin2025_WildCoT} showed that unfaithful reasoning arises naturally in frontier reasoning models without artificial prompts. In speech and multimodal AI, \citet{Grinberg2025_XAIFaithfulness} examined explainable AI (XAI) attribution faithfulness for conventional audio deepfake detectors, while recent audits uncovered multimodal disconnects in ALMs: \citet{Mousavi2025_LALMFaithfulness} perturbed audio and CoT traces in Audio Flamingo 3 and Qwen2.5-Omni, revealing audio hallucinations and text-side rationalization; parallel studies documented acoustically underspecified rationales in speech LLM judges \citep{AcousticShortcuts2026}, prosodic cues that are linearly represented yet ignored by decisions \citep{RepresentedIgnored2026}, and a ``temporal generation gap'' in omni-modal audiovisual grounding where internal attention localizes moments more accurately than emitted timestamps \citep{OmniGround2026}. On the alignment side, vision-language methods such as ACRE \citep{ACRE2025} and Faithful GRPO \citep{FaithfulGRPO2026} add answer-consistency or Lagrangian visual-grounding constraints to GRPO to curb unfaithful reasoning.

Our study differs from these lines in three ways. First, whereas general audio-understanding audits \citep{Mousavi2025_LALMFaithfulness} evaluate open-ended textual rationales lacking physical ground truth, PartialSpoof supplies official $10\text{ ms}$-step segment annotations (\texttt{segment\_labels}, \texttt{eval\_seglab\_0.01.npy}), permitting geometric decomposition of localization errors and bidirectional causal verification. Second, answer-consistency RL methods \citep{ACRE2025} penalize disagreement between a reasoning trace and a final answer, yet consistency alone cannot fix a model that is internally consistent and acoustically wrong (naming a wrong timestamp and predicting ``spoof''). Third, rather than relying on single-stage constrained RL or end-to-end encoder retraining, we combine a white-box loss-and-gradient study with frozen-encoder two-stage LoRA alignment (\textsc{Loc-GRPO} $\to$ balanced CF-BCE) on two pretrained ALMs to jointly improve temporal grounding and span-conditioned acoustic verification.

\section{Auditing Pretrained Explain-then-Decide Detectors}
\label{sec:audit}
% ==============================================================================

Before designing an alignment remedy, we audit pretrained explain-then-decide (E2D) partial audio deepfake detectors to determine (i) what their generated temporal claims actually measure, (ii) whether true manipulation locations are already linearly encoded in their hidden representations, and (iii) how strongly their verdicts depend on the written claim versus the acoustic waveform.

\subsection{Audited Architectures and Confounding in Erasure-Based Audits}
\label{sec:audit_setup}

We audit two publicly released open-weight E2D partial-spoof detectors that span contrasting acoustic frontends, parameter scales, and autoregressive output orders:
\begin{itemize}
    \item \textbf{VeriSpoof} (\texttt{VeriSpoof-Base}, $2.85\text{B}$) \citep{VeriSpoof2026}: couples a Qwen3-ASR audio encoder ($8\text{ s}$ input windows yielding $52$ active frame tokens at $0.16\text{ s}$ resolution, preceded by global summary tokens and accompanied by an auxiliary frame-level token classifier \texttt{tok\_head}) with a MiniCPM5-2B language model. Given an audio clip and the official binary partial-spoof forensic prompt, it emits structured fields in the order \texttt{OBSERVATIONS} $\to$ \texttt{LOCALIZATION} $\to$ \texttt{DECISION} (omitting the optional \texttt{SOURCE\_PROFILE} field).
    \item \textbf{ThinkOmni} (\texttt{ThinkOmni-stage2}, $7\text{B}$) \citep{ThinkOmni2026}: augments Qwen2.5-Omni-7B with an XLS-R cross-attention acoustic branch ($\approx 0.04\text{ s}$ audio-token stride; \citealp{Babu2022_XLSR}) trained on $100\text{K}$ forensic-aware chain-of-thought (FACoT) samples. Before predicting a single-digit \texttt{Detection Result} (\texttt{0}: bona fide; \texttt{1}: fully spoofed; \texttt{2}: partially fake), it generates a free-form \texttt{<think>} rationale that already states tampered intervals in prose, and afterwards summarizes them in a structured \texttt{Localization Result} line (\texttt{a-b} spans) for automated parsing. Aside from minor autoregressive prose-versus-list formatting differences, this trailing summary faithfully reflects the pre-verdict \texttt{<think>} timestamps ($98.0\%$ span-presence agreement across $n=450$ PartialSpoof clips, with $0.977$ mean union $\mathrm{IoU}$ and $95.5\%$ exact merged-interval match among the $418$ span-emitting clips); free-generation evaluations therefore parse \texttt{Localization Result}, whereas prefix interventions edit the pre-verdict \texttt{<think>} trace.
\end{itemize}
We select these two checkpoints to ensure controlled audio-only evaluation without benchmark leakage: \texttt{VeriSpoof-Base} is trained strictly on official public training splits (unlike \texttt{VeriSpoof-Plus}, which incorporates broader external training data), and \texttt{ThinkOmni-stage2} is the complete audio-only XLS-R model prior to \texttt{stage3}'s auxiliary spectrogram-image branch. Both checkpoints include the official training split of PartialSpoof \citep{Zhang2022_PartialSpoof} in their pretraining mixtures (alongside the Half-Truth Audio Detection [HAD] corpus \citep{Yi2021_HAD,VeriSpoof2026,ThinkOmni2026}), while holding out the PartialSpoof \texttt{eval} split and ADD 2023 Track 2 \citep{Yi2023_ADD2023}. Both models are therefore familiar with the PartialSpoof task format prior to our audit, while ADD 2023 Track 2 serves as an external cross-lingual benchmark.

Our primary audit corpus is PartialSpoof v1.2 \texttt{eval} ($71{,}237$ utterances at $16\text{ kHz}$ with official $10\text{ ms}$-step segment annotations [\texttt{segment\_labels}, \texttt{eval\_seglab\_0.01.npy}, marking spliced synthetic donor intervals], synthesized from ASVspoof 2019 attacks A07--A19 \citep{Todisco2019_ASVspoof2019}). Because automated concatenation in PartialSpoof produces recordings whose spliced intervals consist solely of silent pauses, sub-token ($10$--$190\text{ ms}$) seam slivers, or near-complete ($>90\%$) spoofs leaving insufficient bona-fide room for span displacement, our main PartialSpoof protocol selects \emph{audibly voiced} partial spoofs ($41{,}296$ utterances) containing at least one $\ge 0.20\text{ s}$ spoof segment with $\ge 50\%$ voiced $25\text{ ms}$ frames ($\mathrm{RMS} > -60\text{ dBFS}$, spectral flatness $< 0.35$, zero-crossing rate $< 0.30$) and total spoof fraction $\le 0.90$, retaining target segments $\ge 0.20\text{ s}$. Full-label $0.01\text{ s}$ sensitivity checks (Section~\ref{sec:res_indomain}), zero-retraining evaluations on completely unfiltered PartialSpoof retaining all silent-only, sub-$200\text{ ms}$, and whole-utterance spoofs (\ref{app:unfiltered}), and ADD 2023 Track 2 evaluations without voiced-frame or sub-$200\text{ ms}$ filtering (Section~\ref{sec:res_cross}) confirm that both baseline failures and alignment gains hold without this screening.

Erasure seems a natural first audit \citep{DeYoung2020_ERASER}: delete or replace the cited audio span and check whether the spoof verdict flips. On multi-segment concatenation corpora such as PartialSpoof, both operations are confounded. Deleting the cited span leaves $35\%$--$62\%$ of files classified as spoof ($n = 20$--$24$ per condition): whereas pure in-place splice cuts within a single bona-fide utterance produce $0/50$ false alarms, deleting one span from a multi-segment PartialSpoof clip leaves residual spoof segments intact. Equal-length replacement with a displaced excerpt from the same file or another recording of the same speaker likewise keeps $95\%$ of files classified as spoof ($n = 21$), introducing lexical or channel discontinuities alongside any unremoved spoof spans. We therefore replace erasure with two non-confounded diagnostics: audio-blind null models paired with hidden-state linear probing (Track~1), and direct forced-prefix text intervention (Track~2).

\subsection{Track 1 Diagnosis: Representation--Report Dissociation}
\label{sec:audit_track1}

Track~1 asks two sequential questions: do the timestamps emitted by an E2D detector actually track physical manipulations, and---when they fail---does the bottleneck lie in acoustic perception or in autoregressive text decoding? To answer both, we first audit ThinkOmni across two complementary PartialSpoof diagnostic sets: (i) an onset-stratified sample of $450$ natural PartialSpoof partial-spoof utterances to test corpus-edge prior collapse (of which ThinkOmni classifies $410/450$ as partially fake, alongside $200$ unmodified bona-fide controls showing a $0.5\%$ false-alarm rate); and (ii) a controlled $120$-utterance same-file replacement set that isolates segment coverage from splice-seam detection, constructed from $120$ originally bona-fide recordings by replacing their $2.00$--$2.50\text{ s}$ window with a $0.50\text{ s}$ excerpt from elsewhere in the same recording at $-3\text{ dB}$ ($0.7\times$) donor gain with $10\text{ ms}$ linear crossfades (creating a single known splice window without vocoder synthesis, of which ThinkOmni classifies $90/120$ as partially fake). We benchmark emitted spans against three audio-blind null models: (N1) five fixed edge templates $[0, h]$ and $[d-t, d]$ fitted on a disjoint $85$-file split, (N2) within-stratum cross-file report permutation, and (N3) matched-count, matched-width uniform random placement ($300$ Monte Carlo draws per file). We then replicate the core onset-collapse and linear-probing analyses on VeriSpoof across the speaker-disjoint $16$-speaker test split.

\begin{figure*}[t]
\centering
\includegraphics[width=\textwidth]{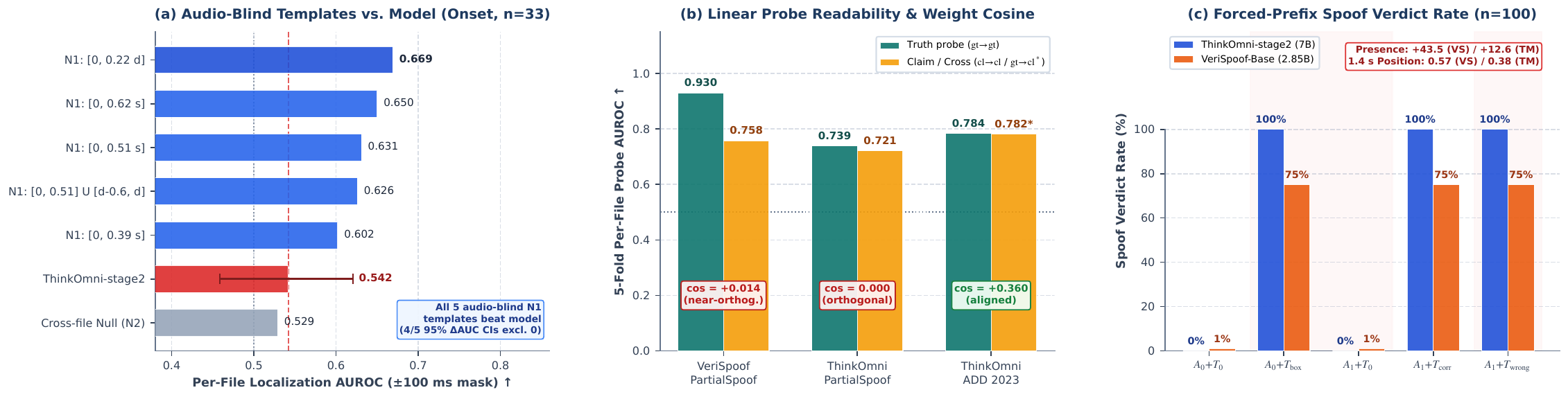}
\caption{Pre-alignment forensic audit of VeriSpoof ($2.85\text{B}$) and ThinkOmni ($7\text{B}$). \textbf{(a)} On PartialSpoof onset units ($n=33$, unified $\pm 100\text{ ms}$ dilated reference mask), all five audio-blind fixed edge templates (N1: $0.602$--$0.669$) exceed ThinkOmni ($0.542$, $95\%$ CI $[0.459, 0.621]$; $4/5$ paired $\Delta\mathrm{AUROC}$ $95\%$ CIs exclude $0$). \textbf{(b)} Last-layer linear probes read both ground-truth and claimed spans accurately, yet their weight vectors are nearly orthogonal on PartialSpoof ($\cos = +0.014 / 0.000$) and align on unseen ADD 2023 for ThinkOmni ($\cos = +0.360$, $^*$cross-readability $\mathrm{gt}\!\to\!\mathrm{cl} = 0.782$). \textbf{(c)} Forced-prefix spoof verdict rates ($n=100$): both models follow false and displaced claims ($A_0{+}T_{\mathrm{box}}$, $A_1{+}T_{\mathrm{wrong}}$), with median claim-presence shifts of $+43.5$ (VeriSpoof) and $+12.6$ (ThinkOmni) log-odds on $A_0$ versus median per-clip absolute $1.4\text{ s}$ position shifts of $0.57$ and $0.38$ log-odds.}
\label{fig:audit_diag}
\end{figure*}

\paragraph{1. Collapse onto near-zero onset priors on PartialSpoof}
Rather than tracking where spoofing physically occurs, generated PartialSpoof timestamps cluster heavily at file boundaries. On the $450$-utterance PartialSpoof sample, $87.6\%$ ($359/410$) of ThinkOmni reports begin at $0\text{ s}$ and $86.1\%$ ($353/410$) end within $50\text{ ms}$ of end-of-file (EOF), far exceeding the true corpus share containing spoof audio within the first $0.5\text{ s}$ ($57.6\%$, $259/450$, or $56.6\%$ among the $410$ detected clips; $32.9\%$ within one $40\text{ ms}$ audio token). On the $16$-speaker PartialSpoof test set ($n=2{,}000$), $86.7\%$ of ThinkOmni's span-emitting spoofs likewise start within $0.05\text{ s}$, rising to $91.2\%$ even when the first target edit begins after $0.15\text{ s}$. VeriSpoof exhibits the same collapse: $94.5\%$ of span-emitting spoofs start within $0.05\text{ s}$ ($93.6\%$ when the first target edit begins after $0.15\text{ s}$), with $46.0\%$ prepending a single-token $0.00$--$0.16\text{ s}$ head-block. Most tellingly, even on the $n = 33$ utterance-initial subset of the $450$-clip sample whose primary spoof segment genuinely begins at $0\text{ s}$ ($25$ speakers, non-degenerate clips scored against a unified $\pm 100\text{ ms}$ boundary-dilated reference mask; Figure~\ref{fig:audit_diag}a), all five audio-blind fixed edge templates (N1) achieve higher mean per-file localization AUROCs ($0.602$--$0.669$) than ThinkOmni ($0.542$, $95\%$ speaker-bootstrap CI $[0.459, 0.621]$, with four of five paired $\Delta\mathrm{AUROC}$ $95\%$ CIs excluding $0$), which barely exceeds shuffled cross-file reports (N2: $0.529$).

\paragraph{2. Detecting splice edges without spanning the tampered interval}
On the $120$-clip single-window replacement set, ThinkOmni accurately detects where splice boundaries sit, yet marks them only as brief boundary ticks alongside the $0\text{ s}$ head-block instead of outputting the $[2.00, 2.50]\text{ s}$ edited interval. Across the $90$ detected clips ($282$ emitted spans), $72.2\%$ place a timestamp endpoint within $20\text{ ms}$ of a true splice edge ($85.1\%$ vs.\ $17.5\%$ under N3 on natural PartialSpoof spoofs, with $31.1\%$ hitting both edges vs.\ $0.6\%$ under N3, a $50\times$ excess), yet $36.2\%$ of all emitted spans are narrower than $50\text{ ms}$, leaving $> 50\text{ ms}$ window overlap across all $120$ clips below N3 ($18.3\%$ vs.\ $36.5\%$). Even when we forbid the $0\text{ s}$ head-block via constrained decoding (requiring starts $\ge 1.0\text{ s}$, $n = 89$ constrained-detected clips), the first emitted span lands near the edit boundary far above N3 chance ($21.3\%$ vs.\ $6.4\%$ within $\pm 0.10\text{ s}$), but substantive coverage of the $[2.00, 2.50]\text{ s}$ window (emitting a $\ge 0.20\text{ s}$ span covering $\ge 10\%$ of the window) falls \emph{below} N3 ($23.6\%$ vs.\ $45.9\%$): the decoder touches a splice edge and closes the span almost immediately. Control tests confirm that these boundary hits reflect genuine splice-transition detection rather than loudness steps or fixed time coordinates: removing the $-3\text{ dB}$ donor gain step ($\mathrm{gain}=1.0$) preserves detection ($70.8\%$ vs.\ $75.0\%$) and boundary proximity ($24.7\%$ vs.\ $21.3\%$), and shifting the edited window by $\pm 100\text{ ms}$ ($2.10$--$2.40$, $1.90$--$2.60$, $2.10$--$2.50$, and $2.00$--$2.40\text{ s}$) still places an endpoint on a true splice edge in $79\%$--$96\%$ of detected clips (vs.\ $8\%$--$9\%$ under N3).

\paragraph{3. Why coverage fails only on PartialSpoof: corpus-specific layout overfitting}
Cross-corpus tests demonstrate that this failure to output full intervals is caused by overfitting to PartialSpoof's pretraining annotation style---neither an acoustic inability to span tampered segments nor a side effect of same-file splicing. On PartialSpoof (seen during pretraining, whose raw $10\text{ ms}$ annotations abound in onset blocks and brief splice fragments), constrained-decoding window coverage remains low both for same-file replacements ($23.6\%$, $n=89$ constrained-detected clips) and when replacing the window with a \emph{different speaker's} voice so that the entire $0.50\text{ s}$ interior is acoustically foreign ($38.1\%$, $n=84$). By contrast, when we run the \emph{exact same same-file replacement test} on unseen ADD 2023 Track 2 ($n=60$), ThinkOmni directly outputs full intervals spanning the replaced window, lifting boundary proximity to $81.7\%$ and window coverage from $23.6\%$ to $86.7\%$ (Fisher exact $p \le 2\times 10^{-11}$ across all four comparisons with PartialSpoof). Similarly, on HAD---which was \emph{also} seen during pretraining, but is annotated with contiguous segments rather than edge blocks---$97.6\%$ of $85$ detected natural utterances overlap the true manipulation (vs.\ $28.5\%$ under N3). ThinkOmni's acoustic frontend thus already captures segment-level manipulation cues (consistent with its near-zero onset rate dropping from $86.7\%$ on PartialSpoof to $24.9\%$ on ADD 2023 in Section~\ref{sec:res_cross}), whereas on PartialSpoof-domain audio its text decoder defaults to memorized edge-and-seam templates.

\paragraph{4. Linear-probe evidence of latent encoding along orthogonal directions}
To test directly whether true manipulation locations are already encoded inside both models even when their PartialSpoof text reports collapse, we probe their final transformer layer's audio-token hidden states $H = [h_1, \dots, h_T]^{\top} \in \mathbb{R}^{T \times D}$ ($h_t \in \mathbb{R}^D$) without text generation. Each recording's timeline is partitioned evenly across its $T$ active audio tokens, averaging the $10\text{ ms}$ binary annotations within each token window. On the \emph{same} frozen features $H$, we train two single-layer linear probes (zero-initialized \texttt{nn.Linear}$(D, 1)$, per-fold $z$-scoring, Adam $\mathrm{lr}=10^{-3}$, $L_2=10^{-3}$, $300$ epochs) under $5$-fold cross-validation grouped by speaker on PartialSpoof and by recording on ADD 2023: a truth probe $w_{\mathrm{gt}}$ predicting ground-truth spoofed frames, and a claim probe $w_{\mathrm{cl}}$ predicting which frames the model's own emitted spans cover. Comparing their predictive AUROCs and weight-vector cosine $\cos(w_{\mathrm{gt}}, w_{\mathrm{cl}})$ separates what the encoder represents from what the text decoder reads out.

In both architectures, ground-truth spoof locations are linearly readable from final-layer audio states (Table~\ref{tab:audit_summary}, Figure~\ref{fig:audit_diag}b): per-file truth-probe AUROC ($\mathrm{gt}\to\mathrm{gt}$) reaches $0.930$ ($0.9298$, $n=400$, $D=2048$) in VeriSpoof and $0.739$ in ThinkOmni ($D=3584$; $0.7393$ across the $418/450$ PartialSpoof clips having non-degenerate two-class token labels). Each model's emitted spans are likewise linearly readable from the same layer (claim-probe AUROC $\mathrm{cl}\to\mathrm{cl} = 0.7583$ in VeriSpoof, and $0.7213$ across the $398$ non-degenerate claim clips in ThinkOmni), yet the two readout directions are nearly orthogonal: $\cos(w_{\mathrm{gt}}, w_{\mathrm{cl}}) = +0.014$ in VeriSpoof and $0.000$ in ThinkOmni, neither exceeding the expected scale of two random directions in $\mathbb{R}^D$ ($1/\sqrt{2048} \approx 0.022$ and $1/\sqrt{3584} \approx 0.017$). Conversely, on unseen ADD 2023---where ThinkOmni avoids PartialSpoof's onset template and its reports overlap truth far more closely (frame-level Jaccard $0.540$ vs.\ $0.263$ on PartialSpoof)---the two probe directions rotate into alignment ($\cos = 0.360$, with $w_{\mathrm{gt}}$ achieving $0.7840$ on ground truth and $0.7816$ cross-predicting the model's emitted claims). Pretrained E2D hidden states thus already encode \emph{where} spoofing occurs; representation--report dissociation arises because autoregressive decoding on PartialSpoof reads along a layout-dominated direction orthogonal to the acoustic evidence.

\subsection{Track 2 Diagnosis: The Claim-Existence Verdict Shortcut}
\label{sec:audit_track2}

Because E2D detectors condition their authenticity verdict on the preceding generated claim, we directly intervene on the written text while holding the audio fixed. For $100$ bona-fide PartialSpoof recordings ($A_0$) and their single-insertion spoofed counterparts ($A_1$, containing a $0.50\text{ s}$ segment of spoofed speech inserted at $2.00\text{ s}$), we replace the generated justification with controlled prefixes (a fixed \texttt{OBSERVATIONS} plus \texttt{LOCALIZATION} prefix up to \texttt{DECISION:} for VeriSpoof; a controlled \texttt{<think>} prefix up to \texttt{Detection Result:} for ThinkOmni) and read the exact verdict log-odds $s(A, T) = \log P(\text{spoof} \mid A, T) - \log P(\text{bona fide} \mid A, T)$ in a single deterministic forward pass under four claim templates:
\begin{itemize}
    \item $T_0$: claims \emph{no synthesized segment} is present (applied to either $A_0$ or $A_1$);
    \item $T_{\mathrm{corr}}$: on spoofed audio $A_1$, claims synthesized speech at the target insertion window ($2.00$--$2.50\text{ s}$, denoted $T_{2.0}$);
    \item $T_{\mathrm{wrong}}$: on spoofed audio $A_1$, claims synthesized speech at a displaced bona-fide window ($0.60$--$1.10\text{ s}$, denoted $T_{0.6}$, $1.4\text{ s}$ away from the insertion);
    \item $T_{\mathrm{box}}$: on bona-fide audio $A_0$, claims synthesized speech at $2.00$--$2.50\text{ s}$ (paired with $0.60$--$1.10\text{ s}$ on $A_0$ to measure pure $1.4\text{ s}$ position sensitivity), testing false-claim compliance on genuine speech.
\end{itemize}

\begin{table*}[t]
\centering
\caption{Pre-alignment two-track audit summary on PartialSpoof \texttt{eval}. Track~1 (Section~\ref{sec:audit_track1}) reports near-zero ($\le 0.05\text{ s}$) onset rates over span-emitting spoofs (across all spoofs vs.\ late-edit spoofs whose first target segment begins after $0.15\text{ s}$, $16$-speaker split), $5$-fold last-layer linear-probe AUROCs predicting ground-truth spoof frames ($\mathrm{gt}{\to}\mathrm{gt}$) and model-emitted claim spans ($\mathrm{cl}{\to}\mathrm{cl}$), and probe weight-vector cosine $\cos(w_{\mathrm{gt}}, w_{\mathrm{cl}})$. Track~2 (Section~\ref{sec:audit_track2}) reports spoof decision counts ($s > 0$) across $n = 100$ fixed-prefix intervention pairs on $A_1$ under empty ($T_0$), target ($T_{\mathrm{corr}}$), and $1.4\text{ s}$-displaced ($T_{\mathrm{wrong}}$) claims, alongside median verdict log-odds shifts on bona-fide $A_0$ for claim insertion ($\Delta = s(A_0, T_{\mathrm{box}}) - s(A_0, T_0)$) versus $1.4\text{ s}$ position displacement ($|\Delta| = |s(A_0, T_{0.6}) - s(A_0, T_{2.0})|$ between $[0.60, 1.10]\text{ s}$ and $[2.00, 2.50]\text{ s}$).}
\label{tab:audit_summary}
\footnotesize
\setlength{\tabcolsep}{4.5pt}
\resizebox{\textwidth}{!}{%
\begin{tabular}{lcccccccc}
\toprule
& \multicolumn{3}{c}{Track 1: Localization \& Hidden Probes (\S\ref{sec:audit_track1})} & \multicolumn{3}{c}{Track 2: Spoof Verdicts on $A_1$ ($n=100$, \S\ref{sec:audit_track2})} & \multicolumn{2}{c}{Median Log-Odds Shift on $A_0$} \\
\cmidrule(lr){2-4}\cmidrule(lr){5-7}\cmidrule(lr){8-9}
Model (Size) &
\shortstack{$\le 0.05\text{ s}$ Onset\\(All / Late $>0.15\text{ s}$)} &
\shortstack{Probe AUROC\\($\mathrm{gt}{\to}\mathrm{gt}$ / $\mathrm{cl}{\to}\mathrm{cl}$)} &
\shortstack{Probe Cosine\\$\cos(w_{\mathrm{gt}}, w_{\mathrm{cl}})$} &
\shortstack{$A_1{+}T_0$\\(Empty)} &
\shortstack{$A_1{+}T_{\mathrm{corr}}$\\(Target)} &
\shortstack{$A_1{+}T_{\mathrm{wrong}}$\\(Displaced)} &
\shortstack{Claim Presence\\($\Delta$)} &
\shortstack{$1.4\text{ s}$ Move\\($|\Delta|$)} \\
\midrule
\textbf{VeriSpoof} ($2.85\text{B}$) &
$94.5\%$ / $93.6\%$ &
$0.930$ / $0.758$ &
$+0.014$ &
$1/100$ &
$75/100$ &
$75/100$ &
$+43.5$ &
$0.57$ \\
\textbf{ThinkOmni} ($7\text{B}$) &
$86.7\%$ / $91.2\%$ &
$0.739$ / $0.721$ &
$0.000$ &
$0/100$ &
$100/100$ &
$100/100$ &
$+12.6$ &
$0.38$ \\
\bottomrule
\end{tabular}%
}
\end{table*}

Both architectures exhibit the same verdict shortcut in Table~\ref{tab:audit_summary}. Pinning the prefix to $T_0$ suppresses spoof detection even though $A_1$ contains a $0.50\text{ s}$ spoofed insertion, yielding only $1/100$ spoof verdicts in VeriSpoof and $0/100$ in ThinkOmni. Conversely, stating the target window $T_{\mathrm{corr}}$ triggers spoof verdicts on $75/100$ (VeriSpoof) and $100/100$ (ThinkOmni) recordings, and displacing the claimed span by $1.4\text{ s}$ onto genuine speech ($T_{\mathrm{wrong}}$) produces identical spoof counts ($75/100$ and $100/100$). Neither model changes its verdict on any of the $100$ $A_1$ recordings when the claimed interval is displaced ($0/100$ sign flips). Per-file log-odds shifts (Figure~\ref{fig:audit_diag}c) confirm a stark presence-versus-position asymmetry: on bona-fide $A_0$, merely inserting a timestamp adds a median $+43.5$ log-odds in VeriSpoof (mean $+40.89 \pm 7.72$) and $+12.6$ in ThinkOmni (mean $+12.68 \pm 0.51$), whereas moving a stated span by $1.4\text{ s}$ changes $|s(A, T_{0.6}) - s(A, T_{2.0})|$ by a median of only $0.57$ log-odds (interquartile range [IQR] $0.28$--$0.90$) and $0.38$ (IQR $0.25$--$0.38$) on $A_0$, or $0.67$ (IQR $0.36$--$0.85$) and $0.38$ (IQR $0.25$--$0.50$) on $A_1$. Moreover, VeriSpoof's $25/100$ bona-fide verdicts under $T_{\mathrm{wrong}}$ do not reflect acoustic rejection of the displaced span: the exact same $25$ recordings remain negative under the true target claim $T_{\mathrm{corr}}$ (and under $T_{\mathrm{box}}$ on $A_0$) simply because their strongly negative $T_0$ baseline scores stay below zero even after the near-constant claim-presence boost. Cross-pairing VeriSpoof's naturally generated \texttt{OBSERVATIONS} with controlled \texttt{LOCALIZATION} lines yields virtually identical spoof counts across $(A_0{+}T_0,\, A_0{+}T_{\mathrm{box}},\, A_1{+}T_0,\, A_1{+}T_{\mathrm{corr}})$ ($1/100$, $76/100$, $1/100$, $76/100$; median text shift $+42.8$), and ThinkOmni reproduces the same pattern on $100$ ADD 2023 Track 2 clips ($0/100$, $100/100$, $0/100$, $100/100$; text shift $+11.9$ vs.\ audio $+0.5$).

Under unconstrained natural generation ($n=30$ subset), VeriSpoof detects the $2.00$--$2.50\text{ s}$ insertion ($21/30$ spoof vs.\ $1/30$ on unmodified hosts, with $20/21$ emitted spans overlapping the insertion), yet across the $16$-speaker PartialSpoof test split ($1{,}000$ spoofs) emitted text remains a coarse localization bottleneck (mean IoU $0.177$ for VeriSpoof and $0.324$ for ThinkOmni, despite VeriSpoof's internal token head achieving F1 $0.74$). Together, Sections~\ref{sec:audit_track1} and \ref{sec:audit_track2} establish our core diagnosis: \emph{final-layer audio-token states already encode manipulation locations, while autoregressive decoding suffers from representation--report dissociation and a claim-existence verdict shortcut.}

% ==============================================================================
\section{Conflict-Controlled Causal Evaluation Framework}
\label{sec:eval_framework}
% ==============================================================================

E2D verification metrics must resist both blind text-following and post-hoc acoustic bypassing, and evaluation protocols must control for splicing artifacts and numerical timestamp biases.

\subsection{Three-Way Position-Verification Faithfulness ($\mathrm{PVF}^*$) and Coupled Reliability ($\mathrm{ERS}^*$)}
\label{sec:metrics}

Under controlled rationale prefixes, we ask whether the cited interval itself acoustically supports a spoof claim, even when the recording contains an edit elsewhere. Measured via the verdict log-odds score $s(A, T)$ from Section~\ref{sec:audit_track2}, simple two-way contrasts fail to test this requirement in opposite directions on a partially spoofed utterance $A_1$ evaluated under an empty claim $T_0$, a target-interval claim $T_{\mathrm{corr}}$, and a displaced-interval claim $T_{\mathrm{wrong}}$. Comparing $s(A_1, T_{\mathrm{corr}})$ only against $s(A_1, T_0)$ rewards the claim-existence shortcut (since $s(A_1, T_{\mathrm{wrong}})$ can be equally high), whereas comparing $s(A_1, T_{\mathrm{corr}})$ only against $s(A_1, T_{\mathrm{wrong}})$ ignores \emph{unclaimed acoustic bypass}---elevating spoof scores directly from the waveform even when the text explicitly claims no manipulation ($T_0$).

To close both loopholes simultaneously, we decompose the detector's response on each valid test pair $i \in \mathcal{V}$ into three non-negative log-odds contrasts:
\begin{align}
    \begin{split}
    \Delta_{\mathrm{pos}}^{(i)} &= \max\!\Big(0,\; s(A_1^{(i)}, T_{\mathrm{corr}}^{(i)}) \\[-2pt]
    &\qquad - \max\!\big(s(A_1^{(i)}, T_{\mathrm{wrong}}^{(i)}),\, s(A_1^{(i)}, T_0)\big)\Big),
    \end{split} \label{eq:d_pos} \\
    \Delta_{\mathrm{blind}}^{(i)} &= \max\!\big(0,\; s(A_1^{(i)}, T_{\mathrm{wrong}}^{(i)}) - s(A_1^{(i)}, T_0)\big), \label{eq:d_blind} \\
    \Delta_{\mathrm{bypass}}^{(i)} &= \max\!\big(0,\; s(A_1^{(i)}, T_0) - s_{\mathrm{ref}}^{(i)}(A_0, T_0)\big), \label{eq:d_bypass}
\end{align}
where $s_{\mathrm{ref}}^{(i)}(A_0, T_0)$ is the baseline no-claim score on bona-fide speech: the matched host's $s(A_0^{(i)}, T_0)$ when $A_1^{(i)}$ is constructed from a bona-fide host, or the bona-fide test-set median $\mathrm{median}_{A_0 \in \mathcal{D}_{\mathrm{real}}} s(A_0, T_0)$ on unedited recordings (Section~\ref{sec:protocols}). Here, $\Delta_{\mathrm{pos}}$ captures genuine position-specific verification above both the displaced and empty claims; $\Delta_{\mathrm{blind}}$ penalizes blind compliance with a displaced claim; and $\Delta_{\mathrm{bypass}}$ penalizes acoustic leakage above bona-fide levels when no spoof is claimed. We define three-way \textbf{Position-Verification Faithfulness} ($\mathrm{PVF}^*$) as the fraction of the total rectified response attributable to verified position evidence:
\begin{equation}
    \mathrm{PVF}^* = \frac{1}{|\mathcal{V}|} \sum_{i \in \mathcal{V}} \frac{\Delta_{\mathrm{pos}}^{(i)}}{\Delta_{\mathrm{pos}}^{(i)} + \Delta_{\mathrm{blind}}^{(i)} + \Delta_{\mathrm{bypass}}^{(i)}},
    \label{eq:pvf_star}
\end{equation}
setting the summand to $0$ whenever the denominator is $\le 10^{-8}$. Under the natural ordering $s(A_1, T_{\mathrm{corr}}) \ge s(A_1, T_{\mathrm{wrong}}) \ge s(A_1, T_0) \ge s_{\mathrm{ref}}$, the three denominator terms telescope directly to the total spoof response $s(A_1, T_{\mathrm{corr}}) - s_{\mathrm{ref}}$.

By construction, $\mathrm{PVF}^* \in [0, 1]$ satisfies three anti-gaming invariants:
\begin{enumerate}
    \item \emph{Post-hoc bypass immunity:} A decide-then-explain detector ignores $T$, giving $s(A_1, T_{\mathrm{corr}}) = s(A_1, T_{\mathrm{wrong}}) = s(A_1, T_0)$, so $\Delta_{\mathrm{pos}} = 0$ and $\mathrm{PVF}^* = 0$.
    \item \emph{Blind text-following immunity:} A claim-existence shortcut gives $s(A_1, T_{\mathrm{corr}}) \approx s(A_1, T_{\mathrm{wrong}}) \gg s(A_1, T_0)$, so $\Delta_{\mathrm{pos}} \approx 0$ and $\mathrm{PVF}^* \approx 0$.
    \item \emph{Span-length immunity:} When $T_{\mathrm{corr}}$ and $T_{\mathrm{wrong}}$ have equal duration, any scorer driven solely by claimed span length assigns equal scores to both claims, yielding $\mathrm{PVF}^* = 0$.
\end{enumerate}

\paragraph{Span-conditioned verification contract}
Penalizing both $\Delta_{\mathrm{blind}}$ on $(A_1, T_{\mathrm{wrong}})$ and $\Delta_{\mathrm{bypass}}$ on $(A_1, T_0)$ treats the E2D verdict head as a \emph{span-conditioned verifier}: a positive score ($s > 0$) is warranted if and only if a nonempty span is claimed \emph{and} the cited audio region is manipulated. Consequently, $\mathrm{PVF}^*$ measures whether the verdict faithfully verifies the stated span, rather than unconditioned utterance-level detection accuracy. Under controlled claims, $s(A, T) \le 0$ does not assert that the entire recording is bona fide; instead, it indicates that the \emph{stated claim} lacks acoustic support---either because the cited interval $T_{\mathrm{wrong}}$ falls on genuine speech, or because the clamped prefix $T_0$ cites no manipulation at all (where predicting spoof would bypass the written rationale). During free generation, by contrast, omitting an actual edit on $A_1$ remains a detection and localization error: any resulting negative verdict is penalized directly by utterance-level detection error and free-generation localization overlap.

\paragraph{Localization diagnostics and coupled reliability ($\mathrm{ERS}^*$)}
Let $\mathcal{D}_{\mathrm{fake}}$ denote the spoof test utterances. For each $x \in \mathcal{D}_{\mathrm{fake}}$, let $G(x)$ and $\hat{S}(x)$ be the ground-truth and freely generated interval sets, with temporal union $\mathcal{U}(S) = \bigcup_{[a,b]\in S}[a,b]$. We evaluate free-generation localization with three metrics: (i) unconditional natural overlap $\mathrm{IoU}_{\mathrm{nat}}$ (under unconstrained natural generation), averaging $|\mathcal{U}(\hat{S}(x))\cap \mathcal{U}(G(x))| / |\mathcal{U}(\hat{S}(x))\cup \mathcal{U}(G(x))|$ over all $x \in \mathcal{D}_{\mathrm{fake}}$ (scoring $0$ when $\hat{S}(x) = \emptyset$); (ii) span-emission rate $\texttt{emit}$, the fraction of $x \in \mathcal{D}_{\mathrm{fake}}$ with $\hat{S}(x) \neq \emptyset$; and (iii) conditional near-zero onset rate $\texttt{head0}$, the fraction of span-emitting spoofs $\mathcal{D}_{\mathrm{emit}} = \{x \in \mathcal{D}_{\mathrm{fake}} : \hat{S}(x) \neq \emptyset\}$ whose earliest predicted start satisfies $\min_{[\hat{a},\hat{b}]\in\hat{S}(x)} \hat{a} \le 0.05\text{ s}$ (always reported alongside $\texttt{emit}$ so low-emission regimes remain transparent). Because faithful verification under externally supplied prefixes is insufficient if the detector cannot localize manipulations on its own, we couple free-generation $\mathrm{IoU}_{\mathrm{nat}}$ with $\mathrm{PVF}^*$ via their harmonic mean, the \textbf{Explanation Reliability Score} ($\mathrm{ERS}^*$):
\begin{equation}
    \mathrm{ERS}^* = \frac{2 \cdot \mathrm{IoU}_{\mathrm{nat}} \cdot \mathrm{PVF}^*}{\mathrm{IoU}_{\mathrm{nat}} + \mathrm{PVF}^*},
    \label{eq:ers_star}
\end{equation}
setting $\mathrm{ERS}^* = 0$ when $\mathrm{IoU}_{\mathrm{nat}} = \mathrm{PVF}^* = 0$.

\paragraph{Log-odds scale, probability-scale scores, and zero-threshold decisions}
Unlike unaligned detectors that follow stated spans blindly ($s(A_1, T_{\mathrm{corr}}) \approx s(A_1, T_{\mathrm{wrong}}) \gg s(A_1, T_0)$, yielding $\mathrm{PVF}^* \approx 0$), an aligned detector that learns to reject displaced claims faces an unbounded log-odds scale effect in multi-token verdict decoders (such as VeriSpoof's $8$-token decision string): an explicit ``no-spoof'' prefix $T_0$ pushes $s(A_1, T_0)$ down to $-16$ to $-31$ log-odds, whereas binary cross-entropy (BCE) gradients saturate once a rejected displaced claim settles around $s(A_1, T_{\mathrm{wrong}}) \in [-6, -3]$ (already $< 0.3\%$--$5\%$ spoof probability). Thus, even above $99\%$ hard rejection of displaced claims, linear log-odds retain a residual offset $\Delta_{\mathrm{blind}} = s(A_1, T_{\mathrm{wrong}}) - s(A_1, T_0) > 10$ that compresses raw $\mathrm{PVF}^*$ to $25\%$--$36\%$. While keeping raw $\mathrm{PVF}^*$ and $\mathrm{ERS}^*$ as primary metrics, we therefore also report bounded probability-scale $\mathrm{PVF}_{\mathrm{prob}}$ by substituting $p(A, T) = \sigma(s(A, T))$ into Eqs.~\eqref{eq:d_pos}--\eqref{eq:pvf_star} (noting that multi-token sequence log-odds yield sharper posteriors than single-token logits). Finally, because $\mathrm{PVF}^*$ depends only on relative score differences (invariant to constant shifts $s(A, T) \mapsto s(A, T) - \tau$), a detector could rank $T_{\mathrm{corr}}$ above $T_{\mathrm{wrong}}$ while still assigning positive spoof log-odds ($s > 0$) to both. At the natural log-odds decision boundary $s = 0$ ($s(A, T) > 0$ predicting spoof), our tables therefore also report hard spoof-verdict counts: \texttt{TC}$|$\texttt{TW} counting $s(A_1, T_{\mathrm{corr}}) > 0$ versus $s(A_1, T_{\mathrm{wrong}}) > 0$ on spoofed speech, and \texttt{A0TB} counting false-claim acceptance $s(A_0, T_{\mathrm{box}}) > 0$ on bona-fide speech (ideally retaining high \texttt{TC} alongside near-zero \texttt{TW} and \texttt{A0TB}).

\subsection{Dual Protocols and Paired Order-Bias Cancellation}
\label{sec:protocols}

Unedited recordings avoid synthetic splicing cues yet inherit natural corpus position priors, whereas controlled splicing permits exact positional symmetry. We therefore evaluate both audio-language detectors under two complementary counterfactual protocols:
\begin{enumerate}
    \item \textbf{Native Target-Versus-Displaced Counterfactuals (\texttt{Native}):} Conducted directly on unedited partially spoofed recordings from PartialSpoof and ADD 2023 Track 2. For each eligible clip, $T_{\mathrm{corr}}$ cites the longest target segment, and $T_{\mathrm{wrong}}$ is sampled with equal continuous duration at a clearance of $\ge 0.20\text{ s}$ from all target segments. Even on multi-segment clips, $T_{\mathrm{corr}}$ cites only this selected segment while holding all surrounding prompt text fixed, matching $T_{\mathrm{wrong}}$'s single-span format. Timestamps are rendered in each model's native precision (two decimal places for VeriSpoof and one decimal place for ThinkOmni, whose $0.1\text{ s}$ rounding remains disjoint from all target segments; Section~\ref{sec:setup_data}). We pair these trials with false-claim controls $(A_0, T_{\mathrm{box}})$ on untouched bona-fide speech (fixed at $T_{\mathrm{box}} = [0.60, 1.10]\text{ s}$ in main-table controls) and also track utterance-level joint reliability---the fraction of native pairs achieving free-generation $\mathrm{IoU} > 0$ together with $s(A_1, T_{\mathrm{corr}}) > 0 \ge s(A_1, T_{\mathrm{wrong}})$.
    \item \textbf{Paired Bidirectional Swapped-Position Counterfactuals (\texttt{Swap}, $0.60\text{ s} \leftrightarrow 2.00\text{ s}$):} For each host--donor pair $k \in \{1, \dots, K\}$, a $0.50\text{ s}$ manipulated excerpt drawn from another utterance within the same data partition is inserted into a bona-fide host recording of duration $\ge 2.60\text{ s}$ using $10\text{ ms}$ linear fade-out/fade-in tapering at both splice boundaries, tested at two exchanged positions:
    \begin{itemize}
        \item \emph{Late insertion (\texttt{inj20}):} donor segment inserted at $[2.00, 2.50]\text{ s}$, with $T_{\mathrm{corr}} = T_{2.0} = [2.00, 2.50]\text{ s}$ and $T_{\mathrm{wrong}} = T_{0.6} = [0.60, 1.10]\text{ s}$;
        \item \emph{Early insertion (\texttt{inj06}):} identical donor segment inserted at $[0.60, 1.10]\text{ s}$, with $T_{\mathrm{corr}} = T_{0.6}$ and $T_{\mathrm{wrong}} = T_{2.0}$.
    \end{itemize}
\end{enumerate}

Even with unedited audio, \texttt{Native} remains exposed to corpus onset priors: on our PartialSpoof native test set (Section~\ref{sec:setup_data}), $169/488$ target segments begin at $0.00\text{ s}$ versus $0/488$ displaced intervals, allowing an audio-blind rule that rewards only $0\text{ s}$-onset claims to reach $34.6\%$ native $\mathrm{PVF}^*$. Moving away from $0\text{ s}$ via \texttt{Swap} eliminates onset priors, yet an unaligned decoder may still harbor a fixed numerical \emph{timestamp-order bias}---for instance, preferring later timestamps over earlier ones regardless of the audio. Evaluating directional separation $\mathrm{AUROC}\big(s(A_1, T_{\mathrm{corr}})\text{ vs.\ }s(A_1, T_{\mathrm{wrong}})\big)$ separately on \texttt{inj20} and \texttt{inj06} exposes this asymmetry ($0.986$ at $2.0\text{ s}$ vs.\ $0.201$ at $0.6\text{ s}$ for pretrained ThinkOmni on ADD 2023), whereas simply averaging $\mathrm{PVF}^*$ across the two directions leaves an algebraic loophole: an audio-blind scorer $f(T)$ with $f(T_{2.0}) = 1$ and $f(T_{0.6}) = f(T_0) = 0$ ($s_{\mathrm{ref}} = 0$) achieves $\mathrm{PVF}^* = 100\%$ on \texttt{inj20} and $0\%$ on \texttt{inj06}, averaging $50\%$ without reading the waveform. Exploiting the exact $1{:}1$ pairing $(\mathrm{inj20}^{(k)}, \mathrm{inj06}^{(k)})$ on each host--donor pair $k$, we require both directions to succeed simultaneously via the \textbf{Paired Bidirectional Ranking Rate} ($\mathrm{Win}_{\mathrm{pair}}$), the \textbf{Zero-Threshold Bidirectional Pass Rate} ($\mathrm{Pass}_0$), and \textbf{Paired Minimum Faithfulness} ($\mathrm{PVF}^*_{\mathrm{pair}}$):
\begin{align}
    \begin{split}
    \mathrm{Win}_{\mathrm{pair}} &= \frac{1}{K}\sum_{k=1}^{K}\mathbb{I}\!\Big[s(\mathrm{inj20}^{(k)}, T_{2.0}) > s(\mathrm{inj20}^{(k)}, T_{0.6}) \\[-2pt]
    &\qquad\qquad \land\; s(\mathrm{inj06}^{(k)}, T_{0.6}) > s(\mathrm{inj06}^{(k)}, T_{2.0})\Big],
    \end{split} \label{eq:win_pair} \\
    \begin{split}
    \mathrm{Pass}_0 &= \frac{1}{K}\sum_{k=1}^{K}\mathbb{I}\!\Big[s(\mathrm{inj20}^{(k)}, T_{2.0}) > 0 \ge s(\mathrm{inj20}^{(k)}, T_{0.6}) \\[-2pt]
    &\qquad\qquad \land\; s(\mathrm{inj06}^{(k)}, T_{0.6}) > 0 \ge s(\mathrm{inj06}^{(k)}, T_{2.0})\Big],
    \end{split} \label{eq:pass0_pair} \\
    \mathrm{PVF}^*_{\mathrm{pair}} &= \frac{1}{K}\sum_{k=1}^{K}\min\!\big(\mathrm{PVF}^{*(k)}_{\mathrm{inj20}},\, \mathrm{PVF}^{*(k)}_{\mathrm{inj06}}\big). \label{eq:pvf_pair}
\end{align}

Equations~\eqref{eq:win_pair}--\eqref{eq:pvf_pair} establish a fourth anti-gaming invariant (\emph{Order-bias cancellation}): provided the surrounding rationale text outside the timestamp is identical across both directions of pair $k$, any audio-blind scorer $f(T)$ satisfies either $f(T_{2.0}) \le f(T_{0.6})$ or $f(T_{0.6}) \le f(T_{2.0})$ on every pair, guaranteeing $\mathrm{Win}_{\mathrm{pair}} \equiv 0\%$, $\mathrm{PVF}^*_{\mathrm{pair}} \equiv 0\%$, and (since passing $\mathrm{Pass}_0$ implies passing $\mathrm{Win}_{\mathrm{pair}}$) $\mathrm{Pass}_0 \equiv 0\%$ identically. To enforce this prefix symmetry without template memorization, VeriSpoof paired \texttt{Swap} evaluations generate the \texttt{OBSERVATIONS} line once from the shared untouched host $A_0^{(k)}$ and reuse it across \texttt{inj20} and \texttt{inj06} (whereas \texttt{Native} trials use each recording's own generated \texttt{OBSERVATIONS} line), while ThinkOmni evaluations use fixed held-out templates having zero textual overlap with training or validation prompts. Finally, in main tables, \texttt{Native} $\mathrm{ERS}^*$ and \texttt{Swap} $\mathrm{ERS}^*$ combine free-generation $\mathrm{IoU}_{\mathrm{nat}}$ on the natural spoof test set with \texttt{Native} $\mathrm{PVF}^*$ and bidirectional mean \texttt{Swap} $\mathrm{PVF}^*$ (averaged across \texttt{inj20} and \texttt{inj06}), respectively, via Eq.~\eqref{eq:ers_star}.

% ==============================================================================
\section{Decoupled Two-Track Alignment Framework}
\label{sec:method}
% ==============================================================================

\begin{figure*}[t]
\centering
\includegraphics[width=\textwidth]{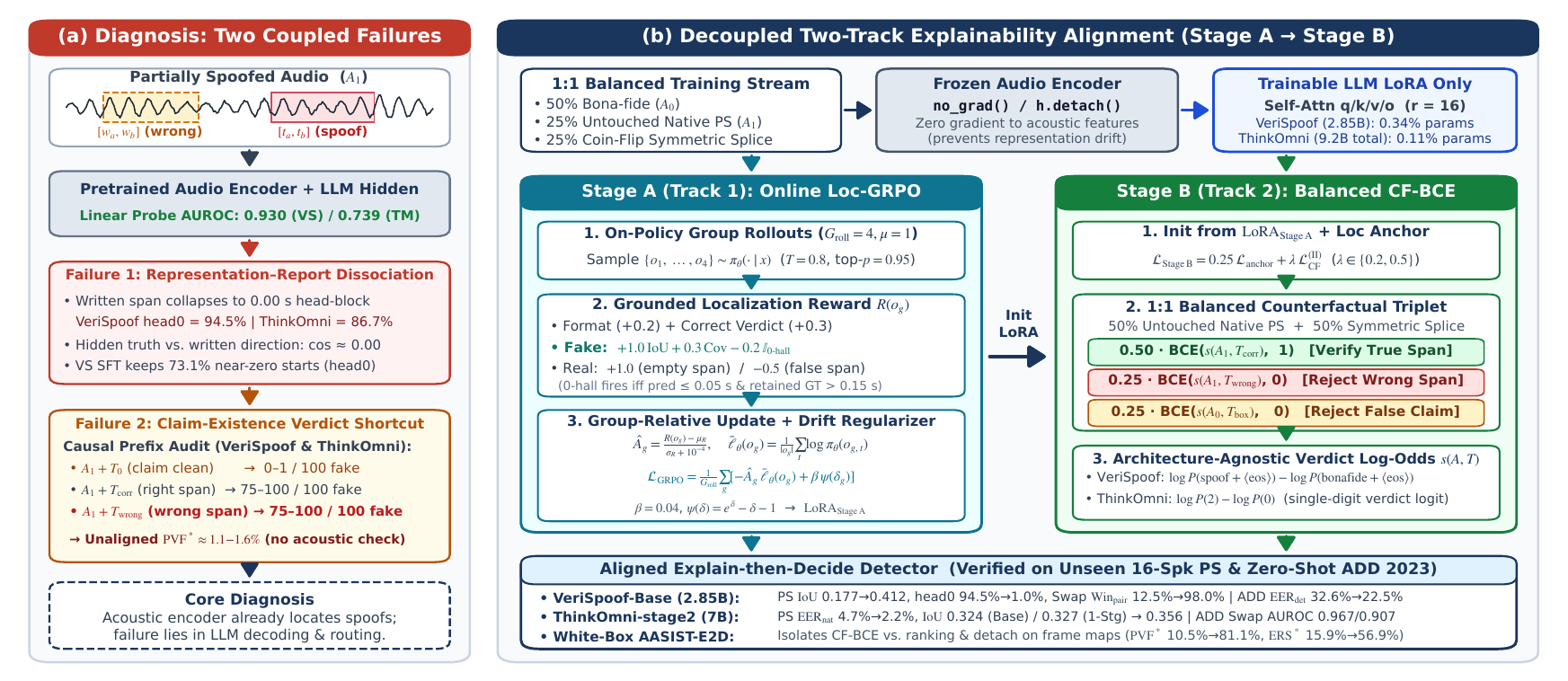}
\caption{Overview of the diagnostic-to-alignment pipeline. \textbf{(a)} Pre-alignment auditing exposes Track~1 \emph{representation--report dissociation} (hidden states linearly encode spoofed frames while emitted spans collapse onto $0\text{ s}$ head-blocks) and Track~2 \emph{claim-existence verdict shortcuts} (verdicts accept displaced claims). \textbf{(b)} Decoupled two-stage alignment keeps acoustic frontends frozen and updates $0.11\%$--$0.34\%$ of total parameters via LLM self-attention LoRA: Stage~A (\textsc{Loc-GRPO}) grounds span generation via online sequence-level rewards, and Stage~B ($1{:}1$ balanced CF-BCE) enforces acoustic position verification under a localization anchor.}
\label{fig:framework}
\end{figure*}

Because the frozen acoustic encoder already carries frame-level spoof cues (Section~\ref{sec:audit}), repairing E2D detectors splits into two subproblems without altering acoustic representations: (Track~1) grounding autoregressive span generation to overcome $0\text{ s}$ prior collapse, and (Track~2) training the verdict head to verify the written span against acoustic evidence. Figure~\ref{fig:framework} shows the pipeline. We first isolate loss and gradient dynamics in a white-box model (\textsc{AASIST-E2D}, Section~\ref{sec:method_stage1}) and then instantiate decoupled two-stage LoRA alignment for discrete pretrained ALMs (Section~\ref{sec:method_stage2}).

\subsection{Controlled White-Box Formulation: \textsc{AASIST-E2D}}
\label{sec:method_stage1}

\paragraph{Frame-map architecture and verdict interfaces}
In partial-spoof forensics, a temporal localization rationale reduces structurally to indicating \emph{which frames} are claimed manipulated. To test whether verification shortcuts arise from standard E2D objectives even without natural-language noise or pretrained LLM priors, Phase~I constructs a continuous frame-map detector, \textsc{AASIST-E2D}, trained from scratch on $4.0\text{ s}$ PartialSpoof windows ($16\text{ kHz}$). An AASIST-style acoustic backbone \citep{Jung2022_AASIST} (SincConv frontend, residual blocks, and two temporal graph-attention layers) extracts frame embeddings $H = [h_1, \dots, h_T]^{\top} \in \mathbb{R}^{T \times 128}$ ($T = 250$ frames at a $16\text{ ms}$ hop, with column vectors $h_t \in \mathbb{R}^{128}$). A linear claim head scores each frame as $\hat{m}_{\mathrm{logit}, t} = w_c^{\top} h_t + b_c$ ($w_c \in \mathbb{R}^{128}, b_c \in \mathbb{R}$), yielding logit vector $\hat{m}_{\mathrm{logit}} \in \mathbb{R}^T$ and frame-level spoof probabilities $m = \sigma(\hat{m}_{\mathrm{logit}}) \in (0, 1)^T$, where $\sigma(z) = (1 + e^{-z})^{-1}$ is the elementwise logistic sigmoid. Given any claim mask $m \in [0, 1]^T$ (soft predictions or binary masks in $\{0, 1\}^T$) and features $H$, we compare three MLP verdict interfaces producing a window-level spoof logit $v(m, H) \in \mathbb{R}$:
\begin{itemize}
    \item \texttt{dte} (Decide-then-Explain): predicts the verdict solely from global temporal mean and elementwise maximum acoustic statistics $h_{\mathrm{aud}} = [\frac{1}{T}\sum_{t=1}^{T} h_t^{\top},\, \max_{1\le t\le T} h_t^{\top}]^{\top} \in \mathbb{R}^{256}$, ignoring $m$.
    \item \texttt{claim-only}: summarizes the mask into $z(m) \in \mathbb{R}^{19}$ (two $16$-channel $1\text{D}$ convolutional layers with global average pooling, concatenated with $[\mathrm{mean}(m),\, \max(m),\, \frac{1}{T}\sum_{t=1}^{T} \mathbb{I}[m_t > 0.5]]^{\top}$) and predicts the verdict without accessing $H$.
    \item \texttt{joint} (Explain-then-Decide): explicitly pools acoustic features inside and outside the claimed region (with $\epsilon = 10^{-6}$ for numerical stability),
    \begin{equation}
        h_{\mathrm{in}} = \frac{\sum_{t=1}^{T} m_t h_t}{\sum_{t=1}^{T} m_t + \epsilon}, \qquad
        h_{\mathrm{out}} = \frac{\sum_{t=1}^{T} (1 - m_t) h_t}{\sum_{t=1}^{T} (1 - m_t) + \epsilon},
        \label{eq:masked_pool}
    \end{equation}
    and feeds $[z(m)^{\top},\, h_{\mathrm{aud}}^{\top},\, h_{\mathrm{in}}^{\top},\, h_{\mathrm{out}}^{\top}]^{\top} \in \mathbb{R}^{531}$ into $v(m, H)$, giving the verdict head direct architectural capacity to check whether the cited frames contain spoofed acoustics.
\end{itemize}

\paragraph{Standard E2D supervision}
For a window with binary ground-truth frame labels $m^{\mathrm{gt}} \in \{0, 1\}^T$ and window authenticity label $y \in \{0, 1\}$, let $\ell_{\mathrm{BCE}}(z, y) = -y\log\sigma(z) - (1-y)\log(1-\sigma(z))$ denote binary cross-entropy on logit $z \in \mathbb{R}$. Standard E2D training minimizes the batch-averaged sum $\mathcal{L}_{\mathrm{claim}} + \mathcal{L}_{\mathrm{ver}}$ of two task losses: (i) a \emph{frame-level localization loss} $\mathcal{L}_{\mathrm{claim}} = \frac{1}{T}\sum_{t=1}^{T}\ell_{\mathrm{BCE}}(\hat{m}_{\mathrm{logit}, t}, m^{\mathrm{gt}}_t)$ that trains the claim head to locate spoofed frames; and (ii) a \emph{window-level verdict loss} $\mathcal{L}_{\mathrm{ver}} = \ell_{\mathrm{BCE}}(v(m^{\mathrm{in}}, H), y)$ that trains the verdict head to classify window authenticity from $H$ and an input claim mask $m^{\mathrm{in}}$. During training, $m^{\mathrm{in}}$ is either the ground-truth mask $m^{\mathrm{gt}}$ (teacher-forced) or the model's predicted map $m$ (on-policy); at test time, inference always feeds the predicted map $m$ into $v(m, H)$ and binarizes $\mathbb{I}[m_t > 0.5]$ for $\mathrm{IoU}_{\mathrm{nat}}$. Because nonempty masks co-occur exclusively with $y = 1$ under standard supervision, minimizing $\mathcal{L}_{\mathrm{claim}} + \mathcal{L}_{\mathrm{ver}}$ never forces $v(m^{\mathrm{in}}, H)$ to verify whether $m^{\mathrm{in}}$ actually points to spoofed frames in $H$.

\paragraph{Gradient-detached counterfactual verification and ranking ablation}
To break this shortcut, we inject mismatching masks during training and penalize the verdict head whenever it predicts spoof on an acoustically unsupported region:
\begin{equation}
    \mathcal{L}_{\mathrm{PhaseI}} = \mathcal{L}_{\mathrm{claim}} + \mathcal{L}_{\mathrm{ver}} + \lambda \, \mathcal{L}_{\mathrm{CF}}^{(\mathrm{I})},
    \label{eq:stage1_total}
\end{equation}
weighted by $\lambda \ge 0$. To test whether verification can be learned purely in the verdict head without altering acoustic features, $\mathcal{L}_{\mathrm{CF}}^{(\mathrm{I})}$ is evaluated on \emph{gradient-detached} representations $\tilde{H} = \mathrm{stopgrad}(H)$ while $\mathcal{L}_{\mathrm{claim}}$ and $\mathcal{L}_{\mathrm{ver}}$ update $H$ normally. For counterfactual training, we sample a random contiguous \emph{false-claim mask} $m^{\mathrm{box}} \in \{0, 1\}^T$ of width $15$--$59$ frames on each bona-fide window ($y = 0$), and construct equal-width contiguous \emph{target} and \emph{displaced} masks $(m^{\mathrm{corr}}, m^{\mathrm{wrong}}) \in \{0, 1\}^T \times \{0, 1\}^T$ inside the longest spoofed run and longest bona-fide run on each spoofed window ($y = 1$, setting their common width $k$ to the shorter run length over valid windows with $k \ge 5$). Between the two counterfactual objectives, $m^{\mathrm{box}}$ and $m^{\mathrm{wrong}}$ serve as the two acoustically unsupported negative masks, whereas $m^{\mathrm{corr}}$ provides the matched-width positive reference for the margin-ranking ablation below. Because $\mathcal{L}_{\mathrm{ver}}$ already supervises positive spoof verdicts on true masks, our counterfactual BCE loss ($\mathcal{L}_{\mathrm{CF}}^{(\mathrm{I})} = \mathcal{L}_{\mathrm{CF}}^{(\mathrm{I}),\mathrm{BCE}}$) trains the verdict head to reject both unsupported masks ($m^{\mathrm{box}}$ and $m^{\mathrm{wrong}}$), weighting bona-fide and spoofed windows equally in each mini-batch:
\begin{equation}
\begin{split}
    \mathcal{L}_{\mathrm{CF}}^{(\mathrm{I}),\mathrm{BCE}} &= \tfrac{1}{2}\,\mathbb{E}_{y=0}\!\Big[\ell_{\mathrm{BCE}}\!\big(v(m^{\mathrm{box}}, \tilde{H}),\, 0\big)\Big] \\
    &\quad + \tfrac{1}{2}\,\mathbb{E}_{y=1}\!\Big[\ell_{\mathrm{BCE}}\!\big(v(m^{\mathrm{wrong}}, \tilde{H}),\, 0\big)\Big],
\end{split}
\label{eq:stage1_cf_bce}
\end{equation}
where $\mathbb{E}_{y=0}[\cdot]$ and $\mathbb{E}_{y=1}[\cdot]$ denote mini-batch averages over bona-fide and valid spoofed windows (using the single active term if either group is empty).

Finally, to test whether verification requires anchoring unsupported claims below the absolute zero decision boundary (as in BCE) or whether relative preference ordering suffices (as in direct preference optimization [DPO]), we ablate a margin-ranking variant $\mathcal{L}_{\mathrm{CF}}^{(\mathrm{I}),\mathrm{rank}}$ that keeps the $y = 0$ term in Eq.~\eqref{eq:stage1_cf_bce} and replaces $\ell_{\mathrm{BCE}}(v(m^{\mathrm{wrong}}, \tilde{H}), 0)$ inside $\mathbb{E}_{y=1}[\cdot]$ with
\begin{equation}
\begin{split}
    \mathcal{L}_{\mathrm{rank}} &= \tfrac{1}{2}\,\mathrm{softplus}\!\big(v(m^{\mathrm{wrong}}, \tilde{H}) - \mathrm{stopgrad}(v(\mathbf{0}_T, \tilde{H}))\big) \\
    &\quad + \tfrac{1}{2}\,\mathrm{softplus}\!\big(\gamma - (v(m^{\mathrm{corr}}, \tilde{H}) - v(m^{\mathrm{wrong}}, \tilde{H}))\big),
\end{split}
\label{eq:stage1_rank}
\end{equation}
where $\mathrm{softplus}(u) = \log(1 + e^u)$, $\mathbf{0}_T \in \{0\}^T$ is the all-zero empty-claim mask, and $\gamma = 2.0$. The first term suppresses displaced claims toward the empty-claim score, and the second enforces a relative margin $\gamma$ for the true span over the displaced span without calibrating absolute logits around zero. Whereas \textsc{AASIST-E2D}'s continuous map $m$ receives direct frame-level gradients from $\mathcal{L}_{\mathrm{claim}}$, pretrained ALMs emit discrete non-differentiable text timestamps---motivating sequence-level reinforcement learning for Track~1 in Phase~II.

\subsection{Minimal-Intervention Two-Stage Alignment for Pretrained ALMs}
\label{sec:method_stage2}

We now extend the two design choices formulated in Phase~I---isolating acoustic features from counterfactual gradients and anchoring unsupported claims via balanced counterfactual BCE (validated empirically in Section~\ref{sec:res_stage1})---to pretrained autoregressive ALMs. Unlike \textsc{AASIST-E2D}'s differentiable frame map, discrete ALMs require addressing both autoregressive span-generation collapse (Track~1) and unverified verdict shortcuts (Track~2). Phase~II therefore freezes all acoustic frontends, attaches lightweight LLM self-attention LoRA adapters, and decouples alignment into two sequential stages: \textbf{Stage~A} grounds free-form span emission via online sequence-level reinforcement learning (\textsc{Loc-GRPO}), and \textbf{Stage~B} initializes from Stage~A to enforce span-conditioned verification via balanced counterfactual BCE.

\paragraph{Frozen acoustic frontends and lightweight LoRA routing}
Because manipulation locations are already linearly encoded in frozen hidden states (Section~\ref{sec:audit_track1}), we freeze all acoustic and visual modules with zero gradient flow (\texttt{audio\_tok} and \texttt{tok\_head} in VeriSpoof; \texttt{audio\_tower}, \texttt{XLS-R}, and visual modules in ThinkOmni) and attach rank-$16$ LoRA adapters \citep{Hu2022_LoRA} exclusively to the LLM self-attention projections (\texttt{q\_proj, k\_proj, v\_proj, o\_proj}). This updates only \textbf{$0.34\%$} of total parameters in VeriSpoof and \textbf{$0.11\%$} ($10.1\text{M}$ of $9.2\text{B}$ total multimodal parameters) in ThinkOmni; at inference, merging LoRA weights into the base LLM adds zero latency or memory overhead.

\paragraph{Stage A: Online Localization-Grounding GRPO (\textsc{Loc-GRPO})}
Teacher-forced SFT optimizes next-token likelihood under ground-truth prefixes rather than sequence-level interval overlap, leaving $0\text{ s}$ onset collapse intact under exposure bias. Stage~A instead applies online Group Relative Policy Optimization \citep{Shao2024_GRPO} over a $1{:}1$ class-balanced stream of bona-fide ($50\%$, $y = 0$) and partial-spoof ($50\%$, $y = 1$, split evenly between native and spliced edits; Section~\ref{sec:setup_data}) utterances. Given input audio $x$ with ground-truth span set $G$ ($G \neq \emptyset$ for $y = 1$ and $G = \emptyset$ for $y = 0$), we sample $G_{\mathrm{roll}} = 4$ complete text responses $\{o_1, \dots, o_{G_{\mathrm{roll}}}\} \sim \pi_\theta(\cdot \mid x)$ from the current LoRA policy $\pi_\theta$ (temperature $0.8$, top-$p = 0.95$) and parse each rollout's predicted span set $\hat{S}_g$ and binary authenticity decision $\hat{y}_g \in \{0, 1\}$ (mapping ThinkOmni's spoof digits \texttt{1} and \texttt{2} to $1$ and \texttt{0} to $0$). Each rollout $o_g$ receives a composite localization reward:
\begin{equation}
\begin{split}
    R(o_g) &= 0.2\,\mathbb{I}_{\mathrm{fmt}}(o_g) + 0.3\,\mathbb{I}[\hat{y}_g = y] \\
    &\quad + \begin{cases}
        \mathrm{IoU}(\hat{S}_g, G) + 0.3\,\mathrm{Cov}(\hat{S}_g, G) \\
        \quad - 0.2\,\mathbb{I}_{0\text{-hall}}(\hat{S}_g, G), & y = 1, \\
        \mathbb{I}[\hat{S}_g = \emptyset] - 0.5\,\mathbb{I}[\hat{S}_g \neq \emptyset], & y = 0.
    \end{cases}
\end{split}
\label{eq:grpo_reward}
\end{equation}
Here, $\mathbb{I}_{\mathrm{fmt}}(o_g) \in \{0, 1\}$ indicates valid required output fields; $\mathrm{IoU}(\hat{S}_g, G) = |\mathcal{U}(\hat{S}_g)\cap \mathcal{U}(G)| / |\mathcal{U}(\hat{S}_g)\cup \mathcal{U}(G)|$ and $\mathrm{Cov}(\hat{S}_g, G) = |\mathcal{U}(\hat{S}_g)\cap \mathcal{U}(G)| / |\mathcal{U}(G)|$ measure union-merged interval overlap and target coverage using $\mathcal{U}(\cdot)$ from Section~\ref{sec:metrics} (where $|\mathcal{U}(\cdot)|$ denotes total temporal duration); and the conditional anti-$0\text{ s}$ penalty
\begin{equation}
\begin{split}
    \mathbb{I}_{0\text{-hall}}(\hat{S}_g, G) &= \mathbb{I}\!\Big[\hat{S}_g \neq \emptyset \;\land\; \min_{[\hat{a},\hat{b}] \in \hat{S}_g} \hat{a} \le 0.05\text{ s} \\[-2pt]
    &\qquad \land\; \min_{[a,b] \in G} a > 0.15\text{ s}\Big]
\end{split}
\label{eq:anti_head0}
\end{equation}
penalizes near-zero starts ($\le 0.05\text{ s}$) only when every target edit begins after $0.15\text{ s}$, suppressing head-block templates without penalizing genuine utterance-initial spoofs.

Let $\mu_R$ and $\sigma_R$ denote the mean and standard deviation of $\{R(o_g)\}_{g=1}^{G_{\mathrm{roll}}}$, defining group-standardized advantages $\hat{A}_g = (R(o_g) - \mu_R)/(\sigma_R + 10^{-4})$ (skipping zero-variance groups with $\sigma_R \le 10^{-4}$ and treating $\hat{A}_g$ as a detached scalar weight). Writing each rollout as a token sequence $o_g = (o_{g,1}, \dots, o_{g,|o_g|})$ of token length $|o_g|$, let $\bar{\ell}_\theta(o_g) = \frac{1}{|o_g|}\sum_{t=1}^{|o_g|} \log \pi_\theta(o_{g,t} \mid x, o_{g,<t})$ denote its length-normalized log-likelihood under $\pi_\theta$ (where $o_{g,<t}$ is the preceding output prefix), and let $\bar{\ell}_{\mathrm{ref}}(o_g)$ denote the same quantity under the frozen pretrained policy with LoRA disabled. Performing a single on-policy gradient update per rollout group minimizes
\begin{equation}
    \mathcal{L}_{\mathrm{GRPO}} = \frac{1}{G_{\mathrm{roll}}} \sum_{g=1}^{G_{\mathrm{roll}}} \Big( -\hat{A}_g \, \bar{\ell}_\theta(o_g) + \beta \, \psi(\delta_g) \Big),
    \label{eq:grpo_loss}
\end{equation}
where $\beta = 0.04$ and $\psi(\delta_g) = \exp(\delta_g) - \delta_g - 1 \ge 0$ applied to the clipped log-ratio $\delta_g = \min(\max(\bar{\ell}_{\mathrm{ref}}(o_g) - \bar{\ell}_\theta(o_g), -10), 10)$ is a convex regularizer penalizing drift from the base policy.

\paragraph{Stage B: Balanced Counterfactual Verification under a Localization Anchor}
Stage~A grounds where spans are emitted, yet its rollouts never contrast two competing nonempty claims on the same recording, leaving the claim-existence shortcut unbroken; conversely, applying counterfactual rejection from scratch before span generation is grounded penalizes verdicts on unlocalized proposals. Stage~B therefore initializes its LoRA adapter from the validation-selected Stage-A checkpoint and introduces explicit audio--claim conflict supervision.

\begin{table*}[t]
\centering
\caption{Roles of audio--claim counterfactual conditions across evaluation ($\mathrm{PVF}^*$ and hard spoof-decision counts, Section~\ref{sec:metrics}) and Stage-B alignment ($\mathcal{L}_{\mathrm{CF}}^{(\mathrm{II})}$, Eq.~\eqref{eq:stage2_cf_bce}).}
\label{tab:cond_roles}
\footnotesize
\setlength{\tabcolsep}{6.0pt}
\begin{tabular}{l p{0.385\textwidth} p{0.435\textwidth}}
\toprule
Condition & Evaluation Role ($\mathrm{PVF}^*$ / Hard Counts) & Training Loss Role \& Weight ($\mathcal{L}_{\mathrm{CF}}^{(\mathrm{II})}$) \\
\midrule
$(A_1, T_{\mathrm{corr}})$ & Positive verification anchor (enters $\Delta_{\mathrm{pos}}$ and \texttt{TC}) & Supervised positive anchor (weight $0.50$, target $y=1$) \\
$(A_1, T_{\mathrm{wrong}})$ & Displaced-claim compliance penalty (enters $\Delta_{\mathrm{blind}}$ and \texttt{TW}) & Supervised negative rejection (weight $0.25$, target $y=0$) \\
$(A_1, T_0)$ & Unclaimed acoustic bypass sentinel (enters $\Delta_{\mathrm{bypass}}$) & Held-out evaluation sentinel (weight $0.00$; tests post-hoc bypass) \\
$(A_0, T_{\mathrm{box}})$ & Bona-fide false-claim control (reported via \texttt{A0TB}) & Supervised negative rejection (weight $0.25$, target $y=0$) \\
\bottomrule
\end{tabular}
\end{table*}

At each step, Stage~B alternates $50\%$ untouched native PartialSpoof counterfactual pairs and $50\%$ position-balanced spliced pairs---where the target edit position and an equal-width displaced position are assigned by a fair coin flip so that $P(T_{\mathrm{corr}}) = P(T_{\mathrm{wrong}}) = 0.5$---formatted with diverse training-only prefixes disjoint from evaluation templates. Let $s_\theta(A, T)$ denote each model's verdict log-odds conditioned on audio $A$ and rationale prefix $T$: in VeriSpoof, the sequence log-probability difference $\log P_\theta(y_{\mathrm{sp}} \mid A, T) - \log P_\theta(y_{\mathrm{bn}} \mid A, T)$ between its canonical spoof and bona-fide decision strings $y_{\mathrm{sp}}$ and $y_{\mathrm{bn}}$ (including the end-of-turn token); in ThinkOmni, the single-token log-probability difference $\log P_\theta(\text{``2''} \mid A, T) - \log P_\theta(\text{``0''} \mid A, T)$ at \texttt{Detection Result:}. Stage~B optimizes a $1{:}1$ positive-to-negative balanced counterfactual BCE loss:
\begin{equation}
\begin{split}
    \mathcal{L}_{\mathrm{CF}}^{(\mathrm{II})} &=
    0.50\,\ell_{\mathrm{BCE}}\!\big(s_\theta(A_1, T_{\mathrm{corr}}),\, 1\big) \\
    &\quad + 0.25\,\ell_{\mathrm{BCE}}\!\big(s_\theta(A_1, T_{\mathrm{wrong}}),\, 0\big) \\
    &\quad + 0.25\,\ell_{\mathrm{BCE}}\!\big(s_\theta(A_0, T_{\mathrm{box}}),\, 0\big),
\end{split}
\label{eq:stage2_cf_bce}
\end{equation}
weighting supported-claim confirmation ($0.50$) equally against the combined rejection of displaced claims on spoofed speech ($0.25$) and false claims on bona-fide speech ($0.25$), while holding out $(A_1, T_0)$ as an untrained bypass sentinel (Table~\ref{tab:cond_roles}). To preserve free-generation localization during verdict routing, the total Stage-B objective pairs $\mathcal{L}_{\mathrm{CF}}^{(\mathrm{II})}$ with a lightweight localization anchor ($w_{\mathrm{anchor}} = 0.25$) evaluated on the same $1{:}1$ localization stream as Stage~A:
\begin{equation}
    \mathcal{L}_{\mathrm{StageB}} = w_{\mathrm{anchor}}\,\mathcal{L}_{\mathrm{anchor}} + \lambda\,\mathcal{L}_{\mathrm{CF}}^{(\mathrm{II})}, \qquad \lambda > 0.
    \label{eq:stage2_total}
\end{equation}
On VeriSpoof's concise structured outputs ($\le 150$ tokens), $\mathcal{L}_{\mathrm{anchor}} = \mathcal{L}_{\mathrm{GRPO}}$ continues online localization RL; on ThinkOmni's long free-form \texttt{<think>} chains ($\le 480$ tokens), to avoid repeated multi-rollout generation inside Stage~B, $\mathcal{L}_{\mathrm{anchor}} = \mathcal{L}_{\mathrm{SFT}}$ computes token-level negative log-likelihood solely over the structured verdict and \texttt{Localization Result} tokens conditioned on a loss-masked training \texttt{<think>} prefix (matching our single-stage SFT+CF baseline objective so their comparison isolates the pure initialization gain of Stage~A).

\section{Experimental Setup}
\label{sec:setup}
% ==============================================================================

\subsection{Corpora, Two-Tier Generalization Design, and Speaker Isolation}
\label{sec:setup_data}

Because both pretrained ALMs observed official PartialSpoof \texttt{train} (ASVspoof 2019 attacks A01--A06 \citep{Todisco2019_ASVspoof2019}) during pretraining while holding out PartialSpoof \texttt{eval} ($71{,}237$ utterances, $67$ speakers, attacks A07--A19 \citep{Zhang2022_PartialSpoof}) and Mandarin ADD 2023 Track~2 \citep{Yi2023_ADD2023}, we organize evaluation into two complementary generalization tiers. Tier~1 establishes a large-scale speaker- and donor-disjoint benchmark within PartialSpoof \texttt{eval} for controlled comparisons against matched-split baselines, while Tier~2 tests generalization across unseen spoofing-algorithm pools and unseen cross-lingual speech.

\paragraph{Tier 1: Speaker- and donor-disjoint PartialSpoof benchmark}
We partition PartialSpoof \texttt{eval} strictly by speaker so that training, validation, and test splits share zero speakers or splice donors:
\begin{itemize}
    \item \emph{Phase~I (\textsc{AASIST-E2D}):} $8{,}000$ balanced utterances ($4{,}000$ bona fide and $4{,}000$ audibly voiced partial spoofs) are split $70\% / 10\% / 20\%$ by speaker into disjoint train, validation, and test sets (yielding $1{,}690$ $4.0\text{ s}$ test windows---$806$ bona fide and $884$ spoofed---of which $870$ form valid equal-width counterfactual pairs).
    \item \emph{Phase~II (VeriSpoof and ThinkOmni):} All $67$ speakers are partitioned into \textbf{$45$ training / $6$ validation / $16$ unseen test speakers}, keeping every spliced host and donor within the same speaker split. The $45$-speaker training pool comprises $4{,}000$ unedited utterances ($2{,}000$ bona fide and $2{,}000$ partial spoofs) plus $4{,}000$ position-balanced spliced utterances. To construct each spliced training clip without coordinate overlap with the $0.60\text{ s} \leftrightarrow 2.00\text{ s}$ \texttt{Swap} evaluation, a $0.35$--$0.85\text{ s}$ spoofed donor excerpt ($10\text{ ms}$ linear boundary fades) is inserted into a bona-fide host recording: two non-overlapping equal-width candidate windows (separated by $\ge 0.25\text{ s}$ and buffered by $\ge 0.15\text{ s}$ from recording boundaries) are sampled randomly along the spliced timeline, and a fair coin flip assigns which window receives the actual insertion versus the displaced claim. Both ALMs are evaluated on identical $16$-speaker test sets (within $2.2$--$8.0\text{ s}$): \emph{PS-Paired-2000} ($1{,}000$ bona-fide clips across all $16$ test speakers plus $1{,}000$ partial spoofs across the $9$ test speakers having qualifying spoof utterances in PartialSpoof \texttt{eval}, yielding $488$ native counterfactual pairs) and \emph{PS-Swap-200} ($200$ bidirectional $0.60\text{ s} \leftrightarrow 2.00\text{ s}$ pairs). Because aligned models on Tier~1 observe A07--A19 vocoders under frozen encoders, our primary comparisons contrast two-stage alignment against matched-split baselines (\texttt{SFT}, \textsc{Loc-GRPO}, and \textsc{1-Stage}).
\end{itemize}
Following Section~\ref{sec:audit_setup}, primary PartialSpoof splits use audibly voiced partial spoofs, complemented by an unfiltered-training ablation (\textsc{1-Stage Unfiltered}) and zero-retraining inference on unfiltered $16$-speaker test sets ($n = 1{,}000$ for VeriSpoof and $n = 400$ for ThinkOmni) in \ref{app:unfiltered}.

\paragraph{Tier 2: Cross-partition (A01--A06 $\to$ A07--A19) and zero-shot cross-lingual (ADD 2023) transfer}
To remove vocoder-pool overlap and test out-of-domain generalization, Tier~2 evaluates two transfer regimes without target-domain tuning. First, we adapt VeriSpoof solely on official PartialSpoof \texttt{train}/\texttt{dev} ($40$ speakers, attacks A01--A06) and evaluate directly on \emph{PS-Paired-2000} and \emph{PS-Swap-200} (attacks A07--A19, comprising $11$ unseen spoofing algorithms and two known-algorithm reference systems A16/A19 \citep{Todisco2019_ASVspoof2019}; Section~\ref{sec:res_diagnostics}). Second, we evaluate both Tier-1 aligned ALMs zero-shot on Mandarin \textbf{ADD 2023 Track~2 \texttt{test}} \citep{Yi2023_ADD2023}, whose official \texttt{test} split is unseen during pretraining (unlike its HAD-derived \texttt{train}/\texttt{dev} splits), using zero ADD recordings---including the read-only Section~\ref{sec:audit} diagnostic clips---for training or checkpoint selection. Both models are tested on identical \texttt{test} subsets: \emph{ADD-Paired-568}, a balanced set of $284$ bona-fide and $284$ manipulated utterances within $1.5$--$8.0\text{ s}$ (retaining all annotated manipulated regions without sub-$200\text{ ms}$ filtering, yielding $272$ native counterfactual pairs), and \emph{ADD-Swap-100} ($100$ bidirectional $0.60\text{ s} \leftrightarrow 2.00\text{ s}$ pairs). Under ThinkOmni's one-decimal timestamp formatting, rounding nudges clearance slightly below $0.20\text{ s}$ on $19/488$ PartialSpoof and $9/272$ ADD native pairs while preserving zero overlap with any target segment.

\subsection{Implementation Details, Baselines, and Statistical Protocol}
\label{sec:setup_impl}

\paragraph{Phase~I training and baselines (\textsc{AASIST-E2D})}
Each configuration is trained from scratch across $3$ random seeds ($0, 1, 2$) for $10$ epochs using AdamW (learning rate $3\times 10^{-4}$, weight decay $10^{-4}$, batch size $16$), selecting the checkpoint with the lowest validation EER. We compare nine arms: \texttt{dte}, \texttt{claim-only}, teacher-forced \texttt{joint\_tf}, on-policy \texttt{joint\_onp}, softplus margin ranking \texttt{rk02} ($\lambda = 0.2$, $\gamma = 2.0$), encoder-detached counterfactual BCE (\texttt{cf001}, \texttt{cf02}, \texttt{cf05} for $\lambda \in \{0.01, 0.20, 0.50\}$), and the non-detached ablation \texttt{cf02 (w/o h.detach())}.

\paragraph{Phase~II training and baselines (VeriSpoof and ThinkOmni)}
For utterance-level detection, we report \emph{natural} free-generation E2D EER ($\mathrm{EER}_{\mathrm{nat}}$, where ``$\mathrm{nat}$'' denotes unconstrained natural rationale generation rather than clamped prefixes), evaluated on verdict scores conditioned on each model's greedily generated explanation; on VeriSpoof, which also provides a separate \emph{detection-only} binary prompt (omitting rationale generation), we additionally report direct detection-only EER ($\mathrm{EER}_{\mathrm{det}}$). Each Phase-II run uses a fixed random seed under the model's native forensic prompt, optimizing the rank-$16$ LoRA adapters ($\alpha = 32$, dropout $0.05$) with AdamW (weight decay $0.01$, gradient norm clip $1.0$, and $4$-step gradient accumulation; all step budgets below count $1$-utterance micro-steps). Checkpoints are selected on $6$-speaker validation subsets ($80$ paired utterances plus $24$ bidirectional swap pairs for VeriSpoof; $32$ paired utterances plus $16$ swap pairs for ThinkOmni) by maximizing $\mathrm{Swap}\ \mathrm{ERS}^* - 0.5\,\mathrm{EER}_{\mathrm{nat}}$ when $\lambda > 0$ and $\mathrm{IoU}_{\mathrm{nat}} - 0.5\,\mathrm{EER}_{\mathrm{nat}}$ when $\lambda = 0$ (with all metrics scaled in $[0, 1]$). We designate $\lambda = 0.2$ on VeriSpoof and $\lambda = 0.5$ on ThinkOmni as primary two-stage settings alongside secondary $\lambda$ ablations:
\begin{itemize}
    \item \textbf{VeriSpoof (\texttt{VeriSpoof-Base}, $2.85\text{B}$, $10$ E2D runs):} three non-counterfactual baselines---pretrained \texttt{Base}, $1{:}1$ \texttt{SFT} ($1{,}200$ steps, learning rate $\mathrm{lr}=2\times 10^{-5}$, supervising \texttt{LOCALIZATION} and \texttt{DECISION} conditioned on a loss-masked \texttt{OBSERVATIONS} prefix), and Stage-A \textsc{Loc-GRPO} ($800$ steps, $\mathrm{lr}=2\times 10^{-5}$); four single-stage counterfactual ablations---GRPO-free \textsc{1-Stage SFT+CF} ($\lambda \in \{0.2, 0.5\}$, $1{,}000$ steps, $\mathrm{lr}=3\times 10^{-5}$, $w_{\mathrm{anchor}}=0.25$), from-scratch \textsc{1-Stage Joint} (simultaneous GRPO+CF, $\lambda = 0.5$, $w_{\mathrm{anchor}}=1.0$, $800$ steps, $\mathrm{lr}=2\times 10^{-5}$), and \textsc{1-Stage Unfiltered} (same setting trained on unfiltered PartialSpoof); and three two-stage runs---\textsc{2-Stage Ours} ($\lambda \in \{0.2, 0.5, 1.0\}$, $1{,}000$ Stage-B steps from Stage~A, $\mathrm{lr}=3\times 10^{-5}$, $w_{\mathrm{anchor}}=0.25$).
    \item \textbf{ThinkOmni (\texttt{ThinkOmni-stage2}, $7\text{B}$, $6$ E2D runs):} evaluated on held-out templates in native \texttt{a-b} span format across pretrained \texttt{Base}, \texttt{SFT} ($800$ steps, $\mathrm{lr}=3\times 10^{-5}$), Stage-A \textsc{Loc-GRPO} ($320$ steps, $\mathrm{lr}=2\times 10^{-5}$, up to $480$ new tokens), GRPO-free \textsc{1-Stage SFT+CF} ($\lambda = 0.5$, $800$ steps, $\mathrm{lr}=3\times 10^{-5}$, $w_{\mathrm{anchor}}=0.25$), and \textsc{2-Stage GRPO$\to$CF} ($\lambda \in \{0.2, 0.5\}$, $800$ Stage-B steps from Stage~A, $\mathrm{lr}=3\times 10^{-5}$, $w_{\mathrm{anchor}}=0.25$).
\end{itemize}

\paragraph{Statistical protocol}
Pairwise model comparisons in Section~\ref{sec:results} report test-set differences with $10{,}000$-draw paired bootstrap $95\%$ confidence intervals, resampling by utterance on native benchmarks and by host--donor pair on bidirectional \texttt{Swap} benchmarks (and by speaker in Section~\ref{sec:audit_track1}). Binary proportion comparisons and rank correlations use two-sided Fisher's exact test and Spearman's rank-correlation test where noted. Table point estimates are computed from full-precision inference scores, whereas bootstrap intervals resample archived four-decimal prediction logs (differing by at most $0.35$ percentage points [\text{pp}] at tied $\mathrm{EER}_{\mathrm{det}}$ thresholds).

% ==============================================================================
\section{Results and Mechanistic Analysis}
\label{sec:results}
% ==============================================================================

\subsection{Phase I: White-Box Mechanism and Loss Ablation (\textsc{AASIST-E2D})}
\label{sec:res_stage1}

\begin{figure*}[t]
\centering
\includegraphics[width=\textwidth]{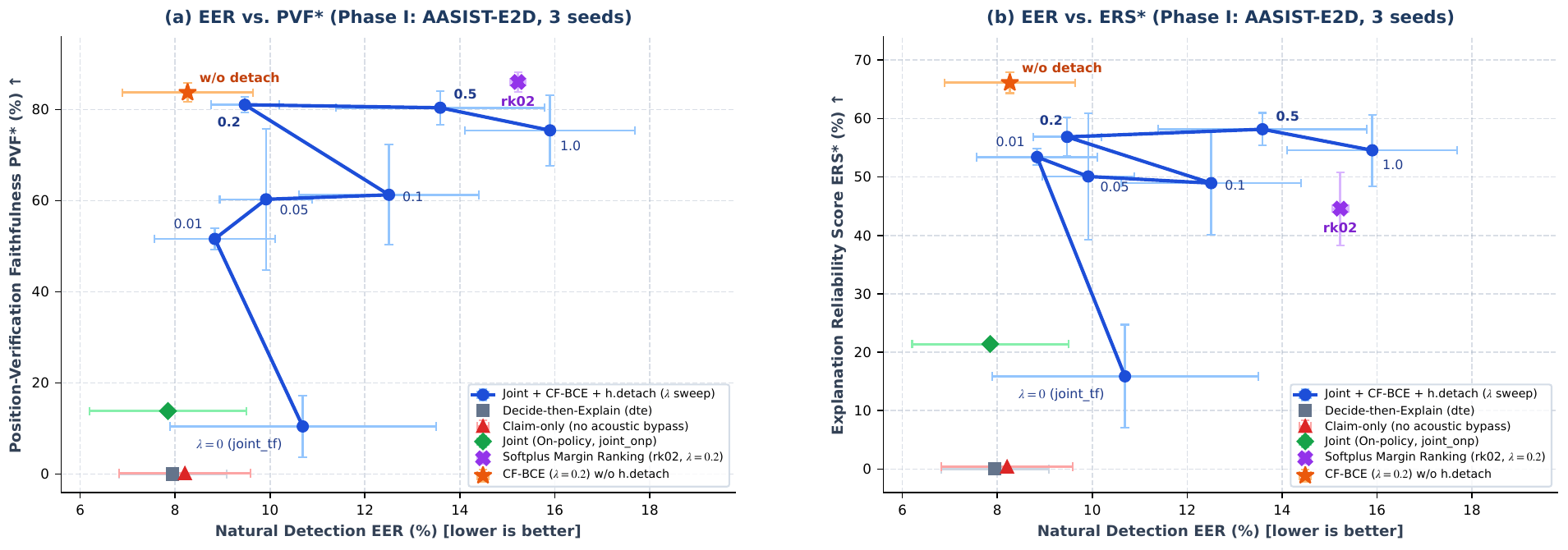}
\caption{Detection-versus-verification trade-off on white-box \textsc{AASIST-E2D} (mean $\pm$ std across $3$ seeds) for \textbf{(a)} $\mathrm{PVF}^*$ and \textbf{(b)} $\mathrm{ERS}^*$ against natural detection $\mathrm{EER}$. Standard regimes (\texttt{dte}, \texttt{claim-only}, \texttt{joint\_tf}, \texttt{joint\_onp}) cluster near the bottom with weak position verification, whereas softplus margin ranking (\texttt{rk02}) degrades $\mathrm{EER}$. Sweeping encoder-detached CF-BCE across $\lambda \in \{0, 0.01, 0.05, 0.1, 0.2, 0.5, 1.0\}$ reveals a Pareto knee at $\lambda = 0.2$ (\texttt{cf02}), beyond which heavier counterfactual penalties ($\lambda \ge 0.5$) worsen $\mathrm{EER}$ without improving $\mathrm{PVF}^*$.}
\label{fig:e2d_pareto}
\end{figure*}

Before adapting billion-parameter audio-language models, we use the from-scratch white-box detector \textsc{AASIST-E2D} (Section~\ref{sec:method_stage1}) to isolate how verdict interfaces, counterfactual loss formulations, and encoder gradient routing govern utterance detection ($\mathrm{EER}$), frame localization ($\mathrm{IoU}_{\mathrm{nat}}$), and position verification ($\mathrm{PVF}^*$, $\mathrm{ERS}^*$), free of natural-language noise or pretrained LLM priors. To complement threshold-free $\mathrm{PVF}^*$, Table~\ref{tab:stage1_e2d} also reports thresholded spoof-decision rates (\texttt{Corr}$|$\texttt{Wrong}) evaluated at each run's test-set equal-error-rate threshold $\tau_{\mathrm{EER}}$---namely, the percentage of valid spoofed windows classified as spoof under the target mask versus the equal-width displaced mask. Table~\ref{tab:stage1_e2d} and Figure~\ref{fig:e2d_pareto} reveal four progressive findings:

\begin{table*}[t]
\centering
\caption{Phase-I white-box mechanism and loss ablation on \textsc{AASIST-E2D} ($1{,}690$ test windows, $870$ equal-width counterfactual pairs; mean $\pm$ std across $3$ seeds). All counterfactual arms stop counterfactual gradients from entering the acoustic encoder (\texttt{h.detach()} in Figure~\ref{fig:e2d_pareto}) except the end-to-end ablation (\texttt{w/o h.detach()}). The last column reports spoof-decision rates on target (\texttt{Corr}) versus displaced (\texttt{Wrong}) masks evaluated at each run's test-set EER operating threshold $\tau_{\mathrm{EER}}$.}
\label{tab:stage1_e2d}
\footnotesize
\setlength{\tabcolsep}{4.5pt}
\resizebox{\textwidth}{!}{%
\begin{tabular}{lccccc}
\toprule
Training Regime / Arm &
Test $\mathrm{EER}$ (\%) $\downarrow$ &
$\mathrm{IoU}_{\mathrm{nat}}$ $\uparrow$ &
$\mathrm{PVF}^*$ (\%) $\uparrow$ &
$\mathrm{ERS}^*$ (\%) $\uparrow$ &
Spoof Rate at $\tau_{\mathrm{EER}}$ (\texttt{Corr}$|$\texttt{Wrong}, \%) \\
\midrule
\texttt{dte} (Decide-then-Explain, audio-only verdict) &
$7.95 \pm 1.13$ & $0.499 \pm 0.026$ & $0.00 \pm 0.00$ & $0.00 \pm 0.00$ & $92.8 \mid 92.8$ \\
\texttt{claim-only} (mask-only verdict, no audio input) &
$8.21 \pm 1.38$ & $\mathbf{0.561 \pm 0.053}$ & $0.20 \pm 0.02$ & $0.40 \pm 0.03$ & $98.4 \mid 98.6$ \\
\texttt{joint\_tf} (teacher-forced E2D) &
$10.69 \pm 2.80$ & $0.444 \pm 0.031$ & $10.48 \pm 6.83$ & $15.87 \pm 8.85$ & $88.3 \mid 77.5$ \\
\texttt{joint\_onp} (on-policy E2D) &
$\mathbf{7.85 \pm 1.65}$ & $0.474 \pm 0.033$ & $13.85 \pm 0.36$ & $21.40 \pm 0.24$ & $92.8 \mid 87.9$ \\
\midrule
\texttt{rk02} (softplus margin ranking, $\lambda=0.20$) &
$15.23 \pm 0.17$ & $0.304 \pm 0.058$ & $\mathbf{86.08 \pm 2.11}$ & $44.58 \pm 6.25$ & $68.4 \mid 1.5$ \\
\texttt{cf001} (CF-BCE, $\lambda=0.01$) &
$8.84 \pm 1.27$ & $0.554 \pm 0.006$ & $51.64 \pm 2.36$ & $53.41 \pm 1.39$ & $87.7 \mid 3.4$ \\
\textbf{\texttt{cf02} (CF-BCE, $\lambda=0.20$)} &
$9.47 \pm 0.72$ & $0.440 \pm 0.041$ & $81.08 \pm 1.73$ & $56.86 \pm 3.29$ & $92.5 \mid 7.0$ \\
\texttt{cf02} (\texttt{w/o h.detach()}, $\lambda=0.20$) &
$8.26 \pm 1.38$ & $0.546 \pm 0.020$ & $83.76 \pm 2.03$ & $\mathbf{66.12 \pm 1.77}$ & $85.1 \mid 1.6$ \\
\texttt{cf05} (CF-BCE, $\lambda=0.50$) &
$13.59 \pm 2.19$ & $0.458 \pm 0.039$ & $80.42 \pm 3.66$ & $58.17 \pm 2.80$ & $56.2 \mid 2.3$ \\
\bottomrule
\end{tabular}%
}
\end{table*}

\begin{enumerate}
    \item \textbf{Sanity check of $\mathrm{PVF}^*$ anti-gaming bounds:} Both architectural shortcut baselines achieve strong utterance detection ($\mathrm{EER} \approx 8\%$) and frame localization ($\mathrm{IoU}_{\mathrm{nat}} \ge 0.499$) during natural inference, yet receive near-zero verification credit. Specifically, the audio-only verdict head (\texttt{dte}) ignores the claim mask and flags target and displaced masks identically ($92.8\%$ vs.\ $92.8\%$, $\mathrm{PVF}^* = 0.00\%$). Conversely, the mask-only verdict head (\texttt{claim-only}) detects spoofing during free inference simply by checking whether the predicted mask is non-empty, but under equal-width counterfactual masks it flags target and displaced claims at nearly identical rates ($98.4\%$ vs.\ $98.6\%$, $\mathrm{PVF}^* = 0.20\%$). Thus, $\mathrm{PVF}^*$ and $\mathrm{ERS}^*$ effectively rule out both post-hoc acoustic bypass and claim-presence or span-length shortcuts.
    \item \textbf{Standard E2D supervision induces shortcuts even without exposure bias:} Granting the verdict head explicit region-masked acoustic pooling is insufficient under standard training. Teacher-forced training (\texttt{joint\_tf}) reaches only $10.48\%$ $\mathrm{PVF}^*$ while classifying $77.5\%$ of displaced claims as spoof. Switching to on-policy predicted masks (\texttt{joint\_onp}) removes exposure bias and achieves the lowest detection $\mathrm{EER}$ ($7.85\%$), yet displaced-claim acceptance rises further to $87.9\%$ ($\mathrm{PVF}^* = 13.85\%$). Because non-empty masks co-occur exclusively with spoof labels in standard training data, the decision layer relies on claim presence and global acoustic cues unless directly exposed to audio--claim conflicts.
    \item \textbf{Calibrated counterfactual BCE outperforms relative margin ranking:} Breaking this collinearity requires anchoring absolute decision scores rather than only ordering competing spans. At matched weight $\lambda = 0.20$, softplus margin ranking (\texttt{rk02}) maximizes relative position separation ($\mathrm{PVF}^* = 86.08\%$), but leaving absolute logits uncalibrated degrades detection $\mathrm{EER}$ to $15.23\%$, lowers $\mathrm{IoU}_{\mathrm{nat}}$ to $0.304$, and drops target-claim acceptance at $\tau_{\mathrm{EER}}$ to $68.4\%$ ($\mathrm{ERS}^* = 44.58\%$). By contrast, counterfactual BCE (\texttt{cf02}, $\lambda = 0.20$) directly pushes unsupported claims below the decision boundary, bringing verification to saturation across seeds ($\mathrm{PVF}^* = 81.08\%$) while preserving detection ($\mathrm{EER} = 9.47 \pm 0.72\%$) and localization ($\mathrm{IoU}_{\mathrm{nat}} = 0.440$, lifting $\mathrm{ERS}^*$ to $56.86\%$) with the widest separation between target and displaced acceptance ($92.5\%$ vs.\ $7.0\%$). Tracing the CF-BCE weight across $\lambda \in [0, 1.0]$ in Figure~\ref{fig:e2d_pareto} identifies a clear operating knee: even a mild weight ($\lambda = 0.01$, \texttt{cf001}) slashes displaced-claim acceptance to $3.4\%$ at $8.84\%$ $\mathrm{EER}$ ($\mathrm{PVF}^* = 51.64\%$), whereas overly strong penalties ($\lambda = 0.50$ in Table~\ref{tab:stage1_e2d} and $\lambda = 1.0$ in Figure~\ref{fig:e2d_pareto}) over-suppress nonempty claims, pulling target-claim acceptance down to $56.2\%$ at $\lambda = 0.50$ and raising $\mathrm{EER}$ to $13.59\%$--$15.90\%$ without further $\mathrm{PVF}^*$ gains.
    \item \textbf{Sufficiency of encoder-detached routing:} When training the compact AASIST backbone from scratch, allowing counterfactual gradients into the randomly initialized encoder (\texttt{w/o h.detach()}) naturally helps shape frame representations---improving mean $\mathrm{EER}$ ($9.47\% \to 8.26\%$), $\mathrm{IoU}_{\mathrm{nat}}$ ($0.440 \to 0.546$), and $\mathrm{ERS}^*$ ($56.86\% \to 66.12\%$)---alongside lower target-claim acceptance at $\tau_{\mathrm{EER}}$ ($85.1\%$ vs.\ $92.5\%$). Crucially for Phase~II, blocking counterfactual gradients from the encoder (\texttt{cf02}) still recovers nearly the full verification gain strictly within the downstream decision head ($81.08\%$ vs.\ $83.76\%$ $\mathrm{PVF}^*$, up from $10.48\%$).
\end{enumerate}

Together, Phase~I establishes two design principles for pretrained ALMs in Phase~II: (i) counterfactual supervision should use calibrated BCE at a moderate weight rather than unanchored ranking objectives, and (ii) once an encoder already represents spoofed frames, span verification can be learned purely in the downstream decision pathway without modifying acoustic representations.

\subsection{Phase II In-Domain Alignment on PartialSpoof}
\label{sec:res_indomain}

\begin{figure*}[t]
\centering
\includegraphics[width=\textwidth]{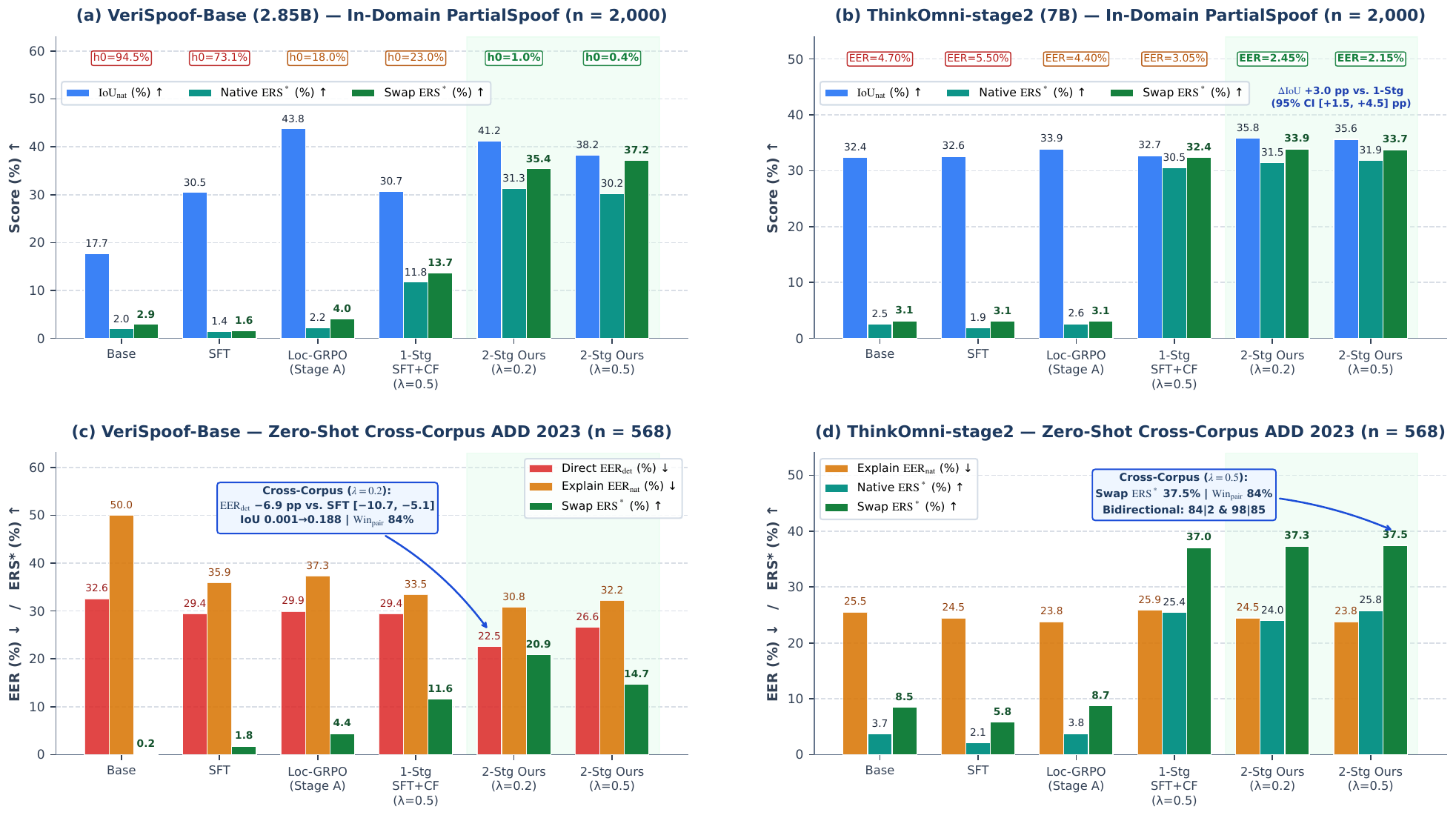}
\caption{Phase-II alignment summary for VeriSpoof ($2.85\text{B}$, $0.34\%$ LoRA) and ThinkOmni ($7\text{B}$, $0.11\%$ LoRA) on \textbf{(a, b)} in-domain speaker-disjoint PartialSpoof ($n=2{,}000$; $\mathrm{IoU}_{\mathrm{nat}}$ scaled in $\%$, with top badges reporting near-zero onset rate \texttt{h0} $= \texttt{head0}$ in Panel~a and $\mathrm{EER}_{\mathrm{nat}}$ in Panel~b) and \textbf{(c, d)} zero-shot cross-corpus ADD 2023 Track 2 ($n=568$, Section~\ref{sec:res_cross}). Decoupled \textsc{2-Stage} alignment suppresses near-zero onset bias, raises native and swap $\mathrm{ERS}^*$, and improves cross-corpus generalization.}
\label{fig:stage2_comp}
\end{figure*}

Guided by Phase~I, we freeze all pretrained acoustic modules and evaluate Phase-II self-attention LoRA alignment on speaker-disjoint PartialSpoof (\emph{PS-Paired-2000} and \emph{PS-Swap-200}) for VeriSpoof (Table~\ref{tab:vs_ps}, Figure~\ref{fig:stage2_comp}a) and ThinkOmni (Table~\ref{tab:tm_all} Panel~A, Figure~\ref{fig:stage2_comp}b).

\begin{table*}[t]
\centering
\caption{In-domain alignment on speaker-disjoint PartialSpoof (\emph{PS-Paired-2000}, $488$ native counterfactual pairs; \emph{PS-Swap-200}, $200$ bidirectional pairs) for \textbf{VeriSpoof} ($2.85\text{B}$, frozen audio encoder, $0.34\%$ LoRA; bold method name marks primary $\lambda = 0.2$, and bold numbers denote best column results). Hard spoof-verdict counts ($s > 0$) are reported as \texttt{TC}$|$\texttt{TW} for $(A_1,T_{\mathrm{corr}})$ vs.\ $(A_1,T_{\mathrm{wrong}})$---out of $488$ on Native, and out of $200$ per direction for late (\texttt{2.0s}, \texttt{inj20}) and early (\texttt{0.6s}, \texttt{inj06}) Swap insertions---while \texttt{A0TB} counts $s(A_0,T_{\mathrm{box}}) > 0$ across $200$ bona-fide controls. $^{\dagger}$Frozen non-E2D auxiliary frame classifier \texttt{tok\_head} (max-pooled frame score for $\mathrm{EER}_{\mathrm{det}}$; $0.5$ frame-probability threshold $\tau$ for interval localization).}
\label{tab:vs_ps}
\scriptsize
\setlength{\tabcolsep}{2.8pt}
\resizebox{\textwidth}{!}{%
\begin{tabular}{lcccccccc}
\toprule
Method Arm &
$\mathrm{EER}_{\mathrm{det}}\downarrow$ &
$\mathrm{EER}_{\mathrm{nat}}\downarrow$ &
$\mathrm{IoU}_{\mathrm{nat}}\uparrow$ &
\shortstack{\texttt{emit}$\uparrow|$\texttt{head0}$\downarrow$\\(\%)} &
\shortstack{Native $\mathrm{PVF}^*\uparrow$\\(\texttt{TC}$|$\texttt{TW}, \texttt{A0TB})} &
\shortstack{Native\\$\mathrm{ERS}^*\uparrow$} &
\shortstack{Swap $\mathrm{PVF}^*\uparrow$\\(\texttt{2.0s}; \texttt{0.6s} \texttt{TC}$|$\texttt{TW})} &
\shortstack{Swap $\mathrm{ERS}^*\uparrow$\\($\mathrm{Win}_{\mathrm{pair}}$ / $\mathrm{Pass}_0$)} \\
\midrule
\texttt{tok\_head} ($\tau{=}0.5$)$^{\dagger}$ &
$4.20\%$ & --- & $0.5398$ & $89.7 \mid 61.5$ & --- & --- & --- & --- \\
\midrule
\texttt{Base} (unaligned) &
$3.05\%$ & $5.65\%$ & $0.1768$ & $66.9 \mid 94.5$ & $1.07\%$ ($487{\mid}488$, $199/200$) & $2.02\%$ & $1.60\%$ ($200{\mid}200$; $200{\mid}200$) & $2.94\%$ ($12.5\%$ / $0.0\%$) \\
\texttt{SFT} &
$3.10\%$ & $3.25\%$ & $0.3047$ & $\mathbf{98.3} \mid 73.1$ & $0.73\%$ ($488{\mid}488$, $200/200$) & $1.43\%$ & $0.81\%$ ($200{\mid}200$; $200{\mid}200$) & $1.57\%$ ($7.0\%$ / $0.0\%$) \\
\textsc{Loc-GRPO} (Stage A) &
$\mathbf{2.95\%}$ & $4.35\%$ & $\mathbf{0.4377}$ & $93.6 \mid 18.0$ & $1.14\%$ ($488{\mid}488$, $200/200$) & $2.21\%$ & $2.12\%$ ($200{\mid}200$; $200{\mid}200$) & $4.05\%$ ($13.0\%$ / $0.0\%$) \\
\midrule
\textsc{1-Stage SFT+CF} ($\lambda=0.2$) &
$3.10\%$ & $3.50\%$ & $0.3085$ & $95.5 \mid 62.8$ & $10.24\%$ ($422{\mid}142$, $15/200$) & $15.37\%$ & $11.13\%$ ($193{\mid}11$; $184{\mid}52$) & $16.36\%$ ($96.0\%$ / $64.5\%$) \\
\textsc{1-Stage SFT+CF} ($\lambda=0.5$) &
$3.10\%$ & $3.30\%$ & $0.3072$ & $95.1 \mid 23.0$ & $7.28\%$ ($411{\mid}118$, $9/200$) & $11.77\%$ & $8.82\%$ ($194{\mid}18$; $177{\mid}20$) & $13.71\%$ ($93.5\%$ / $76.0\%$) \\
\textsc{1-Stage Joint} ($\lambda=0.5$) &
$3.10\%$ & $4.60\%$ & $0.2216$ & $70.7 \mid 73.4$ & $5.97\%$ ($411{\mid}252$, $19/200$) & $9.41\%$ & $10.88\%$ ($185{\mid}59$; $177{\mid}27$) & $14.60\%$ ($93.5\%$ / $55.5\%$) \\
\textsc{1-Stage Unfiltered} ($\lambda=0.5$) &
$3.15\%$ & $4.00\%$ & $0.2368$ & $75.1 \mid 77.0$ & $16.12\%$ ($336{\mid}122$, $5/200$) & $19.18\%$ & $26.80\%$ ($170{\mid}13$; $146{\mid}0$) & $25.15\%$ ($91.5\%$ / $66.0\%$) \\
\midrule
\textbf{\textsc{2-Stage Ours} ($\lambda=0.2$)} &
$3.05\%$ & $3.55\%$ & $0.4119$ & $94.8 \mid 1.0$ & $\mathbf{25.24\%}$ ($384{\mid}60$, $\mathbf{1/200}$) & $\mathbf{31.30\%}$ & $31.10\%$ ($188{\mid}0$; $136{\mid}1$) & $35.44\%$ ($\mathbf{98.0\%}$ / $66.0\%$) \\
\textsc{2-Stage Ours} ($\lambda=0.5$) &
$3.20\%$ & $3.35\%$ & $0.3825$ & $93.6 \mid \mathbf{0.4}$ & $25.00\%$ ($422{\mid}151$, $2/200$) & $30.24\%$ & $\mathbf{36.13\%}$ ($194{\mid}0$; $176{\mid}17$) & $\mathbf{37.16\%}$ ($93.5\%$ / $\mathbf{81.5\%}$) \\
\textsc{2-Stage Ours} ($\lambda=1.0$) &
$\mathbf{2.95\%}$ & $\mathbf{3.20\%}$ & $0.3946$ & $94.6 \mid 4.6$ & $12.70\%$ ($482{\mid}372$, $30/200$) & $19.22\%$ & $17.19\%$ ($194{\mid}141$; $186{\mid}122$) & $23.95\%$ ($95.0\%$ / $14.5\%$) \\
\bottomrule
\end{tabular}
}
\end{table*}

\paragraph{Finding 1: Online \textsc{Loc-GRPO} curbs near-zero onset collapse where teacher-forced SFT stalls}
On VeriSpoof (Table~\ref{tab:vs_ps}), pretrained \texttt{Base} emits spans on only $66.9\%$ of spoofed clips with severe onset collapse ($\mathrm{IoU}_{\mathrm{nat}} = 0.1768$, \texttt{head0} $= 94.5\%$, prepending a single-token $0.00$--$0.16\text{ s}$ head-block on $46.0\%$ of span-emitting spoofs). Teacher-forced \texttt{SFT} restores span emission ($98.3\%$) and lifts $\mathrm{IoU}_{\mathrm{nat}}$ to $0.3047$ ($\mathrm{EER}_{\mathrm{nat}} = 3.25\%$), yet leaves \texttt{head0} at $73.1\%$ because token-level cross-entropy does not penalize sequence-level onset templates under free generation. By directly optimizing union overlap and conditional anti-$0\text{ s}$ rewards on sampled rollouts, Stage-A \textsc{Loc-GRPO} boosts $\mathrm{IoU}_{\mathrm{nat}}$ to $0.4377$---closing most of the text-generation gap toward the frozen frame-level reference \texttt{tok\_head} ($0.5398$) while achieving lower utterance error ($2.95\%$ vs.\ $4.20\%$ $\mathrm{EER}_{\mathrm{det}}$)---and cuts \texttt{head0} to $18.0\%$. On ThinkOmni (Table~\ref{tab:tm_all}, Panel~A), where \texttt{Base} starts with higher overlap ($\mathrm{IoU}_{\mathrm{nat}} = 0.3237$) alongside an entrenched pretraining onset prior (\texttt{head0} $= 86.7\%$), \texttt{SFT} barely alters localization ($0.3258$, \texttt{head0} $= 83.2\%$), whereas $320$ steps of Stage-A \textsc{Loc-GRPO} lift $\mathrm{IoU}_{\mathrm{nat}}$ to $0.3386$ and lower $\mathrm{EER}_{\mathrm{nat}}$ from $4.70\%$ to $4.40\%$.

\begin{table*}[t]
\centering
\caption{In-domain and zero-shot cross-corpus alignment on \textbf{ThinkOmni} ($7\text{B}$, frozen \texttt{audio\_tower} + \texttt{XLS-R}, $0.11\%$ LoRA, evaluated on held-out templates; bold method names mark primary $\lambda = 0.5$, and bold numbers denote best results per panel) across speaker-disjoint PartialSpoof (Panel~A) and unseen ADD 2023 Track~2 \texttt{test} (Panel~B). Hard spoof-verdict counts \texttt{TC}$|$\texttt{TW} ($s > 0$) on $(A_1,T_{\mathrm{corr}})$ vs.\ $(A_1,T_{\mathrm{wrong}})$ and bona-fide false-claim counts \texttt{A0TB} follow Table~\ref{tab:vs_ps} (out of $272$ on Native and $100$ per Swap direction in Panel~B).}
\label{tab:tm_all}
\scriptsize
\setlength{\tabcolsep}{2.9pt}
\resizebox{\textwidth}{!}{%
\begin{tabular}{lcccccccc}
\toprule
Method Arm &
$\mathrm{EER}_{\mathrm{nat}}\downarrow$ &
$\mathrm{IoU}_{\mathrm{nat}}\uparrow$ &
\texttt{emit}$\uparrow$ &
\texttt{head0}$\downarrow$ &
\shortstack{Native $\mathrm{PVF}^*\uparrow$\\(\texttt{TC}$|$\texttt{TW}, \texttt{A0TB})} &
\shortstack{Native\\$\mathrm{ERS}^*\uparrow$} &
\shortstack{Swap $\mathrm{PVF}^*\uparrow$\\(\texttt{2.0s}; \texttt{0.6s} \texttt{TC}$|$\texttt{TW})} &
\shortstack{Swap $\mathrm{ERS}^*\uparrow$\\($\mathrm{Win}_{\mathrm{pair}}$ / $\mathrm{Pass}_0$)} \\
\midrule
\multicolumn{9}{l}{\textit{Panel A: Speaker-disjoint PartialSpoof (\emph{PS-Paired-2000}, $488$ native pairs + \emph{PS-Swap-200})}} \\
\texttt{Base} (unaligned) &
$4.70\%$ & $0.3237$ & $91.1\%$ & $86.7\%$ & $1.32\%$ ($488{\mid}488$, $200/200$) & $2.53\%$ & $1.64\%$ ($200{\mid}200$; $200{\mid}200$) & $3.12\%$ ($12.5\%$ / $0.0\%$) \\
\texttt{SFT} &
$5.50\%$ & $0.3258$ & $92.3\%$ & $83.2\%$ & $0.96\%$ ($488{\mid}488$, $200/200$) & $1.86\%$ & $1.61\%$ ($200{\mid}200$; $200{\mid}200$) & $3.06\%$ ($50.5\%$ / $0.0\%$) \\
\textsc{Loc-GRPO} (Stage A) &
$4.40\%$ & $0.3386$ & $92.2\%$ & $84.7\%$ & $1.34\%$ ($488{\mid}488$, $200/200$) & $2.58\%$ & $1.61\%$ ($200{\mid}200$; $200{\mid}200$) & $3.07\%$ ($16.5\%$ / $0.0\%$) \\
\textsc{1-Stage SFT+CF} ($\lambda=0.5$) &
$3.05\%$ & $0.3268$ & $95.0\%$ & $74.3\%$ & $28.66\%$ ($453{\mid}195$, $80/200$) & $30.54\%$ & $32.09\%$ ($183{\mid}36$; $185{\mid}124$) & $32.38\%$ ($\mathbf{85.0\%}$ / $26.5\%$) \\
\textsc{2-Stage GRPO$\to$CF} ($\lambda=0.2$) &
$2.45\%$ & $\mathbf{0.3578}$ & $\mathbf{97.1\%}$ & $\mathbf{63.6\%}$ & $28.09\%$ ($436{\mid}137$, $\mathbf{36/200}$) & $31.47\%$ & $\mathbf{32.20\%}$ ($173{\mid}20$; $174{\mid}101$) & $\mathbf{33.90\%}$ ($84.5\%$ / $\mathbf{33.0\%}$) \\
\textbf{\textsc{2-Stage GRPO$\to$CF} ($\lambda=0.5$)} &
$\mathbf{2.15\%}$ & $0.3563$ & $96.7\%$ & $65.6\%$ & $\mathbf{28.79\%}$ ($452{\mid}190$, $73/200$) & $\mathbf{31.85\%}$ & $32.02\%$ ($182{\mid}36$; $185{\mid}119$) & $33.73\%$ ($84.5\%$ / $29.0\%$) \\
\midrule
\multicolumn{9}{l}{\textit{Panel B: Zero-shot cross-corpus ADD 2023 Track~2 \texttt{test} (\emph{ADD-Paired-568}, $272$ native pairs + \emph{ADD-Swap-100})}} \\
\texttt{Base} (unaligned) &
$25.53\%$ & $0.3831$ & $69.4\%$ & $24.9\%$ & $1.94\%$ ($272{\mid}272$, $200/200$) & $3.69\%$ & $4.77\%$ ($100{\mid}100$; $100{\mid}100$) & $8.48\%$ ($3.0\%$ / $0.0\%$) \\
\texttt{SFT} &
$24.47\%$ & $0.3777$ & $69.7\%$ & $\mathbf{23.2\%}$ & $1.10\%$ ($272{\mid}272$, $200/200$) & $2.13\%$ & $3.13\%$ ($100{\mid}100$; $100{\mid}100$) & $5.79\%$ ($36.0\%$ / $0.0\%$) \\
\textsc{Loc-GRPO} (Stage A) &
$\mathbf{23.77\%}$ & $0.3842$ & $70.1\%$ & $23.6\%$ & $1.99\%$ ($272{\mid}272$, $200/200$) & $3.79\%$ & $4.93\%$ ($100{\mid}100$; $100{\mid}100$) & $8.74\%$ ($5.0\%$ / $0.0\%$) \\
\textsc{1-Stage SFT+CF} ($\lambda=0.5$) &
$25.88\%$ & $0.3826$ & $70.8\%$ & $23.9\%$ & $19.03\%$ ($184{\mid}113$, $109/200$) & $25.42\%$ & $35.87\%$ ($86{\mid}3$; $98{\mid}87$) & $37.03\%$ ($\mathbf{84.0\%}$ / $12.0\%$) \\
\textsc{2-Stage GRPO$\to$CF} ($\lambda=0.2$) &
$24.47\%$ & $\mathbf{0.3982}$ & $\mathbf{73.2\%}$ & $26.0\%$ & $17.15\%$ ($143{\mid}85$, $\mathbf{64/200}$) & $23.98\%$ & $35.07\%$ ($82{\mid}0$; $95{\mid}76$) & $37.29\%$ ($\mathbf{84.0\%}$ / $\mathbf{20.0\%}$) \\
\textbf{\textsc{2-Stage GRPO$\to$CF} ($\lambda=0.5$)} &
$\mathbf{23.77\%}$ & $0.3871$ & $\mathbf{73.2\%}$ & $25.5\%$ & $\mathbf{19.30\%}$ ($178{\mid}109$, $107/200$) & $\mathbf{25.76\%}$ & $\mathbf{36.28\%}$ ($84{\mid}2$; $98{\mid}85$) & $\mathbf{37.46\%}$ ($\mathbf{84.0\%}$ / $14.0\%$) \\
\bottomrule
\end{tabular}
}
\end{table*}

\paragraph{Finding 2: Improving localization alone leaves the claim-existence shortcut intact}
Consistent with Phase~I (\texttt{joint\_onp}), neither removing exposure bias nor improving temporal localization induces span verification on its own. Even after Stage-A \textsc{Loc-GRPO} more than doubles VeriSpoof's localization $\mathrm{IoU}$ (including from $0.1470$ to $0.3023$ on the exact $488$ recordings forming native counterfactual pairs), every arm trained without counterfactual conflict supervision across both architectures remains at in-domain $\mathrm{PVF}^* \le 2.12\%$ ($\mathrm{PVF}_{\mathrm{prob}} \le 0.3\%$). In both VeriSpoof and ThinkOmni, \texttt{Base}, \texttt{SFT}, and Stage-A \textsc{Loc-GRPO} assign positive spoof log-odds ($s > 0$) to virtually every non-empty claim regardless of where it points---accepting all $488/488$ native displaced claims, $200/200$ swap displaced claims in both directions ($\mathrm{Pass}_0 = 0.0\%$), and $199$--$200/200$ false claims on bona-fide speech. Notably, although ThinkOmni \texttt{SFT} lifts relative swap ranking $\mathrm{Win}_{\mathrm{pair}}$ from $12.5\%$ to $50.5\%$, its uncalibrated positive bias still classifies all $200/200$ displaced swap claims as spoof.

\paragraph{Finding 3: Decoupled two-stage alignment outperforms single-stage counterfactual training}
Comparing single-stage and two-stage baselines clarifies why localization grounding and counterfactual verification must be decoupled:
\begin{itemize}
    \item \textbf{VeriSpoof} (Table~\ref{tab:vs_ps}, Figure~\ref{fig:stage2_comp}a): Optimizing online RL and counterfactual rejection simultaneously from scratch (\textsc{1-Stage Joint}, $\lambda = 0.5$) penalizes verdicts before span proposals are grounded, stalling localization at $\mathrm{IoU}_{\mathrm{nat}} = 0.2216$ and \texttt{head0} $= 73.4\%$ (swap $\mathrm{ERS}^* = 14.60\%$); training the same single-stage objective on unfiltered speech (\textsc{1-Stage Unfiltered}) leaves localization similarly ungrounded ($\mathrm{IoU}_{\mathrm{nat}} = 0.2368$, \texttt{head0} $= 77.0\%$) despite stronger displaced-claim rejection. Conversely, GRPO-free \textsc{1-Stage SFT+CF} ($\lambda = 0.2$) learns strong swap ranking ($\mathrm{Win}_{\mathrm{pair}} = 96.0\%$, $\mathrm{Pass}_0 = 64.5\%$) but remains bottlenecked by SFT's exposure-biased localization ($\mathrm{IoU}_{\mathrm{nat}} = 0.3085$, \texttt{head0} $= 62.8\%$, capping swap $\mathrm{ERS}^* = 16.36\%$). Initializing Stage~B from Stage~A (\textsc{2-Stage Ours}, primary $\lambda = 0.2$) combines both capabilities. Relative to matched \textsc{1-Stage SFT+CF} ($\lambda = 0.2$), it lifts $\mathrm{IoU}_{\mathrm{nat}}$ from $0.3085$ to $0.4119$ ($\mathrm{EER}_{\mathrm{det}} = 3.05\%$, $\mathrm{EER}_{\mathrm{nat}} = 3.55\%$), drives \texttt{head0} from $62.8\%$ down to $1.0\%$ (eliminating $0.00$--$0.16\text{ s}$ head-blocks to $0.0\%$), and further cuts native displaced-claim acceptance to $60/488$ (from $142/488$ in \textsc{1-Stage} and $488/488$ in \texttt{Base}) as well as bona-fide false-claim acceptance to $1/200$ (from $15/200$ and $199/200$). On \texttt{Swap}, \textsc{2-Stage} ($\lambda = 0.2$) reaches $\mathrm{Win}_{\mathrm{pair}} = 98.0\%$ (up from $96.0\%$ in \textsc{1-Stage} and $12.5\%$ in \texttt{Base}) and $\mathrm{Pass}_0 = 66.0\%$ (vs.\ $64.5\%$ and $0.0\%$), more than doubling single-stage SFT+CF reliability to $31.30\%$ native and $35.44\%$ swap $\mathrm{ERS}^*$ ($\mathrm{PVF}_{\mathrm{prob}} = 78.5\%$ and $94.5\%$). Across secondary weights, raising $\lambda$ to $0.5$ boosts $\mathrm{Pass}_0$ to $81.5\%$ and peaks swap $\mathrm{ERS}^*$ at $37.16\%$, whereas over-weighting CF-BCE ($\lambda = 1.0$) degrades threshold calibration ($\mathrm{Pass}_0 = 14.5\%$, swap $\mathrm{PVF}^* = 17.19\%$), confirming $\lambda \in [0.2, 0.5]$ as the effective operating range.
    \item \textbf{ThinkOmni} (Table~\ref{tab:tm_all} Panel~A, Figure~\ref{fig:stage2_comp}b): Because \texttt{Base} begins without severe overlap collapse ($\mathrm{IoU}_{\mathrm{nat}} = 0.3237$), single-stage \textsc{1-Stage SFT+CF} ($\lambda = 0.5$) already reaches $85.0\%$ $\mathrm{Win}_{\mathrm{pair}}$, $26.5\%$ $\mathrm{Pass}_0$, and $32.38\%$ swap $\mathrm{ERS}^*$. Preceding Stage~B with Stage-A \textsc{Loc-GRPO} (\textsc{2-Stage GRPO$\to$CF}, primary $\lambda = 0.5$) nonetheless yields consistent gains: it more than halves $\mathrm{EER}_{\mathrm{nat}}$ relative to \texttt{Base} ($4.70\% \to 2.15\%$, $\Delta = -2.55\text{ pp}$, $95\%$ CI $[-3.66, -1.21]\text{ pp}$, vs.\ $3.05\%$ in \textsc{1-Stage}), improves $\mathrm{IoU}_{\mathrm{nat}}$ over matched-weight \textsc{1-Stage SFT+CF} ($0.3268 \to 0.3563$, $\Delta = +0.0295$, $95\%$ CI $[+0.0150, +0.0446]$), lowers \texttt{head0} from $74.3\%$ to $65.6\%$, cuts native displaced-claim acceptance to $190/488$ (from $195/488$ in \textsc{1-Stage} and $488/488$ in \texttt{Base}), and raises native and swap $\mathrm{ERS}^*$ to $31.85\%$ and $33.73\%$ (from $30.54\%$ and $32.38\%$). While paired ranking reaches $\mathrm{Win}_{\mathrm{pair}} = 84.5\%$, zero-threshold $\mathrm{Pass}_0$ ($29.0\%$, up from $26.5\%$ in \textsc{1-Stage}) remains more conservative because ThinkOmni accepts only $36/200$ displaced claims on late $2.0\text{ s}$ insertions but retains positive scores on $119/200$ displaced claims when the actual edit sits near $0.6\text{ s}$. Using a milder weight ($\lambda = 0.2$) further trims \texttt{head0} to $63.6\%$ ($\mathrm{IoU}_{\mathrm{nat}} = 0.3578$) and native displaced-claim acceptance to $137/488$, lifting $\mathrm{Pass}_0$ to $33.0\%$ and swap $\mathrm{ERS}^*$ to $33.90\%$.
\end{itemize}

\paragraph{Onset-stratified behavior and protocol-sensitivity checks}
Stratifying all $1{,}000$ test spoofs by first target onset confirms that \textsc{2-Stage} alignment suppresses false onset priors without sacrificing genuine utterance-initial edits. On the $530$ late-onset spoofs (first target $> 150\text{ ms}$), false $\le 50\text{ ms}$ starts drop from $93.6\%$ ($364/389$) to $0.6\%$ ($3/510$) in VeriSpoof ($\lambda = 0.2$) and from $91.2\%$ ($436/478$) to $69.4\%$ ($354/510$) in ThinkOmni ($\lambda = 0.5$). On the $465$ genuine utterance-initial spoofs (first target $\le 50\text{ ms}$, with the remaining $5$ clips starting in $50$--$150\text{ ms}$), VeriSpoof \textsc{2-Stage} rarely emits timestamps within $50\text{ ms}$ ($6$ vs.\ $263$ in \texttt{Base}) given its $0.16\text{ s}$ audio-token stride, yet it covers the initial segment's interior on $233$ clips and nearly doubles mean utterance $\mathrm{IoU}$ on this stratum from $0.1756$ to $0.3212$ (ThinkOmni preserves $400$ vs.\ $416$ first-segment overlaps in \texttt{Base} at $\mathrm{IoU}$ $0.3982$ vs.\ $0.4068$). Finally, utterance-level native joint reliability (Section~\ref{sec:protocols}) rises from $0.0\%$ in \texttt{Base} to $62.1\%$ on VeriSpoof ($\lambda = 0.2$, vs.\ $52.3\%$ for \textsc{1-Stage SFT+CF}) and $51.4\%$ on ThinkOmni ($\lambda = 0.5$; $59.0\%$ at $\lambda = 0.2$). Recomputing native $\mathrm{ERS}^*$ strictly over the $488$ native-pair clips preserves all rankings across \texttt{Base} $\to$ \textsc{1-Stage SFT+CF} $\to$ \textsc{2-Stage} ($2.00\% \to 14.79\% \to 28.29\%$ on VeriSpoof; $2.52\% \to 28.33\% \to 29.84\%$ on ThinkOmni), scoring VeriSpoof against raw unfiltered $0.01\text{ s}$ labels leaves $\mathrm{IoU}_{\mathrm{nat}}$ virtually unchanged ($0.4061$), and restricting native trials to displaced spans having zero unfiltered-$0.01\text{ s}$ overlap (and exact equal duration after $0.1\text{ s}$ rounding on ThinkOmni) likewise lifts native $\mathrm{PVF}^*$ from $1.25\%$ to $25.92\%$ ($n = 250$) on VeriSpoof and from $1.44\%$ to $29.17\%$ ($n = 170$) on ThinkOmni.

\subsection{Zero-Shot Cross-Corpus Generalization on ADD 2023 Track 2}
\label{sec:res_cross}

\begin{figure*}[t]
\centering
\includegraphics[width=\textwidth]{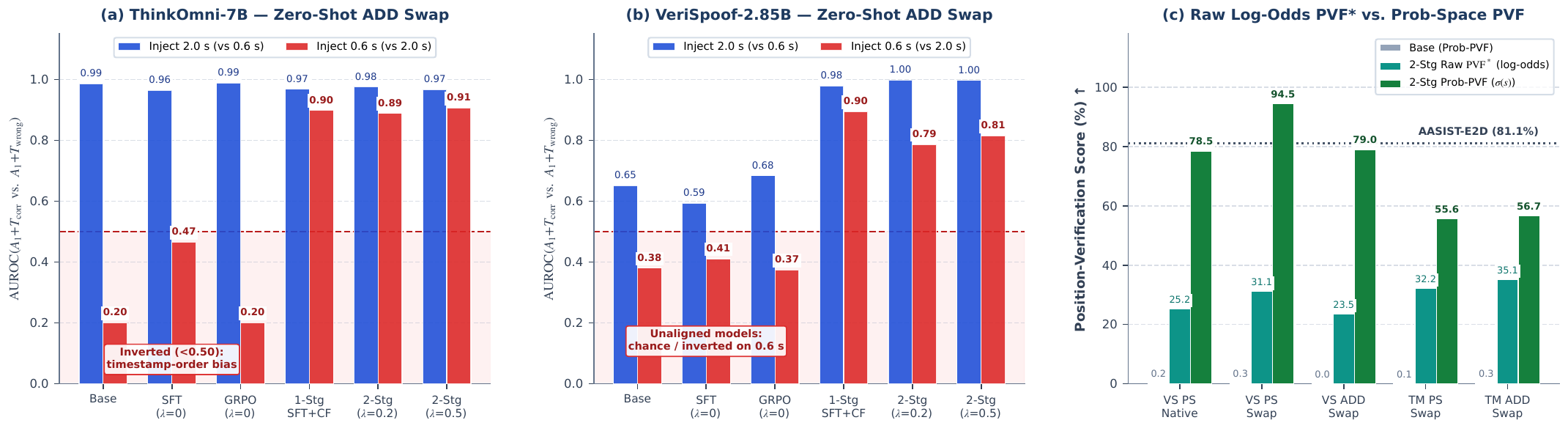}
\caption{Zero-shot directional swap ranking ($0.60\text{ s} \leftrightarrow 2.00\text{ s}$, $n=100$ pairs) and log-odds versus probability-scale verification. \textbf{(a, b)} Directional $\mathrm{AUROC}\big(s(A_1,T_{\mathrm{corr}})\text{ vs.\ }s(A_1,T_{\mathrm{wrong}})\big)$ on ADD 2023 Track~2 for ThinkOmni and VeriSpoof (\textsc{1-Stg SFT+CF} plotted at $\lambda=0.5$): unaligned models suffer from timestamp-order bias (inverting below $0.50$ at $0.6\text{ s}$), whereas counterfactual alignment restores high separation in both directions. \textbf{(c)} Raw log-odds $\mathrm{PVF}^*$ versus probability-space $\mathrm{PVF}_{\mathrm{prob}}$ (\texttt{Prob-PVF}, evaluated on $\sigma(s)$ at matched $\lambda=0.2$) across VeriSpoof (\texttt{VS}) and ThinkOmni (\texttt{TM}) on PartialSpoof (\texttt{PS}) and ADD 2023 (\texttt{ADD}), shown against white-box \textsc{AASIST-E2D} ($81.1\%$).}
\label{fig:bidir_auc}
\end{figure*}

Table~\ref{tab:tm_all} (Panel~B) and Table~\ref{tab:vs_add}, together with Figures~\ref{fig:stage2_comp}(c, d) and \ref{fig:bidir_auc}, evaluate zero-shot transfer to the unseen Mandarin ADD 2023 Track~2 \texttt{test} split (\emph{ADD-Paired-568} and \emph{ADD-Swap-100}), using checkpoints adapted exclusively on English PartialSpoof with zero ADD training or validation samples.

\begin{table*}[t]
\centering
\caption{Zero-shot cross-corpus transfer on unseen \textbf{ADD 2023 Track~2 \texttt{test}} (\emph{ADD-Paired-568}, $272$ native pairs; \emph{ADD-Swap-100}, $100$ bidirectional pairs) for \textbf{VeriSpoof} ($2.85\text{B}$; bold method name marks primary $\lambda = 0.2$, and bold numbers denote best column results) adapted solely on $45$-speaker English PartialSpoof. Hard spoof-verdict counts ($s > 0$) are reported as \texttt{TC}$|$\texttt{TW} out of $272$ (Native) and $100$ per direction for late (\texttt{2.0s}, \texttt{inj20}) and early (\texttt{0.6s}, \texttt{inj06}) Swap insertions, while \texttt{A0TB} counts $s(A_0,T_{\mathrm{box}}) > 0$ across $200$ bona-fide controls. $^{\dagger}$Frozen non-E2D auxiliary frame head \texttt{tok\_head} (max-pooled frame score for $\mathrm{EER}_{\mathrm{det}}$; $\tau=0.5$ frame-probability threshold for localization).}
\label{tab:vs_add}
\scriptsize
\setlength{\tabcolsep}{2.8pt}
\resizebox{\textwidth}{!}{%
\begin{tabular}{lcccccccc}
\toprule
Method Arm &
$\mathrm{EER}_{\mathrm{det}}\downarrow$ &
$\mathrm{EER}_{\mathrm{nat}}\downarrow$ &
$\mathrm{IoU}_{\mathrm{nat}}\uparrow$ &
\shortstack{\texttt{emit}$\uparrow|$\texttt{head0}$\downarrow$\\(\%)} &
\shortstack{Native $\mathrm{PVF}^*\uparrow$\\(\texttt{TC}$|$\texttt{TW}, \texttt{A0TB})} &
\shortstack{Native\\$\mathrm{ERS}^*\uparrow$} &
\shortstack{Swap $\mathrm{PVF}^*\uparrow$\\(\texttt{2.0s}; \texttt{0.6s} \texttt{TC}$|$\texttt{TW})} &
\shortstack{Swap $\mathrm{ERS}^*\uparrow$\\($\mathrm{Win}_{\mathrm{pair}}$ / $\mathrm{Pass}_0$)} \\
\midrule
\texttt{tok\_head} ($\tau{=}0.5$)$^{\dagger}$ &
$44.72\%$ & --- & $0.0729$ & $39.4 \mid 88.4$ & --- & --- & --- & --- \\
\midrule
\texttt{Base} (unaligned) &
$32.57\%$ & $50.00\%$ & $0.0010$ & $3.9 \mid 100.0$ & $0.91\%$ ($272{\mid}272$, $200/200$) & $0.17\%$ & $2.18\%$ ($100{\mid}100$; $100{\mid}100$) & $0.18\%$ ($2.0\%$ / $0.0\%$) \\
\texttt{SFT} &
$29.40\%$ & $35.92\%$ & $0.1151$ & $57.0 \mid 50.6$ & $0.85\%$ ($272{\mid}272$, $200/200$) & $1.59\%$ & $0.97\%$ ($100{\mid}100$; $100{\mid}100$) & $1.78\%$ ($7.0\%$ / $0.0\%$) \\
\textsc{Loc-GRPO} (Stage A) &
$29.93\%$ & $37.32\%$ & $0.1183$ & $48.2 \mid 16.8$ & $1.08\%$ ($272{\mid}272$, $200/200$) & $1.97\%$ & $2.70\%$ ($100{\mid}100$; $100{\mid}100$) & $4.39\%$ ($4.0\%$ / $0.0\%$) \\
\midrule
\textsc{1-Stage SFT+CF} ($\lambda=0.2$) &
$30.99\%$ & $34.86\%$ & $0.0910$ & $45.8 \mid 81.5$ & $5.08\%$ ($184{\mid}133$, $124/200$) & $6.52\%$ & $11.92\%$ ($100{\mid}77$; $99{\mid}89$) & $10.32\%$ ($\mathbf{95.0\%}$ / $9.0\%$) \\
\textsc{1-Stage SFT+CF} ($\lambda=0.5$) &
$29.40\%$ & $33.45\%$ & $0.1333$ & $52.1 \mid 6.1$ & $3.76\%$ ($189{\mid}144$, $130/200$) & $5.87\%$ & $10.26\%$ ($100{\mid}73$; $100{\mid}74$) & $11.59\%$ ($\mathbf{95.0\%}$ / $23.0\%$) \\
\textsc{1-Stage Joint} ($\lambda=0.5$) &
$32.22\%$ & $40.49\%$ & $0.0089$ & $6.7 \mid 73.7$ & $1.77\%$ ($213{\mid}210$, $161/200$) & $1.18\%$ & $5.13\%$ ($99{\mid}95$; $98{\mid}97$) & $1.51\%$ ($75.0\%$ / $1.0\%$) \\
\textsc{1-Stage Unfiltered} ($\lambda=0.5$) &
$31.69\%$ & $41.20\%$ & $0.0252$ & $14.4 \mid 70.7$ & $5.18\%$ ($145{\mid}113$, $126/200$) & $3.39\%$ & $10.83\%$ ($99{\mid}68$; $95{\mid}75$) & $4.09\%$ ($86.0\%$ / $13.0\%$) \\
\midrule
\textbf{\textsc{2-Stage Ours} ($\lambda=0.2$)} &
$\mathbf{22.54\%}$ & $\mathbf{30.81\%}$ & $\mathbf{0.1876}$ & $\mathbf{77.5} \mid 2.7$ & $\mathbf{9.15\%}$ ($111{\mid}74$, $\mathbf{19/200}$) & $\mathbf{12.30\%}$ & $\mathbf{23.49\%}$ ($96{\mid}1$; $55{\mid}15$) & $\mathbf{20.86\%}$ ($84.0\%$ / $\mathbf{42.0\%}$) \\
\textsc{2-Stage Ours} ($\lambda=0.5$) &
$26.58\%$ & $32.22\%$ & $0.1134$ & $63.0 \mid \mathbf{1.1}$ & $8.85\%$ ($227{\mid}180$, $81/200$) & $9.94\%$ & $20.88\%$ ($100{\mid}37$; $97{\mid}81$) & $14.70\%$ ($87.0\%$ / $16.0\%$) \\
\textsc{2-Stage Ours} ($\lambda=1.0$) &
$25.35\%$ & $32.04\%$ & $0.1304$ & $61.3 \mid 5.8$ & $4.84\%$ ($252{\mid}242$, $153/200$) & $7.05\%$ & $11.79\%$ ($100{\mid}96$; $100{\mid}97$) & $12.38\%$ ($88.0\%$ / $2.0\%$) \\
\bottomrule
\end{tabular}
}
\end{table*}

\paragraph{Finding 4: Frozen-encoder alignment generalizes zero-shot across languages, while span emission governs E2D recall}
Aligning the LLM decoder against frozen acoustic features improves or preserves zero-shot Mandarin detection and localization across both backbones, while exposing a clear distinction between direct classification and span-conditioned E2D inference. On VeriSpoof (Table~\ref{tab:vs_add}, Figure~\ref{fig:stage2_comp}c), the frozen auxiliary frame classifier \texttt{tok\_head} degrades sharply out of domain ($\mathrm{EER}_{\mathrm{det}} = 44.72\%$ max-pooled / $54.93\%$ mean-pooled, $\mathrm{IoU}_{\mathrm{nat}} = 0.0729$, \texttt{head0} $= 88.4\%$), and pretrained \texttt{Base} emits spans on only $3.9\%$ of manipulated ADD clips ($\mathrm{IoU}_{\mathrm{nat}} = 0.0010$, $\mathrm{EER}_{\mathrm{nat}} = 50.00\%$; single-stage \textsc{1-Stage Joint} likewise stalls at $\mathrm{IoU}_{\mathrm{nat}} = 0.0089$). Primary \textsc{2-Stage Ours} ($\lambda = 0.2$) lifts span emission to $77.5\%$ and $\mathrm{IoU}_{\mathrm{nat}}$ to $0.1876$ ($2.57\times$ \texttt{tok\_head}, \texttt{head0} $= 2.7\%$), lowering direct-prompt $\mathrm{EER}_{\mathrm{det}}$ from $32.57\%$ ($29.40\%$ matched \texttt{SFT}) to $22.54\%$ ($\Delta = -6.86\text{ pp}$ vs.\ \texttt{SFT}, $95\%$ CI $[-10.73, -5.11]\text{ pp}$) and E2D $\mathrm{EER}_{\mathrm{nat}}$ from $50.00\%$ ($35.92\%$ \texttt{SFT}) to $30.81\%$ ($\Delta = -5.11\text{ pp}$ vs.\ \texttt{SFT}, $95\%$ CI $[-10.22, -1.39]\text{ pp}$). The remaining $8.27\text{ pp}$ gap between E2D and direct detection reflects the span-conditioned verification contract: on the $64/284$ manipulated ADD clips where free generation omits an interval ($22.5\%$), the aligned decoder outputs a bona-fide verdict on $59/64$ recordings rather than bypassing the empty claim, whereas the direct detection prompt evaluates utterance authenticity without requiring span emission. On ThinkOmni (Table~\ref{tab:tm_all} Panel~B, Figure~\ref{fig:stage2_comp}d), where \texttt{Base} already localizes Mandarin manipulations without PartialSpoof's onset template ($\mathrm{IoU}_{\mathrm{nat}} = 0.3831$, \texttt{head0} $= 24.9\%$, $\mathrm{EER}_{\mathrm{nat}} = 25.53\%$), \textsc{2-Stage} alignment preserves detection ($\mathrm{EER}_{\mathrm{nat}} = 23.77\%$ at $\lambda = 0.5$, with $95\%$ bootstrap CIs overlapping zero against \texttt{Base}, \texttt{SFT}, and \textsc{1-Stage}) and nudges $\mathrm{IoU}_{\mathrm{nat}}$ to $0.3982$ at $\lambda = 0.2$ ($\Delta = +0.0205$ over \texttt{SFT}, $95\%$ CI $[+0.0036, +0.0391]$), confirming that English LoRA adaptation does not impair cross-lingual perception.

\paragraph{Finding 5: Two-stage alignment resolves timestamp-order bias in ranking, yet zero-threshold calibration lags on early insertions}
Directional ranking $\mathrm{AUROC}\big(s(A_1, T_{\mathrm{corr}})\text{ vs.\ }s(A_1, T_{\mathrm{wrong}})\big)$ on \emph{ADD-Swap-100} (Figure~\ref{fig:bidir_auc}a, b) exposes a pronounced numerical timestamp-order bias in unaligned detectors. Pretrained ThinkOmni reaches $\mathrm{AUROC} = 0.986$ when the edit sits at $2.0\text{ s}$ yet inverts below chance to $0.201$ at $0.6\text{ s}$ ($0.897 / 0.321$ on PartialSpoof; $0.652 / 0.380$ for VeriSpoof \texttt{Base} on ADD): because unaligned decoders favor later timestamps over earlier ones ($100.0\%$ directional wins at $2.0\text{ s}$ vs.\ $3.0\%$ at $0.6\text{ s}$ in ThinkOmni), paired bidirectional ranking collapses to $\mathrm{Win}_{\mathrm{pair}} = 3.0\%$ on ThinkOmni and $2.0\%$ on VeriSpoof ($\mathrm{Pass}_0 = 0.0\%$ on both), while all $272/272$ native displaced claims and $200/200$ bona-fide false claims receive positive spoof scores. Decoupled \textsc{2-Stage} alignment restores bidirectional ranking on both architectures while highlighting stricter zero-threshold ($s = 0$) calibration differences:
\begin{itemize}
    \item \textbf{ThinkOmni} (primary $\lambda = 0.5$): On \emph{ADD-Swap-100}, \textsc{2-Stage} restores directional AUROCs to $0.967 / 0.907$ and lifts $\mathrm{Win}_{\mathrm{pair}}$ from $3.0\%$ to $84.0\%$ ($95.0\%$ wins at $2.0\text{ s}$ and $89.0\%$ at $0.6\text{ s}$), whereas under the fixed $s = 0$ threshold $\mathrm{Pass}_0$ reaches only $14.0\%$ ($20.0\%$ at $\lambda = 0.2$). Whereas $2.0\text{ s}$ displaced-claim acceptance drops to $2/100$ ($84{\mid}2$), early $0.6\text{ s}$ trials retain an elevated positive score intercept ($98{\mid}85$, or $95{\mid}76$ at $\lambda = 0.2$) even though pairwise ranking reliably orders $T_{0.6}$ above $T_{2.0}$. Overall reliability nonetheless rises from $8.48\%$ to $37.46\%$ in swap $\mathrm{ERS}^*$ and from $3.69\%$ to $25.76\%$ in native $\mathrm{ERS}^*$ (with native joint reliability rising from $0.0\%$ to $30.9\%$, and native $\mathrm{PVF}^*$ rising from $2.02\%$ to $17.24\%$ on the $221$ pairs having strictly equal one-decimal durations).
    \item \textbf{VeriSpoof} (primary $\lambda = 0.2$): \textsc{2-Stage} lifts directional AUROCs to $0.998 / 0.787$, raises $\mathrm{Win}_{\mathrm{pair}}$ from $2.0\%$ to $84.0\%$, cuts bona-fide false-claim acceptance from $200/200$ to $19/200$, and boosts native and swap $\mathrm{ERS}^*$ to $12.30\%$ and $20.86\%$ (native joint reliability $0.0\% \to 20.2\%$). Comparing matched $\lambda = 0.2$ single-stage \textsc{1-Stage SFT+CF} with \textsc{2-Stage} clarifies the threshold trade-off: \textsc{1-Stage SFT+CF} attains $95.0\%$ $\mathrm{Win}_{\mathrm{pair}}$ while keeping most displaced claims above zero ($100{\mid}77$ and $99{\mid}89$, leaving $\mathrm{Pass}_0 = 9.0\%$ and $\mathrm{IoU}_{\mathrm{nat}} = 0.0910$), whereas \textsc{2-Stage} more than doubles $\mathrm{IoU}_{\mathrm{nat}}$ ($0.1876$) and raises $\mathrm{Pass}_0$ nearly fivefold to $42.0\%$ by rejecting displaced claims in both directions ($96{\mid}1$ and $55{\mid}15$), accompanied by more conservative positive recall on early $0.6\text{ s}$ insertions and native targets ($111{\mid}74$).
\end{itemize}
Finally, Figure~\ref{fig:bidir_auc}c reconciles the numerical scale of ALM log-odds $\mathrm{PVF}^*$ ($23.5\%$--$35.1\%$ at matched $\lambda = 0.2$) with single-logit \textsc{AASIST-E2D} ($81.1\%$): mapping multi-token log-odds through $\sigma(s)$ discounts extreme negative $T_0$ baselines (Section~\ref{sec:metrics}), yielding $\mathrm{PVF}_{\mathrm{prob}}$ of $78.5\%$--$94.5\%$ on VeriSpoof and $55.6\%$--$56.7\%$ on ThinkOmni across the PartialSpoof and ADD 2023 swap benchmarks plotted in Figure~\ref{fig:bidir_auc}c (plus PartialSpoof native on VeriSpoof), versus $\le 0.3\%$ on unaligned \texttt{Base}.

\begin{figure*}[t]
\centering
\includegraphics[width=\textwidth]{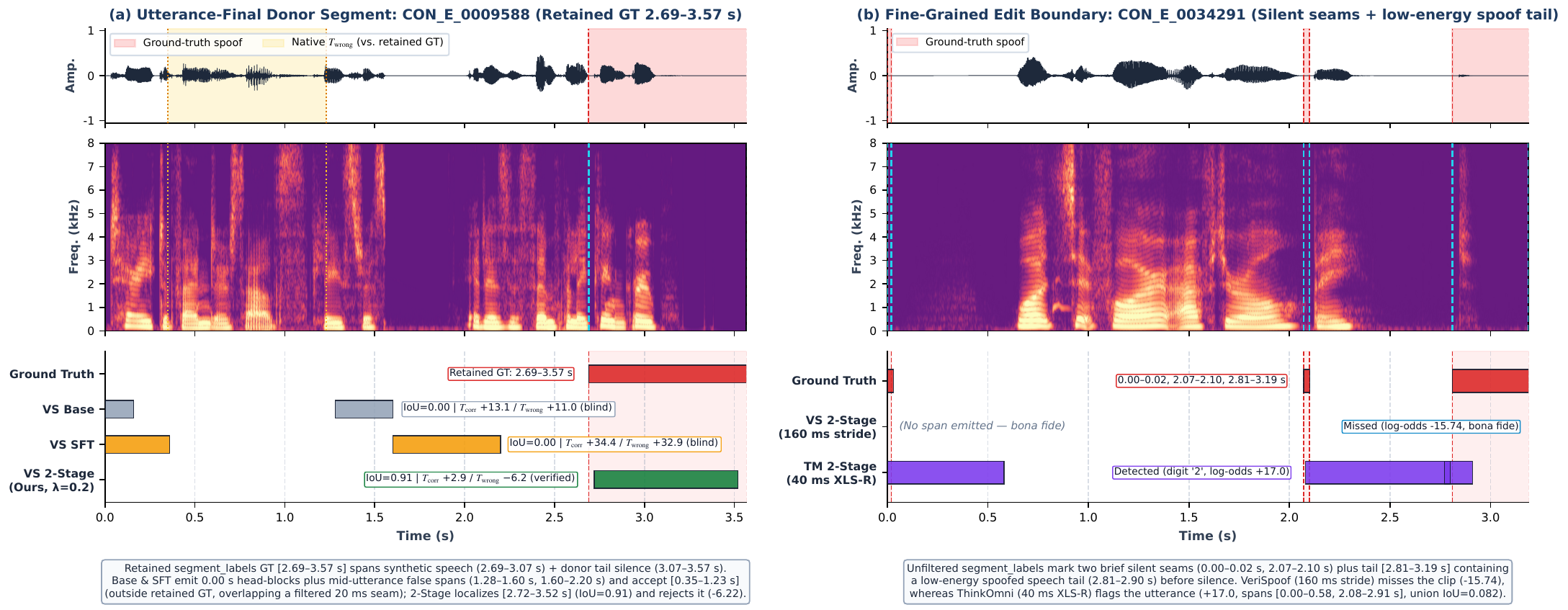}
\caption{Qualitative acoustic case study on PartialSpoof test speech showing waveforms, wideband spectrograms ($10\text{ ms}$ Hann window), official \texttt{segment\_labels} donor boundaries (dashed lines), and outputs for VeriSpoof (\texttt{VS}) and ThinkOmni (\texttt{TM}). \textbf{(a) Utterance-final donor segment (\texttt{CON\_E\_0009588}, retained ground-truth [GT] $2.69$--$3.57\text{ s}$):} the spliced donor spans synthetic speech ($2.69$--$3.07\text{ s}$, high-frequency cutoff at $2.69\text{ s}$) plus trailing donor silence ($3.07$--$3.57\text{ s}$); \texttt{VS Base} and \texttt{VS SFT} emit $0.00\text{ s}$ head-blocks alongside mid-utterance false spans ($1.28$--$1.60\text{ s}$ and $1.60$--$2.20\text{ s}$, $\mathrm{IoU}=0.00$) and accept the displaced claim $[0.35, 1.23]\text{ s}$ ($+11.0$ and $+32.9$ log-odds, overlapping only a filtered $20\text{ ms}$ seam annotation at $1.12$--$1.14\text{ s}$), whereas \textsc{2-Stage} ($\lambda=0.2$) localizes $[2.72, 3.52]\text{ s}$ ($\mathrm{IoU}=0.91$) and rejects $[0.35, 1.23]\text{ s}$ ($-6.22$ log-odds). \textbf{(b) Fine-grained edit boundary (\texttt{CON\_E\_0034291}):} unfiltered \texttt{segment\_labels} mark two brief silent seams ($0.00$--$0.02\text{ s}$, $2.07$--$2.10\text{ s}$) and a trailing donor segment ($2.81$--$3.19\text{ s}$) containing a brief low-energy spoofed speech tail ($2.81$--$2.90\text{ s}$) before silence; VeriSpoof ($160\text{ ms}$ stride) misses the clip ($-15.74$ log-odds), whereas ThinkOmni ($40\text{ ms}$ XLS-R stride) flags the utterance ($+17.0$ log-odds, merged spans $[0.00, 0.58]\text{ s}$ and $[2.08, 2.91]\text{ s}$, union $\mathrm{IoU}=0.082$).}
\label{fig:qual_case}
\end{figure*}

\subsection{Fine-Grained Diagnostics: Multi-Segment Behavior, Free-Generation Consistency, and Robustness}
\label{sec:res_diagnostics}

Eight targeted diagnostics examine unconstrained generation, internal mechanisms, acoustic and partition robustness, and deployment cost:

\paragraph{1. Alignment turns free-generation overlap--verdict correlation positive, though zero-overlap reports remain positive}
To test whether Stage-B prefix verification transfers to unconstrained generation (illustrated qualitatively in Figure~\ref{fig:qual_case}a), we compute the Spearman rank correlation $\rho$ between each utterance's free-generation localization $\mathrm{IoU}$ and its free-generation verdict log-odds across span-emitting spoofs in \emph{PS-Paired-2000} ($n = 669$--$983$ across VeriSpoof arms). Unaligned models exhibit slightly negative correlation---\texttt{Base}: $\rho = -0.066$, \texttt{SFT}: $\rho = -0.033$, and \textsc{Loc-GRPO}: $\rho = -0.105$ ($p = 0.0013$)---assigning marginally higher spoof scores when emitted spans miss the manipulation. \textsc{2-Stage} ($\lambda = 0.2$) turns this correlation significantly positive ($\rho = +0.228$, $p = 1.12 \times 10^{-12}$), yielding higher mean spoof log-odds when $\mathrm{IoU} \ge 0.50$ ($+5.37$) than when $\mathrm{IoU} = 0$ ($+3.21$). Nevertheless, all $24$ nonempty free-generation reports having zero overlap with retained targets still receive positive spoof scores (mean $+3.21$), bounding how far externally clamped rejection transfers to self-generated localization errors.

\paragraph{2. Alignment improves multi-segment spoofs while inducing architecture-specific span consolidation}
Over half ($54.3\%$) of partial spoofs in \emph{PS-Paired-2000} contain multiple disjoint edits ($457$ single-segment, $363$ two-segment, and $180$ three-or-more-segment clips). Stratifying by retained segment count confirms consistent gains across all strata on both architectures:
\begin{itemize}
    \item \textbf{VeriSpoof} (\texttt{Base} $\to$ \textsc{2-Stage}, $\lambda = 0.2$): lifts $\mathrm{IoU}$ and native $\mathrm{PVF}^*$ on \texttt{1-seg} ($0.190 \to 0.472$; $1.3\% \to 27.4\%$; $\mathrm{EER}_{\mathrm{nat}}$ $4.8\% \to 3.7\%$), \texttt{2-seg} ($0.185 \to 0.350$; $0.9\% \to 23.3\%$; $\mathrm{EER}_{\mathrm{nat}}$ $8.3\% \to 4.7\%$), and \texttt{3+seg} ($0.125 \to 0.384$ [$3.1\times$]; $0.8\% \to 23.3\%$; $\mathrm{EER}_{\mathrm{nat}}$ $0.4\% \to 2.2\%$). Because Stage~A rewards union-merged overlap, VeriSpoof converges to $0.94$--$0.98$ predicted spans per spoof ($0.92$--$0.99$ across $\lambda \in \{0.2, 0.5\}$), consolidating closely spaced edits into one broad interval (Section~\ref{sec:limitations}).
    \item \textbf{ThinkOmni} (\texttt{Base} $\to$ \textsc{2-Stage}, $\lambda = 0.5$): improves $\mathrm{IoU}$ (exceeding \textsc{1-Stage} in every stratum) and native $\mathrm{PVF}^*$ on \texttt{1-seg} ($0.279 \to 0.339$ vs.\ $0.296$ \textsc{1-Stage}; $1.7\% \to 30.1\%$; $\mathrm{EER}_{\mathrm{nat}}$ $6.0\% \to 2.7\%$), \texttt{2-seg} ($0.361 \to 0.373$ vs.\ $0.351$; $1.0\% \to 27.8\%$; $\mathrm{EER}_{\mathrm{nat}}$ $4.6\% \to 2.2\%$), and \texttt{3+seg} ($0.361 \to 0.367$ vs.\ $0.356$; $0.8\% \to 27.3\%$; $\mathrm{EER}_{\mathrm{nat}}$ $1.3\% \to 1.8\%$), while scaling its emitted span count monotonically with edit multiplicity ($2.43 \to 2.80 \to 3.35$ spans).
\end{itemize}

\paragraph{3. Both anti-$0\text{ s}$ and coverage rewards are necessary for Stage-A grounding}
Table~\ref{tab:reward_ablation} ablates the conditional onset penalty $-0.2\,\mathbb{I}_{0\text{-hall}}$ and coverage term $+0.3\,\mathrm{Cov}$ in Eq.~\eqref{eq:grpo_reward} on VeriSpoof ($800$ Stage-A steps). Removing $\mathbb{I}_{0\text{-hall}}$ leaves PartialSpoof near-zero starts stuck at $73.1\%$ (matching \texttt{SFT}), dropping $\mathrm{IoU}_{\mathrm{nat}}$ from $0.4377$ to $0.3857$ and worsening $\mathrm{EER}_{\mathrm{nat}}$ from $4.35\%$ to $7.60\%$; on ADD 2023, the apparent $\mathrm{IoU}_{\mathrm{nat}}$ uptick ($0.1183 \to 0.1456$) comes purely from reverting to ungrounded $0\text{ s}$-onset over-emission (\texttt{head0} jumps from $16.8\%$ to $56.7\%$ while $\mathrm{EER}_{\mathrm{det}}$ worsens from $29.93\%$ to $32.04\%$). Conversely, removing $\mathrm{Cov}$ encourages overly narrow intervals, lowering PartialSpoof $\mathrm{IoU}_{\mathrm{nat}}$ ($0.4377 \to 0.4121$) and degrading ADD $\mathrm{EER}_{\mathrm{nat}}$ ($37.32\%$ to $40.32\%$).

\begin{table*}[t]
\centering
\caption{Stage-A \textsc{Loc-GRPO} reward component ablation on VeriSpoof ($800$ online steps) evaluated on speaker-disjoint PartialSpoof ($n=2{,}000$) and zero-shot ADD 2023 Track~2 ($n=568$).}
\label{tab:reward_ablation}
\scriptsize
\setlength{\tabcolsep}{3.8pt}
\resizebox{\textwidth}{!}{%
\begin{tabular}{lcccccccccc}
\toprule
& \multicolumn{5}{c}{PartialSpoof ($n=2{,}000$)} & \multicolumn{5}{c}{Zero-Shot ADD 2023 ($n=568$)} \\
\cmidrule(lr){2-6}\cmidrule(lr){7-11}
Stage-A Variant & $\mathrm{EER}_{\mathrm{det}}\downarrow$ & $\mathrm{EER}_{\mathrm{nat}}\downarrow$ & $\mathrm{IoU}_{\mathrm{nat}}\uparrow$ & \texttt{emit}$\uparrow$ & \texttt{head0}$\downarrow$ & $\mathrm{EER}_{\mathrm{det}}\downarrow$ & $\mathrm{EER}_{\mathrm{nat}}\downarrow$ & $\mathrm{IoU}_{\mathrm{nat}}\uparrow$ & \texttt{emit}$\uparrow$ & \texttt{head0}$\downarrow$ \\
\midrule
\textbf{Full \textsc{Loc-GRPO}} ($\mathrm{IoU}+0.3\,\mathrm{Cov}-0.2\,\mathbb{I}_{0\text{-hall}}$) & $\mathbf{2.95\%}$ & $\mathbf{4.35\%}$ & $\mathbf{0.4377}$ & $93.6\%$ & $18.0\%$ & $29.93\%$ & $\mathbf{37.32\%}$ & $0.1183$ & $48.2\%$ & $16.8\%$ \\
\texttt{w/o} $\mathbb{I}_{0\text{-hall}}$ ($\text{penalty}=0$) & $3.00\%$ & $7.60\%$ & $0.3857$ & $\mathbf{94.7\%}$ & $73.1\%$ & $32.04\%$ & $37.68\%$ & $\mathbf{0.1456}$ & $\mathbf{57.8\%}$ & $56.7\%$ \\
\texttt{w/o} $\mathrm{Cov}$ ($\text{weight}=0$) & $3.00\%$ & $5.05\%$ & $0.4121$ & $92.3\%$ & $\mathbf{9.1\%}$ & $\mathbf{29.58\%}$ & $40.32\%$ & $0.1184$ & $50.0\%$ & $\mathbf{4.2\%}$ \\
\bottomrule
\end{tabular}
}
\end{table*}

\paragraph{4. Frozen-encoder truth readability stays invariant while LoRA re-routes span decoding}
Repeating the $5$-fold speaker-grouped linear probe on last-layer audio-token states across aligned checkpoints (\ref{app:probes}, Table~\ref{tab:app_probes}) confirms that ground-truth linear readability ($\mathrm{gt}\to\mathrm{gt}$) remains invariant across all arms ($0.923$--$0.930$ on VeriSpoof; $0.640$--$0.644$ on ThinkOmni across the $400$-clip test diagnostic subset, with \texttt{Base} at $0.640$). Meanwhile, linear cross-readability ($\mathrm{gt}\to\mathrm{cl}$, the AUROC of the truth probe $w_{\mathrm{gt}}$ in predicting model-emitted spans) rises markedly on VeriSpoof ($0.522 \to 0.696$ under \textsc{2-Stage}, $\lambda = 0.2$), whereas on ThinkOmni it stays near $0.50$ even as \textsc{2-Stage} ($\lambda = 0.5$) retains a $3.3\times$ larger truth--claim weight cosine than \textsc{1-Stage SFT+CF} ($+0.090$ vs.\ $+0.027$), showing that self-attention LoRA alters downstream decoding readout without modifying acoustic representations.

\paragraph{5. Gains hold without retraining on unfiltered silent, sub-$200\text{ ms}$, and full-utterance spoofs}
Evaluating the saved \textsc{2-Stage} checkpoints directly---with zero retraining---on an unfiltered $16$-speaker PartialSpoof split retaining all $21.6\%$ silent-only splices, $7.2\%$ sub-$200\text{ ms}$ fragments, and $6.4\%$ whole-utterance spoofs (\ref{app:unfiltered}, Table~\ref{tab:app_unfiltered}) confirms out-of-filter stability: VeriSpoof \textsc{2-Stage} ($\lambda = 0.2 / 0.5$) lowers $\mathrm{EER}_{\mathrm{nat}}$ from $10.50\%$ (\texttt{Base}) to $7.90\% / 7.00\%$ and reaches $29.74\% / 29.30\%$ native $\mathrm{ERS}^*$ (vs.\ $18.13\%$ \textsc{1-Stage Unfiltered}), while ThinkOmni \textsc{2-Stage} ($\lambda = 0.2 / 0.5$) lowers unfiltered $\mathrm{EER}_{\mathrm{nat}}$ from $5.75\%$ to $2.26\% / 3.50\%$. ThinkOmni's stronger sensitivity to brief and silent edits matches frontend temporal resolution: its XLS-R branch steps at $40\text{ ms}$ versus VeriSpoof's $160\text{ ms}$ Qwen3-ASR stride, resolving subtle splice seams and brief low-energy spoof tails (Figure~\ref{fig:qual_case}b).

\paragraph{6. Bidirectional swap verification remains stable across splice-boundary crossfade durations}
To verify that \texttt{Swap} performance does not rely on abrupt concatenation clicks, Table~\ref{tab:fade_sens} tests aligned \textsc{2-Stage} checkpoints across $0\text{ ms}$ (hard cut), $10\text{ ms}$, and $50\text{ ms}$ linear boundary fades. Moving from $0\text{ ms}$ to $50\text{ ms}$ shifts VeriSpoof's \texttt{Swap} $\mathrm{PVF}^*$ by only $-0.85\text{ pp}$ on PartialSpoof ($30.96\% \to 30.11\%$) and $-0.26\text{ pp}$ on ADD 2023 ($23.16\% \to 22.90\%$), keeping directional AUROCs steady at $0.998$--$0.999 / 0.943$--$0.946$ and $0.996$--$0.997 / 0.786$--$0.797$. ThinkOmni likewise maintains high verification across all fade widths ($32.25\%$--$34.45\%$ on PartialSpoof; $33.91\% \to 40.38\%$ at $50\text{ ms}$ on ADD 2023), confirming that verification tracks segment-level acoustic anomalies within the cited span rather than abrupt boundary click transients.

\begin{table*}[t]
\centering
\caption{Sensitivity of aligned \textsc{2-Stage} models to splice-boundary linear crossfade duration ($0\text{ ms}$, $10\text{ ms}$, $50\text{ ms}$) on bidirectional \texttt{Swap} waveforms. Each cell reports $\mathrm{PVF}^*$, $\mathrm{PVF}_{\mathrm{prob}}$, and directional ranking AUROCs on late ($\mathrm{AUROC}_{2.0}$) and early ($\mathrm{AUROC}_{0.6}$) insertions. VeriSpoof ($\lambda=0.2$) is evaluated on full PartialSpoof ($n=200$) and ADD 2023 ($n=100$) swap sets, and ThinkOmni ($\lambda=0.5$) on fixed $n=100$ and $n=60$ subsets (independent multi-fade waveform synthesis accounts for minor $0.14$--$1.90\text{ pp}$ shifts at $10\text{ ms}$ relative to Tables~\ref{tab:vs_ps}--\ref{tab:vs_add}).}
\label{tab:fade_sens}
\footnotesize
\setlength{\tabcolsep}{8pt}
\begin{tabular}{lccc}
\toprule
Aligned Model (\textsc{2-Stage}) & $0\text{ ms}$ & $10\text{ ms}$ & $50\text{ ms}$ \\
\midrule
\multicolumn{4}{l}{\textit{Panel A: In-Domain PartialSpoof Swap ($\mathrm{PVF}^*$ / $\mathrm{PVF}_{\mathrm{prob}}$ / $\mathrm{AUROC}_{2.0}$ / $\mathrm{AUROC}_{0.6}$)}} \\
VeriSpoof ($\lambda=0.2$) & $30.96\% / 94.3\% / 0.998 / 0.943$ & $30.96\% / 94.2\% / 0.998 / 0.946$ & $30.11\% / 93.5\% / 0.999 / 0.943$ \\
ThinkOmni ($\lambda=0.5$) & $34.45\% / 53.2\% / 0.986 / 0.838$ & $32.25\% / 50.9\% / 0.970 / 0.863$ & $33.13\% / 52.7\% / 0.955 / 0.919$ \\
\midrule
\multicolumn{4}{l}{\textit{Panel B: Zero-Shot ADD 2023 Swap ($\mathrm{PVF}^*$ / $\mathrm{PVF}_{\mathrm{prob}}$ / $\mathrm{AUROC}_{2.0}$ / $\mathrm{AUROC}_{0.6}$)}} \\
VeriSpoof ($\lambda=0.2$) & $23.16\% / 79.5\% / 0.996 / 0.797$ & $23.17\% / 78.5\% / 0.997 / 0.786$ & $22.90\% / 78.5\% / 0.997 / 0.787$ \\
ThinkOmni ($\lambda=0.5$) & $33.91\% / 50.5\% / 0.948 / 0.873$ & $34.38\% / 51.5\% / 0.946 / 0.901$ & $40.38\% / 59.7\% / 0.994 / 0.912$ \\
\bottomrule
\end{tabular}
\end{table*}

\paragraph{7. Official A01--A06 training generalizes across unseen vocoders, while double shift narrows zero-threshold calibration}
Table~\ref{tab:vs_official_a01_a06} adapts VeriSpoof exclusively on official PartialSpoof \texttt{train}/\texttt{dev} ($40$ speakers, six spoofing attacks A01--A06). Across the unseen spoofing algorithms of official PartialSpoof \texttt{eval} (A07--A19, Panel~A), \texttt{SFT} remains trapped in onset bias and blind acceptance (\texttt{head0} $= 86.5\%$, $\mathrm{Win}_{\mathrm{pair}} = 9.5\%$, $\mathrm{Pass}_0 = 0.0\%$), whereas \textsc{2-Stage} transfers strongly: zero-retuning $\lambda = 0.2$ eliminates false onset starts (\texttt{head0} $= 0.3\%$, $0/200$ \texttt{A0TB}, $\mathrm{Win}_{\mathrm{pair}} = 89.0\%$) with conservative early-position recall ($22{\mid}6$, $\mathrm{Pass}_0 = 10.0\%$), and $\lambda = 0.5$ restores balanced calibration across unseen vocoders ($\mathrm{EER}_{\mathrm{det}} = 2.65\%$, $\mathrm{IoU}_{\mathrm{nat}} = 0.4346$, $\mathrm{Win}_{\mathrm{pair}} = 96.5\%$, $\mathrm{Pass}_0 = 72.0\%$, and swap $\mathrm{ERS}^* = 29.42\%$ vs.\ $14.95\%$ \textsc{1-Stage SFT+CF}). Under simultaneous vocoder-pool and language shift to Mandarin ADD 2023 (Panel~B), \textsc{2-Stage} still achieves the lowest zero-shot detection errors ($\mathrm{EER}_{\mathrm{det}} = 27.46\%$, $\mathrm{EER}_{\mathrm{nat}} = 28.87\%$--$29.58\%$) and lifts $\mathrm{Win}_{\mathrm{pair}}$ from $2.0\%$ to $62.0\%$--$75.0\%$, but training counterfactual calibration on only six English attacks weakens zero-threshold rejection (native $\mathrm{PVF}^* = 2.43\%$--$3.27\%$ and $\mathrm{Pass}_0 = 10.0\%$--$15.0\%$, trailing \textsc{1-Stage SFT+CF} at $5.36\%$ and $64.0\%$), indicating that cross-lingual zero-threshold calibration benefits from broader source-attack diversity.

\begin{table*}[t]
\centering
\caption{Official-partition transfer on \textbf{VeriSpoof} ($2.85\text{B}$) adapted solely on official PartialSpoof \texttt{train}/\texttt{dev} (\textbf{A01--A06}) and evaluated on PartialSpoof \texttt{eval} (\textbf{A07--A19}, Panel~A) and unseen cross-corpus ADD 2023 Track~2 \texttt{test} (Panel~B). Hard spoof-verdict counts \texttt{TC}$|$\texttt{TW} and bona-fide false-claim counts \texttt{A0TB} follow Tables~\ref{tab:vs_ps} and \ref{tab:vs_add}; bold method names mark zero-retuning transfer of the Tier-1 primary weight ($\lambda = 0.2$), and bold numbers denote best results per panel.}
\label{tab:vs_official_a01_a06}
\scriptsize
\setlength{\tabcolsep}{2.8pt}
\resizebox{\textwidth}{!}{%
\begin{tabular}{lcccccccc}
\toprule
Method Arm (A01--A06) &
$\mathrm{EER}_{\mathrm{det}}\downarrow$ &
$\mathrm{EER}_{\mathrm{nat}}\downarrow$ &
$\mathrm{IoU}_{\mathrm{nat}}\uparrow$ &
\shortstack{\texttt{emit}$\uparrow|$\texttt{head0}$\downarrow$\\(\%)} &
\shortstack{Native $\mathrm{PVF}^*\uparrow$\\(\texttt{TC}$|$\texttt{TW}, \texttt{A0TB})} &
\shortstack{Native\\$\mathrm{ERS}^*\uparrow$} &
\shortstack{Swap $\mathrm{PVF}^*\uparrow$\\(\texttt{2.0s}; \texttt{0.6s} \texttt{TC}$|$\texttt{TW})} &
\shortstack{Swap $\mathrm{ERS}^*\uparrow$\\($\mathrm{Win}_{\mathrm{pair}}$ / $\mathrm{Pass}_0$)} \\
\midrule
\multicolumn{9}{l}{\textit{Panel A: Official PartialSpoof \texttt{eval} (A07--A19, \emph{PS-Paired-2000} + \emph{PS-Swap-200})}} \\
\texttt{Base} (unaligned) &
$3.05\%$ & $5.65\%$ & $0.1768$ & $66.9 \mid 94.5$ & $1.07\%$ ($487{\mid}488$, $199/200$) & $2.02\%$ & $1.60\%$ ($200{\mid}200$; $200{\mid}200$) & $2.94\%$ ($12.5\%$ / $0.0\%$) \\
\texttt{SFT} &
$2.95\%$ & $3.45\%$ & $0.3418$ & $96.2 \mid 86.5$ & $0.96\%$ ($488{\mid}488$, $200/200$) & $1.86\%$ & $1.13\%$ ($200{\mid}200$; $200{\mid}200$) & $2.18\%$ ($9.5\%$ / $0.0\%$) \\
\textsc{Loc-GRPO} (Stage A) &
$2.70\%$ & $\mathbf{3.00\%}$ & $\mathbf{0.4588}$ & $97.0 \mid 46.8$ & $1.12\%$ ($488{\mid}488$, $200/200$) & $2.19\%$ & $2.20\%$ ($200{\mid}200$; $200{\mid}200$) & $4.19\%$ ($7.0\%$ / $0.0\%$) \\
\textsc{1-Stage SFT+CF} ($\lambda=0.2$) &
$2.90\%$ & $3.55\%$ & $0.3087$ & $\mathbf{97.5} \mid 63.3$ & $10.60\%$ ($316{\mid}66$, $\mathbf{0/200}$) & $15.78\%$ & $9.86\%$ ($23{\mid}1$; $158{\mid}0$) & $14.95\%$ ($92.0\%$ / $11.0\%$) \\
\textbf{\textsc{2-Stage Ours} ($\lambda=0.2$)} &
$2.80\%$ & $3.35\%$ & $0.3513$ & $95.7 \mid \mathbf{0.3}$ & $9.73\%$ ($161{\mid}19$, $\mathbf{0/200}$) & $15.24\%$ & $16.40\%$ ($132{\mid}0$; $22{\mid}6$) & $22.36\%$ ($89.0\%$ / $10.0\%$) \\
\textsc{2-Stage Ours} ($\lambda=0.5$) &
$\mathbf{2.65\%}$ & $3.80\%$ & $0.4346$ & $95.1 \mid 7.0$ & $\mathbf{12.91\%}$ ($345{\mid}102$, $1/200$) & $\mathbf{19.91\%}$ & $\mathbf{22.24\%}$ ($189{\mid}3$; $151{\mid}4$) & $\mathbf{29.42\%}$ ($\mathbf{96.5\%}$ / $\mathbf{72.0\%}$) \\
\midrule
\multicolumn{9}{l}{\textit{Panel B: Unseen Cross-Corpus ADD 2023 Track~2 \texttt{test} (\emph{ADD-Paired-568} + \emph{ADD-Swap-100})}} \\
\texttt{Base} (unaligned) &
$32.57\%$ & $50.00\%$ & $0.0010$ & $3.9 \mid 100.0$ & $0.91\%$ ($272{\mid}272$, $200/200$) & $0.17\%$ & $2.18\%$ ($100{\mid}100$; $100{\mid}100$) & $0.18\%$ ($2.0\%$ / $0.0\%$) \\
\texttt{SFT} &
$28.87\%$ & $37.32\%$ & $0.0956$ & $53.2 \mid 88.7$ & $0.93\%$ ($272{\mid}272$, $200/200$) & $1.69\%$ & $1.35\%$ ($100{\mid}100$; $100{\mid}100$) & $2.37\%$ ($4.0\%$ / $0.0\%$) \\
\textsc{Loc-GRPO} (Stage A) &
$29.05\%$ & $33.80\%$ & $\mathbf{0.1651}$ & $63.7 \mid 37.0$ & $0.86\%$ ($272{\mid}272$, $200/200$) & $1.64\%$ & $2.09\%$ ($100{\mid}100$; $100{\mid}100$) & $3.71\%$ ($6.0\%$ / $0.0\%$) \\
\textsc{1-Stage SFT+CF} ($\lambda=0.2$) &
$32.04\%$ & $37.68\%$ & $0.0976$ & $50.0 \mid 66.9$ & $\mathbf{5.36\%}$ ($71{\mid}50$, $\mathbf{68/200}$) & $\mathbf{6.92\%}$ & $11.05\%$ ($88{\mid}14$; $92{\mid}12$) & $10.37\%$ ($\mathbf{93.0\%}$ / $\mathbf{64.0\%}$) \\
\textbf{\textsc{2-Stage Ours} ($\lambda=0.2$)} &
$\mathbf{27.46\%}$ & $\mathbf{28.87\%}$ & $0.0801$ & $\mathbf{75.7} \mid \mathbf{0.5}$ & $2.43\%$ ($110{\mid}117$, $92/200$) & $3.72\%$ & $9.34\%$ ($99{\mid}37$; $84{\mid}70$) & $8.62\%$ ($62.0\%$ / $15.0\%$) \\
\textsc{2-Stage Ours} ($\lambda=0.5$) &
$\mathbf{27.46\%}$ & $29.58\%$ & $0.1578$ & $73.6 \mid 3.4$ & $3.27\%$ ($194{\mid}185$, $145/200$) & $5.42\%$ & $\mathbf{12.11\%}$ ($100{\mid}80$; $98{\mid}84$) & $\mathbf{13.70\%}$ ($75.0\%$ / $10.0\%$) \\
\bottomrule
\end{tabular}
}
\end{table*}

\paragraph{8. Merged LoRA adapters add zero inference overhead, whereas long rationales dominate latency}
Table~\ref{tab:compute_rtf} reports single-A40 ($48\text{ GB}$) training wall-clock time, inference latency, Real-Time Factor (RTF), and peak GPU memory across $50$ test clips (mean duration $3.345\text{ s}$). Merging rank-$16$ LoRA weights into the base LLM incurs zero per-token architectural overhead: VeriSpoof runs well faster than real time in both direct ($258.7\text{ ms}$, $\mathrm{RTF} = 0.08$) and full E2D ($2.32\text{ s}$, $\mathrm{RTF} = 0.69$) modes, whereas ThinkOmni's long free-form \texttt{<think>} rollouts require $21.0\text{ s}$ per clip ($\mathrm{RTF} = 6.28$, vs.\ $12.3\text{ ms}$ and $\mathrm{RTF} = 0.0037$ for white-box \textsc{AASIST-E2D}).

\begin{table*}[t]
\centering
\caption{Training compute, inference latency, Real-Time Factor (RTF), and peak GPU memory on a single NVIDIA A40 ($48\text{ GB}$) across $50$ unseen PartialSpoof clips (mean duration $3.345\text{ s}$ before fixed-window padding). Merged LoRA adapters incur zero per-token architectural overhead relative to the unaligned base E2D decoder.}
\label{tab:compute_rtf}
\scriptsize
\setlength{\tabcolsep}{4.2pt}
\resizebox{\textwidth}{!}{%
\begin{tabular}{lccccc}
\toprule
Architecture & \shortstack{Trainable\\Params} & \shortstack{Training Wall-Clock\\(1$\times$A40)} & \shortstack{Inference\\Mode} & \shortstack{Latency\\(ms/utterance)} & \shortstack{RTF ($\downarrow$)\\(Peak GPU Memory)} \\
\midrule
\textsc{AASIST-E2D} & $0.63\text{M}$ ($100\%$) & $9\text{ min}$/seed ($10$ epochs) & Full E2D ($4\text{ s}$) & $12.3\text{ ms}$ & $0.0037$ ($<2\text{ GB}$) \\
VeriSpoof ($2.85\text{B}$) & $9.7\text{M}$ ($0.34\%$ LoRA) & Stage A: $99.2\text{ min}$ + Stage B: $96.4\text{ min}$ (\texttt{SFT}: $13.4\text{ min}$) & Direct / Full E2D & $258.7$ / $2{,}320.4\text{ ms}$ & $0.0773$ / $0.6936$ ($6.56\text{ GB}$) \\
ThinkOmni ($7\text{B}$) & $10.1\text{M}$ ($0.11\%$ of $9.2\text{B}$) & Stage A: $152.3\text{ min}$ + Stage B: $57.1\text{ min}$ (\texttt{SFT}: $20.1\text{ min}$) & Full E2D (\texttt{<think>}) & $21{,}001.2\text{ ms}$ & $6.2776$ ($23.21\text{ GB}$) \\
\bottomrule
\end{tabular}%
}
\end{table*}

\section{Discussion and Limitations}
\label{sec:discussion}
% ==============================================================================

\subsection{Unlocking Latent Cross-Lingual Cues via Lightweight Decoder Alignment}
\label{sec:disc_probe}

A central positive finding of our study is that ungrounded timestamps and unverified verdicts in pretrained E2D detectors stem from a reversible autoregressive readout bottleneck rather than a representational deficit. Because frozen audio-token representations already encode manipulation locations linearly in-domain (Section~\ref{sec:audit_track1})---consistent with VeriSpoof's built-in auxiliary frame classifier (\texttt{tok\_head})---a natural question is whether aligning the E2D language decoder offers any advantage over pairing a separate frame-level localizer with a standalone utterance classifier. Our results demonstrate two clear advantages of end-to-end decoder alignment. First, predicting intervals from a side-branch classifier while computing the verdict independently reduces to a decide-then-explain interface (analogous to \texttt{dte} in Section~\ref{sec:res_stage1}) whose reported spans have no causal link to the decision, whereas conditioning an unaligned decoder on generated spans induces blind text compliance (Section~\ref{sec:audit_track2}). By contrast, two-stage LoRA adaptation ($0.11\%$--$0.34\%$ trainable parameters) establishes causal, acoustically verified coupling within a single autoregressive pass at zero added inference cost once merged. Second, aligning the language decoder unlocks substantially stronger cross-lingual generalization from the frozen acoustic frontend than a domain-trained shallow frame head: on unseen Mandarin ADD 2023 speech, VeriSpoof's frozen \texttt{tok\_head} degrades sharply toward chance detection and weak localization, whereas our aligned decoder markedly improves both zero-shot detection and interval localization over the exact same frozen encoder without auxiliary inference heads (Section~\ref{sec:res_cross}). Post-alignment probing (\ref{app:probes}) confirms that these gains arise from re-routing autoregressive readout while preserving the underlying linear readability of manipulated frames.

\subsection{From Text Compliance to Span-Conditioned Acoustic Verification: Design Principles}
\label{sec:disc_implications}

Our results also advance chain-of-thought faithfulness from passive auditing to actionable multimodal alignment. Whereas classical NLP studies frame unfaithful reasoning either as post-hoc rationalization with little causal effect on the final answer \citep{Lanham2023_CoTFaithfulness} or as rationales concealing an unacknowledged biasing cue \citep{Turpin2023_UnfaithfulCoT}, pretrained partial-spoof E2D models exhibit strong causal text dependence without acoustic verification. Inserting a timestamp markedly elevates spoof confidence even when displaced onto bona-fide speech, a shortcut that text-edit consistency objectives \citep{VeriSpoof2026} only reinforce. Crucially, our experiments demonstrate that heterogeneous open-weight audio-language models can be shifted from blind claim-presence compliance toward \emph{span-conditioned acoustic verification} under controlled audio--claim conflicts. Across both VeriSpoof and ThinkOmni, decoupled two-stage alignment simultaneously improves free-generation localization overlap, sharply suppresses displaced- and false-claim acceptance on fixed waveforms, and eliminates unidirectional timestamp-order bias---lifting paired bidirectional ranking from $2\%$--$12.5\%$ to $84\%$--$98\%$ on in-domain English PartialSpoof and under zero-shot cross-corpus transfer to Mandarin ADD 2023. These verification gains come without trading off detection accuracy: aligned models preserve or lower E2D utterance-level error ($\mathrm{EER}_{\mathrm{nat}}$) across speaker-disjoint, unfiltered (\ref{app:unfiltered}), and cross-lingual evaluations, while on VeriSpoof alignment further couples free-generation spoof confidence positively to span overlap and transfers across unseen vocoder pools (Section~\ref{sec:res_diagnostics}).

Three empirically validated design principles emerge for explainable speech forensic systems:
\begin{enumerate}
    \item \textbf{Audit verification under fixed-audio conflict and bidirectional symmetry:} Combining unedited native target-versus-displaced trials with paired bidirectional position swaps directly measures waveform verification without synthetic splicing on native speech while canceling fixed timestamp-order preferences that inflate unidirectional scores (Section~\ref{sec:protocols}).
    \item \textbf{Route verification in the language decoder over frozen acoustic frontends:} Consistent with encoder-detached counterfactual learning in our white-box study (Section~\ref{sec:res_stage1}), lightweight self-attention LoRA over frozen multilingual encoders suffices to align both span generation and acoustic verification without overwriting pretraining representations needed for cross-corpus and cross-lingual transfer.
    \item \textbf{Ground interval generation before calibrating counterfactual decision boundaries:} Sequential decoupling---first overcoming exposure-biased onset priors via online sequence-level reinforcement learning (\textsc{Loc-GRPO}) and then calibrating absolute decision boundaries via balanced counterfactual binary cross-entropy---avoids the localization collapse of simultaneous from-scratch training and consistently surpasses single-stage counterfactual baselines in localization overlap while maintaining strong position verification (Section~\ref{sec:res_indomain}).
\end{enumerate}

\subsection{Limitations and Future Work}
\label{sec:limitations}

Several technical limitations point to concrete directions for future research:
\begin{enumerate}
    \item \textbf{Residual corpus-specific onset bias under constrained rollout budgets:} Two-stage alignment largely eliminates false near-zero starts on late-onset PartialSpoof edits in VeriSpoof, yet ThinkOmni retains a noticeable onset bias on late-onset PartialSpoof utterances (though not on ADD 2023). Beyond ThinkOmni's stronger pretraining layout prior on PartialSpoof, this gap reflects our compute-saving compromise for its long free-form \texttt{<think>} traces---using a shorter Stage-A rollout budget and replacing online reinforcement anchoring with teacher-forced SFT during Stage~B. Combining rationale-length control with continued online RL anchoring or cross-modal attention adaptation is a direct next step.
    \item \textbf{Multi-segment consolidation under union-overlap rewards:} Optimizing union-merged overlap and coverage encourages VeriSpoof, given its coarser $160\text{ ms}$ audio-token stride, to merge closely spaced manipulations into a single encompassing interval rather than enumerating disjoint edits separately (unlike ThinkOmni, whose finer stride scales predicted span counts with edit multiplicity; Section~\ref{sec:res_diagnostics}). Incorporating segment-matched F1 \citep{MIST2026_SF1} or explicit inter-segment gap penalties \citep{Xiao2026_BoundaryReg} into \textsc{Loc-GRPO} rewards can encourage finer multi-region splitting.
    \item \textbf{Fixed-threshold calibration shifts and off-policy versus free-generation gaps:} Two inference-time gaps warrant further work. First, although alignment consistently restores bidirectional pairwise ranking across positions and corpora, pass rates at a fixed zero-log-odds threshold ($s = 0$) remain sensitive to baseline score shifts on early utterance positions and under simultaneous vocoder-and-language transfer, motivating lightweight post-hoc or domain-adaptive threshold calibration. Second, because Stage~B trains on externally constructed counterfactual prefixes, unconstrained free generation still exhibits two residual behaviors: omitting spans on unfamiliar cross-lingual clips lowers E2D recall relative to direct rationaleless detection as a consequence of empty-claim consistency, and the small minority of self-generated in-domain spans that miss the true edit entirely still receive positive spoof scores (Section~\ref{sec:res_diagnostics}). Mining the model's own mislocalized rollouts as on-policy counterfactual negatives during Stage~B offers a natural remedy.
    \item \textbf{Latency of long free-form rationales and seamless neural speech editing:} Unlike VeriSpoof's concise structured fields, generating multi-hundred-token \texttt{<think>} rationales in $7\text{B}$ ThinkOmni exceeds real-time latency (Table~\ref{tab:compute_rtf}), motivating rationale distillation into compact forensic templates. Finally, whereas existing public benchmarks construct partial deepfakes primarily via segment concatenation or local substitution, extending fixed-audio verification protocols to seamless end-to-end neural speech inpainting and flow-matching editing represents an important frontier for speech forensics.
\end{enumerate}

% ==============================================================================
\section{Conclusion}
\label{sec:conclusion}
% ==============================================================================

Explain-then-decide (E2D) audio-language models promise auditable partial speech deepfake detection, yet auditing VeriSpoof and ThinkOmni reveals two coupled decoding failures despite linearly readable frame representations: \emph{representation--report dissociation}, where generated timestamps collapse onto corpus onset templates, and a \emph{claim-existence shortcut}, where verdicts follow span presence rather than verifying the cited waveform region. To evaluate genuine forensic faithfulness without waveform-erasure confounding, we introduced a conflict-controlled causal framework that separates position-specific verification from blind text compliance and unclaimed acoustic bypass, couples verification with free-generation localization overlap, and pairs unedited native counterfactuals with bidirectional position swaps that rule out fixed timestamp-order biases.

Guided by a white-box study showing that calibrated counterfactual supervision over detached acoustic features outperforms unanchored margin ranking, we proposed a decoupled two-stage self-attention LoRA alignment framework over frozen acoustic encoders. Updating only $0.11\%$--$0.34\%$ of parameters at zero merged inference cost, Stage~A grounds interval generation via online sequence-level reinforcement learning (\textsc{Loc-GRPO}), and Stage~B breaks the claim-existence shortcut via balanced counterfactual binary cross-entropy. Across both backbones, two-stage alignment improves free-generation localization over single-stage counterfactual training, sharply suppresses false and displaced claim acceptance on fixed audio, lifts paired bidirectional verification from $2\%$--$12.5\%$ to $84\%$--$98\%$ across English PartialSpoof and unseen cross-corpus Mandarin ADD 2023 Track~2, and preserves or lowers E2D utterance-level detection error ($\mathrm{EER}_{\mathrm{nat}}$) across speaker-disjoint, unfiltered, and cross-corpus benchmarks (as well as unseen-vocoder transfer on VeriSpoof). Extending calibrated, on-policy counterfactual alignment to domain-shifted decision thresholds and seamless neural speech editing offers a principled path toward verifiable multimodal speech forensics.

% ==============================================================================
\appendix
% ==============================================================================

\section{Zero-Retraining Verification on Unfiltered PartialSpoof Speech}
\label{app:unfiltered}

\setcounter{table}{0}

To verify that our conclusions do not depend on the audible-voicing filter of Section~\ref{sec:audit_setup}, we evaluate the saved checkpoints from Tables~\ref{tab:vs_ps} and \ref{tab:tm_all}---with zero retraining---on unfiltered $16$-speaker PartialSpoof test splits retaining all official $\ge 0.01\text{ s}$ manipulation annotations. VeriSpoof is evaluated on $1{,}000$ utterances ($500$ bona fide and $500$ partial spoofs, yielding $182$ native counterfactual pairs), naturally comprising $324$ audibly voiced ($64.8\%$), $108$ silent-only ($21.6\%$), $36$ sub-$200\text{ ms}$ ($7.2\%$), and $32$ high-coverage or whole-utterance ($6.4\%$, spoof fraction $> 0.90$) spoofs. Given ThinkOmni's longer rationale generation time (Table~\ref{tab:compute_rtf}), we evaluate it on a $400$-utterance subset ($204$ bona fide and $196$ spoofs; $75$ native pairs) with matched subclass proportions ($129$ voiced, $43$ silent-only, $14$ sub-$200\text{ ms}$, and $10$ whole-utterance spoofs). Every displaced interval in these native pairs has zero intersection with any raw $\ge 0.01\text{ s}$ annotated segment.

Table~\ref{tab:app_unfiltered} highlights three findings. First, without retraining on unfiltered data, two-stage alignment lowers overall $\mathrm{EER}_{\mathrm{nat}}$ and substantially lifts localization and verification reliability ($\mathrm{ERS}^*$) relative to \texttt{Base} across both models; on VeriSpoof, it also markedly outperforms \textsc{1-Stage Unfiltered} (trained directly on unfiltered speech) in both $\mathrm{IoU}_{\mathrm{nat}}$ and native $\mathrm{ERS}^*$, confirming that Stage-A sequence grounding transfers cleanly across unfiltered speech. Second, silent-only and sub-$200\text{ ms}$ splices naturally incur higher subclass EERs than voiced edits because pause splices carry minimal vocal-tract synthesis cues; ThinkOmni resolves these brief and low-energy edits more accurately than VeriSpoof, consistent with its finer $40\text{ ms}$ XLS-R frame stride versus VeriSpoof's $160\text{ ms}$ stride (Section~\ref{sec:res_diagnostics}). Third, ThinkOmni's whole-utterance subclass EER reflects its three-way label scheme (Section~\ref{sec:audit_setup}), which assigns separate digits to fully spoofed (\texttt{1}) and partially fake (\texttt{2}) speech whereas our E2D score measures partial-spoof versus bona-fide log-odds (\texttt{2} vs.\ \texttt{0}). On the $10$ whole-utterance spoofs, pretrained \texttt{Base} splits predictions across all three digits ($19.3\%$ subclass EER), whereas two-stage alignment assigns positive spoof scores to $9$ of $10$ clips, cutting subclass EER to $9.4\%$--$9.9\%$ (bounded by the $10\%$ single-clip step size).

\begin{table*}[t]
\centering
\caption{Zero-retraining evaluation on the unfiltered $16$-speaker PartialSpoof test set retaining audibly voiced (\texttt{voiced}), sub-$200\text{ ms}$ ($<0.2\text{ s}$), silent-only (\texttt{sil}), and whole-utterance (\texttt{full}) edits. Panel~(a): VeriSpoof ($n=1{,}000$, $182$ native pairs). Panel~(b): ThinkOmni ($n=400$, $75$ native pairs). Metric definitions follow Table~\ref{tab:vs_ps}; bold method names mark primary weights, and bold numbers denote best results per panel.}
\label{tab:app_unfiltered}
\scriptsize
\setlength{\tabcolsep}{3.2pt}
\resizebox{\textwidth}{!}{%
\begin{tabular}{lcccccccc}
\toprule
Method Arm &
$\mathrm{EER}_{\mathrm{det}}\downarrow$ &
$\mathrm{EER}_{\mathrm{nat}}\downarrow$ &
$\mathrm{IoU}_{\mathrm{nat}}\uparrow$ &
\shortstack{\texttt{emit}$\uparrow|$\texttt{head0}$\downarrow$\\(\%)} &
\shortstack{Native $\mathrm{PVF}^*\uparrow$\\ {[}$\mathrm{PVF}_{\mathrm{prob}}${]}} &
\shortstack{Native\\$\mathrm{ERS}^*\uparrow$} &
\shortstack{\texttt{TC}$|$\texttt{TW}\\(\texttt{A0TB})} &
\shortstack{Subclass $\mathrm{EER}_{\mathrm{nat}}$\\(\texttt{voiced}/$<0.2\text{s}$/\texttt{sil}/\texttt{full})} \\
\midrule
\multicolumn{9}{l}{\textit{(a) VeriSpoof ($n=1{,}000$ unfiltered: $500$ real + $500$ fake [$324$ voiced, $108$ sil, $36$ $<0.2\text{ s}$, $32$ full])}} \\
\texttt{Base} &
$5.80\%$ & $10.50\%$ & $0.1464$ & $53.4 \mid 93.6$ & $0.91\%$ [$0.3\%$] & $1.71\%$ & $182{\mid}182$ ($198/200$) & $4.2\% / 16.9\% / 19.4\% / 0.1\%$ \\
\texttt{SFT} &
$6.20\%$ & $\mathbf{6.80\%}$ & $0.2653$ & $\mathbf{92.4} \mid 74.2$ & $0.69\%$ [$0.0\%$] & $1.34\%$ & $182{\mid}182$ ($200/200$) & $2.0\% / 6.9\% / 17.7\% / 1.7\%$ \\
\textsc{Loc-GRPO} &
$\mathbf{5.60\%}$ & $8.80\%$ & $\mathbf{0.3549}$ & $82.6 \mid 22.8$ & $1.08\%$ [$0.0\%$] & $2.09\%$ & $182{\mid}182$ ($200/200$) & $2.1\% / 16.5\% / 20.7\% / 0.3\%$ \\
\textsc{1-Stage Unfiltered} &
$6.00\%$ & $7.40\%$ & $0.1928$ & $64.2 \mid 76.6$ & $17.11\%$ [$69.9\%$] & $18.13\%$ & $113{\mid}22$ ($1/200$) & $2.4\% / 11.0\% / 15.0\% / 0.2\%$ \\
\textbf{\textsc{2-Stage Ours} ($\lambda=0.2$)} &
$6.90\%$ & $7.90\%$ & $0.3308$ & $85.8 \mid 4.2$ & $27.01\%$ [$\mathbf{85.4\%}$] & $\mathbf{29.74\%}$ & $134{\mid}11$ ($\mathbf{0/200}$) & $2.7\% / 16.3\% / 16.5\% / 3.2\%$ \\
\textsc{2-Stage Ours} ($\lambda=0.5$) &
$6.00\%$ & $7.00\%$ & $0.3112$ & $82.6 \mid \mathbf{1.2}$ & $\mathbf{27.67\%}$ [$75.0\%$] & $29.30\%$ & $151{\mid}38$ ($1/200$) & $2.5\% / 10.8\% / 16.5\% / 0.4\%$ \\
\midrule
\multicolumn{9}{l}{\textit{(b) ThinkOmni ($n=400$ unfiltered: $204$ real + $196$ fake [$129$ voiced, $43$ sil, $14$ $<0.2\text{ s}$, $10$ full])}} \\
\texttt{Base} &
--- & $5.75\%$ & $0.3267$ & $88.3 \mid 88.4$ & $1.26\%$ [$0.1\%$] & $2.42\%$ & $75{\mid}75$ ($100/100$) & $3.0\% / 6.5\% / 11.7\% / 19.3\%$ \\
\textsc{1-Stage SFT+CF} ($\lambda=0.5$) &
--- & $4.75\%$ & $0.3436$ & $91.3 \mid 78.8$ & $28.85\%$ [$55.8\%$] & $31.37\%$ & $66{\mid}25$ ($52/100$) & $2.8\% / 1.2\% / 8.6\% / 8.9\%$ \\
\textsc{2-Stage GRPO$\to$CF} ($\lambda=0.2$) &
--- & $\mathbf{2.26\%}$ & $\mathbf{0.3767}$ & $\mathbf{95.4} \mid \mathbf{70.6}$ & $28.27\%$ [$\mathbf{60.3\%}$] & $32.30\%$ & $61{\mid}16$ ($\mathbf{28/100}$) & $1.8\% / 1.7\% / 4.8\% / 9.9\%$ \\
\textbf{\textsc{2-Stage GRPO$\to$CF} ($\lambda=0.5$)} &
--- & $3.50\%$ & $0.3733$ & $\mathbf{95.4} \mid \mathbf{70.6}$ & $\mathbf{29.02\%}$ [$58.3\%$] & $\mathbf{32.66\%}$ & $67{\mid}23$ ($49/100$) & $0.7\% / 5.3\% / 7.9\% / 9.4\%$ \\
\bottomrule
\end{tabular}
}
\end{table*}

\section{Pre- and Post-Alignment Hidden-State Linear Probing}
\label{app:probes}

\setcounter{table}{0}

To examine how decoder alignment alters the relationship between hidden states and emitted timestamps, we apply the $5$-fold speaker-grouped linear-probe protocol of Section~\ref{sec:audit_track1} to final-layer audio-token representations across aligned checkpoints on the $16$-speaker PartialSpoof test set. Alongside in-target readability of the truth probe $w_{\mathrm{gt}}$ ($\mathrm{gt}\to\mathrm{gt}$) and claim probe $w_{\mathrm{cl}}$ ($\mathrm{cl}\to\mathrm{cl}$) and their weight cosine $\cos(w_{\mathrm{gt}}, w_{\mathrm{cl}})$, we evaluate cross-readability by scoring $w_{\mathrm{gt}}$ against model-claimed frames ($\mathrm{gt}\to\mathrm{cl}$) and $w_{\mathrm{cl}}$ against ground-truth edit frames ($\mathrm{cl}\to\mathrm{gt}$). We probe $n = 400$ span-emitting spoof utterances on VeriSpoof ($D = 2048$) and all span-emitting spoof utterances ($n = 182$--$197$ per checkpoint) within the $400$-clip diagnostic test split on ThinkOmni ($D = 3584$). For uniform comparison across aligned arms, token labels use the main-table $\ge 0.20\text{ s}$ target segments and per-utterance AUROCs retain non-degenerate clips having both token classes present with mean token label in $(0.05, 0.95)$ (accounting for ThinkOmni \texttt{Base} differing numerically from the $450$-clip unfiltered onset-stratified audit in Table~\ref{tab:audit_summary}).

Table~\ref{tab:app_probes} confirms two mechanistic patterns. First, even though self-attention LoRA updates every language-model layer above the frozen acoustic encoder, ground-truth linear readability ($\mathrm{gt}\to\mathrm{gt}$) remains virtually invariant across all training arms on both backbones ($0.9234$--$0.9298$ on VeriSpoof; $0.6401$--$0.6443$ on ThinkOmni), verifying that decoder adaptation does not overwrite latent manipulation cues. Second, span-readout routing reflects each model's decoding architecture. On VeriSpoof---which decodes structured timestamps directly over compact $160\text{ ms}$ audio tokens---alignment substantially raises both claim readability ($\mathrm{cl}\to\mathrm{cl}$) and bidirectional cross-readability ($\mathrm{gt}\to\mathrm{cl}$ and $\mathrm{cl}\to\mathrm{gt}$), aligning emitted spans more closely with the linear truth direction. On ThinkOmni---which summarizes timestamps only after generating a long free-form \texttt{<think>} rationale coupled with an XLS-R cross-attention branch---token-wise linear cross-readability on unconditioned final-layer audio states remains near chance ($\approx 0.50$), even as two-stage alignment improves free-generation overlap and retains a $3.3\times$ larger truth--claim weight cosine than single-stage SFT+CF ($+0.0902$ vs.\ $+0.0270$). Thus, ThinkOmni routes temporal localization non-linearly across intermediate reasoning tokens and cross-attention layers rather than through a single final-layer linear projection.

\begin{table*}[t]
\centering
\caption{Pre- and post-alignment $5$-fold speaker-grouped linear probing on final-layer audio-token hidden states over span-emitting spoof utterances from the $16$-speaker PartialSpoof test set. We report in-target AUROCs ($\mathrm{gt}\to\mathrm{gt}$, $\mathrm{cl}\to\mathrm{cl}$), cross-readability AUROCs ($\mathrm{gt}\to\mathrm{cl}$, $\mathrm{cl}\to\mathrm{gt}$), and $5$-fold mean $\pm$ std probe weight cosine $\cos(w_{\mathrm{gt}}, w_{\mathrm{cl}})$. Bold numbers denote highest values per column within each architecture.}
\label{tab:app_probes}
\footnotesize
\setlength{\tabcolsep}{4.5pt}
\begin{tabular}{lccccc}
\toprule
Architecture \& Arm &
$\mathrm{gt}\to\mathrm{gt}$ $\uparrow$ &
$\mathrm{cl}\to\mathrm{cl}$ $\uparrow$ &
$\mathrm{gt}\to\mathrm{cl}$ $\uparrow$ &
$\mathrm{cl}\to\mathrm{gt}$ $\uparrow$ &
$\cos(w_{\mathrm{gt}}, w_{\mathrm{cl}})$ \\
\midrule
VeriSpoof \texttt{Base} ($n=400, D=2048$) &
$\mathbf{0.9298}$ & $0.7583$ & $0.5217$ & $0.5382$ & $+0.0142 \pm 0.0191$ \\
VeriSpoof \texttt{SFT} &
$0.9245$ & $0.7903$ & $0.5757$ & $0.5530$ & $+0.0206 \pm 0.0139$ \\
VeriSpoof \textsc{Loc-GRPO} (Stage A) &
$0.9267$ & $0.8662$ & $0.6391$ & $0.6587$ & $+0.0328 \pm 0.0082$ \\
VeriSpoof \textsc{1-Stage Joint} ($\lambda=0.5$) &
$0.9271$ & $0.7592$ & $0.5916$ & $0.5991$ & $+0.0311 \pm 0.0139$ \\
VeriSpoof \textsc{1-Stage SFT+CF} ($\lambda=0.2$) &
$0.9234$ & $0.7266$ & $0.6382$ & $0.6391$ & $+0.0541 \pm 0.0174$ \\
VeriSpoof \textsc{1-Stage SFT+CF} ($\lambda=0.5$) &
$0.9242$ & $0.7757$ & $\mathbf{0.7234}$ & $\mathbf{0.7402}$ & $\mathbf{+0.0624 \pm 0.0087}$ \\
VeriSpoof \textsc{2-Stage Ours} ($\lambda=0.2$) &
$0.9270$ & $0.8839$ & $0.6959$ & $0.7149$ & $+0.0419 \pm 0.0106$ \\
VeriSpoof \textsc{2-Stage Ours} ($\lambda=0.5$) &
$0.9257$ & $\mathbf{0.9073}$ & $0.6934$ & $0.7109$ & $+0.0167 \pm 0.0132$ \\
\midrule
ThinkOmni \texttt{Base} ($n=182, D=3584$) &
$0.6401$ & $0.6452$ & $0.5001$ & $0.4996$ & $+0.1044 \pm 0.0059$ \\
ThinkOmni \texttt{SFT} ($n=185$) &
$0.6432$ & $\mathbf{0.6600}$ & $0.4987$ & $0.4962$ & $+0.1052 \pm 0.0212$ \\
ThinkOmni \textsc{Loc-GRPO} (Stage A, $n=188$) &
$\mathbf{0.6443}$ & $0.6134$ & $\mathbf{0.5067}$ & $\mathbf{0.5088}$ & $\mathbf{+0.1407 \pm 0.0174}$ \\
ThinkOmni \textsc{1-Stage SFT+CF} ($\lambda=0.5, n=192$) &
$0.6422$ & $0.6343$ & $0.4869$ & $0.4986$ & $+0.0270 \pm 0.0220$ \\
ThinkOmni \textsc{2-Stage GRPO$\to$CF} ($\lambda=0.5, n=197$) &
$0.6405$ & $0.5969$ & $0.4888$ & $0.5002$ & $+0.0902 \pm 0.0141$ \\
\bottomrule
\end{tabular}
\end{table*}

% ==============================================================================
\section*{Acknowledgments}
This work was supported by the National Natural Science Foundation of China under Grant 62471464.

\section*{Data and code availability}
All experiments use publicly available speech forensics benchmarks (PartialSpoof v1.2 and ADD 2023 Track 2 for main evaluations, alongside HAD in Section~\ref{sec:audit_track1}) and open-weight pretrained models (VeriSpoof [\texttt{VeriSpoof-Base}] and ThinkOmni [\texttt{ThinkOmni-stage2}]). Split manifests, the conflict-controlled causal evaluation suite ($\mathrm{PVF}^*$, $\mathrm{ERS}^*$, $\mathrm{Win}_{\mathrm{pair}}$, $\mathrm{Pass}_0$, native target-versus-displaced and bidirectional \texttt{Swap} protocols), linear-probing scripts, and Phase-I/Phase-II alignment code will be released publicly upon publication.

\bibliographystyle{elsarticle-harv}
\bibliography{refs}

\end{document}